\documentclass[acmsmall,screen,nonacm]{acmart}
\usepackage{qcert}

\begin{document}

\title[EquaCert: Verifying Completeness Results for Quantum Circuits in Agda]{EquaCert: Verifying Completeness Results for Quantum Circuits in Agda}

\author{Xiaoning Bian}
\affiliation{%
  \institution{Tsinghua University}
  \city{Beijing}
  \country{China}}
\email{bian@dal.ca}
\author{Sarah Meng Li}
\affiliation{%
  \institution{University of Amsterdam and QuSoft}
  \city{Amsterdam}
  \country{The Netherlands}}
\email{sarah.li@uva.nl}
\author{John van de Wetering}
\affiliation{%
  \institution{University of Amsterdam and QuSoft}
  \city{Amsterdam}
  \country{The Netherlands}}
\email{john@vdwetering.name}
\author{Yuan Feng}
\affiliation{%
  \institution{Tsinghua University}
  \city{Beijing}
  \country{China}}
\email{yuan\_feng@tsinghua.edu.cn}

\begin{abstract}
A set of circuit equations is complete if every equation between circuits with the same semantics follows from it, and minimal if no equation can be derived from the others. Proofs of these properties involve long case analyses that can span hundreds of pages, making the details hard to check by hand. To address this, we extend an existing Agda library into \emph{EquaCert}, a framework that divides the work between humans and machines. Humans set up shared definitions of circuits, matrix semantics, and group presentations. LLM coding agents then state each paper's main theorem over these definitions and write the proofs following the papers' arguments, and Agda checks them. A human therefore need only compare each formalization's equations, gate semantics, and theorem statement with those of the paper. Using EquaCert, we check the main results of sixteen papers, fifteen on completeness and one on minimality. These results cover discrete gate sets such as Clifford, Clifford+\T, and Toffoli--Hadamard, on qubits or qudits of every odd prime dimension. We verify fourteen of them and fix mathematical errors we find in the remaining two. We demonstrate EquaCert's ability to help prove new results by presenting a new complete equational theory: seven equations that are complete for four-bit reversible circuits over the gate set $\{\X,\CX,\CCX\}$. We expect EquaCert to help with other open completeness problems, especially for quantum circuits in higher dimensions. To further promote adoptability, we also provide a Lean version of EquaCert, with its theorems stated over Mathlib's standard definitions.
\end{abstract}

\maketitle

\section{Introduction}
\label{sec:intro}
Rewriting quantum circuits is a standard tool in circuit optimization~\cite{hietala2021voqc,nam2018automated,maslov2008simplification,xu2022quartz}, equivalence checking~\cite{yamashita2010fast}, hardware mapping~\cite{sivarajah2020tket}, and reasoning about quantum programs~\cite{fang2026hadamard}. It relies on an \emph{equational theory} for a family of circuits: a set of equations between circuits, each used as a rewrite rule in either direction. A theory is \emph{sound} if the two sides of every rule have the same semantics, that is, denote the same unitary matrix. Conversely, it is \emph{complete} if any two circuits with the same semantics can be rewritten into each other using its rules. We call a rule set \emph{minimal} if no rule can be derived from the others. Studying minimality shows which rules are indispensable. This helps us understand the algebraic structure of a circuit family~\cite{blake2026simpler,clement2024minimal}.

Completeness results have been established for a wide range of circuit families, including linear reversible circuits~\cite{lafont2003boolean,sakashita2013cnot}, reversible circuits over multi-controlled Toffoli gates~\cite{feng2026complete}, Clifford circuits in prime dimensions~\cite{selinger2015clifford,makary2021real,li2025qutrit,bian2026qupit}, qubit CNOT-dihedral circuits~\cite{amy2018cnotdihedral} and their prime-dimensional phase-affine analogues~\cite{blake2026phaseaffine}, real Clifford+\CH~\cite{clement2026realcliffordch}, two-qubit Clifford+\T~\cite{bian2023cliffordt2}, three-qubit Clifford+\CS~\cite{bian2023cliffordcs3} and Toffoli--Hadamard~\cite{amy2024toffoli} circuits, as well as universal quantum circuits~\cite{clement2023complete,clement2024extensions}. Completeness has also been obtained for the matrix groups underlying several of these circuit families~\cite{greylyn2014,bian2021un,li2021on,fang2026hadamard,clement2019thesis}. Minimality has been shown for six of these families~\cite{blake2026simpler} and for universal quantum circuits~\cite{clement2024minimal}. Proofs of both properties typically follow a simple strategy, but carrying it out requires long case analyses, with supporting derivations sometimes spanning hundreds of pages~\cite{fang2026hadamard,li2025qutrit,clement2026realcliffordch}.

Peer review often does not check proofs of this length in detail. A case can be missed, and a long derivation can use an equation outside the stated rules or rely indirectly on the very equation being derived. A \emph{proof assistant} such as Agda~\cite{norell2007thesis,bove2009agda} or Lean~\cite{moura2015lean,moura2021lean4} checks the logic of a formal proof mechanically~\cite{barendregt2005challenge,hales2008formalproof,geuvers2009proofassistants,avigad2014formally}, so none of these errors goes unnoticed. The difficult part is writing the proof in a form the assistant accepts. A paper can leave routine steps to the reader and assume earlier results, whereas a formalization must justify every step. In \emph{automatic formalization}, large language models (LLMs) write the formal proof and the proof assistant verifies it. Formalizing Fermat's Last Theorem in Lean was expected to take years, yet Anthropic reports that its coding agents, building on earlier formalizations and with occasional human guidance, produced a 13-million-line proof in 11~days~\cite{anthropic2026flt}.

Consequently, automatic formalization can reduce the burden of reviewing new work, and allow a referee to concentrate on the core proof strategy. This will matter more as LLMs start to produce new proofs, since such proofs can be written much faster than experts can check them by hand. With a formalization at hand, a researcher can first confirm that a claimed completeness result holds and then decide whether its proof is worth the time to understand.

Despite these benefits, there is one caveat. A proof assistant checks a proof only against the theorem as stated, which may not match the intended
result~\cite{hales2026reliability}. For example, \citet{bastounis2026navier} find that, due to mistranslations, the Lean formalization of an
announced Navier--Stokes result proves weaker intermediate statements than the written proof in~\cite{openai2026navierstokes}. Therefore, \emph{aligning} the formal statement and its definitions with the source paper remains a human task.

We present EquaCert,\footnote{EquaCert is short for the
  \emph{Cert}ification of \emph{Equa}tional theories.} an Agda framework for verifying the
completeness and minimality of circuit equational theories. In summary, we make six contributions:
\begin{itemize}
\item \textbf{A general framework.} EquaCert extends the Agda library
  of~\citet{bian2027popl} with matrix semantics, three-wire gates,
  zero-wire gates (scalars such as global phases), wire permutations (PROPs), and
  independence of relations. It states every result over one syntax for words and circuits, and one definition of completeness. Each formalization reuses these definitions rather than introducing its own, and a theorem proved in one formalization can be used directly in the proof of another.
\item \textbf{Human-checked alignment.} We check by hand that the
  Agda statement of each paper's main result, with the definitions it
  uses, aligns with what the paper claims. The shared
  definitions are checked once for all sixteen results, and each
  statement is kept apart from its proof, so only about 2\% of the code needs human
  review.
\item \textbf{Certifications at scale.} We formalize the main results
  of sixteen papers, fifteen on completeness and one on minimality.
  These cover a variety of circuit families, on qubits and on qudits
  of every odd prime dimension.
\item \textbf{Corrections.} We find and fix gaps in two published
  papers: a proof that misses a case and a theorem that omits a
  relation.
\item \textbf{A new result.} Under human supervision, an LLM agent found seven equations and a
  proof that they are complete for four-bit reversible circuits over the
  gate set $\{\X,\CX,\CCX\}$. Then, EquaCert checked the proof before any
  of us read it. Only then did we work through the proof and write the
  exposition in \Cref{sec:xcxccx}. This demonstrates the power of this framework to prove additional completeness results.
\item \textbf{A Lean version.} We also provide a Lean version of EquaCert, with the sixteen theorems stated over Mathlib's standard definitions. This improves EquaCert's accessibility and allows users familiar with Lean to benefit from the formalized results.
\end{itemize}

\begin{figure}[!htb]
\centering
\resizebox{\linewidth}{!}{\begingroup
\definecolor{pipelineBlue}{HTML}{205886}
\definecolor{pipelineGreen}{HTML}{32866B}
\definecolor{pipelineGreenText}{HTML}{23674F}
\definecolor{pipelineMint}{HTML}{EFF9F3}
\definecolor{pipelineMintAccent}{HTML}{BCE5CE}
\definecolor{pipelineYellow}{HTML}{D6BA2B}
\definecolor{pipelineYellowAccent}{HTML}{F3D34A}
\definecolor{pipelineInk}{HTML}{233447}
\begin{tikzpicture}[
  x=1cm,y=1cm,
  line cap=round,line join=round,
  pipe arrow/.style={-{Stealth[length=1.6mm,width=1.5mm]},
    draw=pipelineInk,line width=.85pt},
  alignment arrow/.style={{Stealth[length=1.9mm,width=1.7mm]}-{Stealth[length=1.9mm,width=1.7mm]},
    draw=pipelineGreen,line width=1.3pt},
  pipe title/.style={font=\sffamily\bfseries\fontsize{8}{9.4}\selectfont,
    align=center,text=pipelineInk,text width=2.05cm,inner sep=0pt},
  pipe detail/.style={font=\sffamily\fontsize{7.2}{8.5}\selectfont,
    align=center,text=pipelineInk,text width=2.05cm,inner sep=0pt,anchor=north},
  icon/.style={draw=pipelineBlue,line width=1.15pt},
  icon line/.style={draw=pipelineBlue,line width=.8pt}
]
\fill[rounded corners=2.5mm,pipelineBlue!4]
  (6.87,-1.83) rectangle (13.53,1.84);
\path[rounded corners=2.5mm,draw=pipelineGreen,
  fill=pipelineMint,line width=.8pt]
  (-.10,-1.83) rectangle (6.68,1.84);
\node[font=\sffamily\bfseries\fontsize{8.6}{10}\selectfont,
  text=pipelineGreenText,inner sep=0pt] at (3.29,1.55)
  {1. Human check: theorem alignment};
\node[font=\sffamily\fontsize{7.5}{9}\selectfont,
  text=pipelineBlue,inner sep=0pt] at (10.20,1.55)
  {LLM proof construction and machine checking};

\node[pipe title] at (.95,1.01) {Paper's\\result};
\node[pipe title,font=\sffamily\bfseries\fontsize{8.8}{10}\selectfont]
  at (5.55,1.01) {EquaCert\\main theorem};
\node[pipe title] at (7.85,1.01) {2. Formalize\\the proof};
\node[pipe title] at (10.15,1.01) {3. Proof\\checking};
\node[pipe title] at (12.45,1.01) {Faithful\\formalization};

\begin{scope}[shift={(.95,0)},
  icon/.append style={draw=pipelineGreen},
  icon line/.append style={draw=pipelineGreen}]
  \path[icon,fill=white] (-.35,-.43) -- (.35,-.43) -- (.35,.22)
    -- (.13,.44) -- (-.35,.44) -- cycle;
  \draw[icon line] (.13,.44) -- (.13,.22) -- (.35,.22);
  \draw[icon line] (-.23,.13) -- (.21,.13);
  \draw[icon line] (-.23,-.04) -- (.21,-.04);
  \path[icon line,fill=pipelineMintAccent] (-.09,-.13) rectangle (.09,.04);
  \draw[icon line] (-.23,-.25) -- (.21,-.25);
  \fill[pipelineBlue] (0,-.25) circle (.025);
\end{scope}

\begin{scope}[shift={(5.55,0)},
  icon/.append style={draw=pipelineGreen},
  icon line/.append style={draw=pipelineGreen}]
  \path[icon,fill=white,rounded corners=.7mm] (-.39,-.43) rectangle (.39,.38);
  \path[icon line,fill=pipelineMintAccent,rounded corners=.5mm]
    (-.17,.28) rectangle (.17,.45);
  \foreach \b in {.13,-.06,-.25} {
    \draw[icon line] (-.26,\b) -- (-.22,\b-.04) -- (-.14,\b+.05);
    \draw[icon line] (-.04,\b) -- (.25,\b);
  }
\end{scope}

\begin{scope}[shift={(7.85,0)}]
  \path[icon,fill=white,rounded corners=.7mm] (-.48,-.36) rectangle (.48,.36);
  \draw[icon line] (-.48,.18) -- (.48,.18);
  \foreach \a in {-.35,-.25,-.15} \fill[pipelineBlue] (\a,.27) circle (.02);
  \draw[icon] (-.20,.05) -- (-.31,-.06) -- (-.20,-.17);
  \draw[icon] (.20,.05) -- (.31,-.06) -- (.20,-.17);
  \draw[draw=pipelineYellow,line width=1.25pt] (.06,.06) -- (-.06,-.19);
\end{scope}

\begin{scope}[shift={(10.15,0)}]
  \path[icon,fill=white] (0,.46) -- (.39,.29) -- (.34,-.14)
    .. controls (.29,-.31) and (.13,-.41) .. (0,-.48)
    .. controls (-.13,-.41) and (-.29,-.31) .. (-.34,-.14)
    -- (-.39,.29) -- cycle;
  \draw[draw=pipelineYellow,line width=2pt]
    (-.18,-.01) -- (-.04,-.15) -- (.22,.14);
\end{scope}

\begin{scope}[shift={(12.45,0)}]
  \path[icon,fill=white,rounded corners=.6mm] (-.37,-.40) rectangle (.37,.42);
  \node[font=\bfseries\fontsize{14}{14}\selectfont,text=pipelineBlue,
    inner sep=0pt] at (0,.17) {$\vdash$};
  \draw[icon line] (-.22,-.04) -- (.22,-.04);
  \draw[icon line] (-.22,-.18) -- (.10,-.18);
  \path[draw=pipelineBlue,line width=.9pt,fill=pipelineYellowAccent]
    (.26,-.33) circle (.17);
  \draw[icon line] (.18,-.33) -- (.24,-.39) -- (.35,-.27);
\end{scope}

\draw[alignment arrow] (1.63,0) -- (4.87,0);
\node[font=\sffamily\bfseries\fontsize{8}{9.4}\selectfont,
  text=pipelineGreenText,align=center,inner sep=0pt]
  at (3.25,.25) {Same mathematical};
\node[font=\sffamily\bfseries\fontsize{8}{9.4}\selectfont,
  text=pipelineGreenText,align=center,inner sep=0pt]
  at (3.25,-.25) {statement?};
\foreach \a/\b in {6.17/7.23,8.47/9.53,10.77/11.83}
  \draw[pipe arrow] (\a,0) -- (\b,0);

\node[pipe detail] at (.95,-.62) {Claim stated\\in the paper};
\node[pipe detail] at (5.55,-.62) {Theorem stated\\in Lean / Agda};
\node[pipe detail] at (7.85,-.62) {LLM guided by the\\paper's argument};
\node[pipe detail,text width=2.2cm] at (10.15,-.62) {Lean / Agda checks\\the formal proof};
\node[pipe detail] at (12.45,-.62) {Aligned claim +\\checked proof};

\node[font=\sffamily\fontsize{7.2}{8.5}\selectfont,
  text=pipelineInk,align=center,inner sep=0pt,text width=6.2cm]
  at (3.29,-1.43) {\textbf{Only manual audit: theorem and definitions}};
\node[font=\sffamily\fontsize{7.5}{9}\selectfont,
  text=pipelineBlue,align=center,inner sep=0pt] at (10.20,-1.43)
  {Generated proofs need no manual audit};

\end{tikzpicture}
\endgroup}
\caption{The workflow of EquaCert.}
\label{fig:equacert-pipeline}
\Description{A workflow in two panels. In the left panel, labelled step 1, human check of theorem alignment, a two-headed arrow asking whether they are the same mathematical statement joins the paper's result, a claim stated in the paper, to the EquaCert main theorem, a theorem stated in Lean or Agda. In the right panel, labelled LLM proof construction and machine checking, arrows lead from the main theorem to step 2, formalizing the proof with an LLM guided by the paper's argument, then to step 3, proof checking by Lean or Agda, and then to a faithful formalization, an aligned claim with a checked proof. Notes below say that the theorem and definitions are the only manual audit and that generated proofs need no manual audit.}
\end{figure}
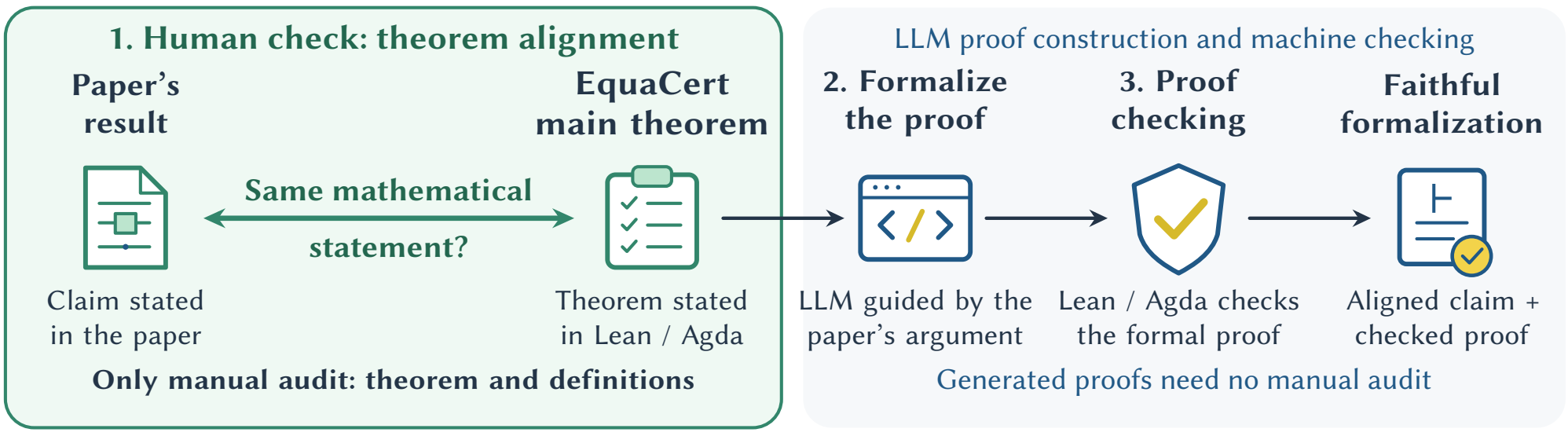

\Cref{fig:equacert-pipeline} shows how EquaCert divides the work of
certifying a result. Guided by the paper and its supplementary materials, LLM agents write the formal statement and its proof (step~2). Then, Agda checks the proof (step~3) and humans check that the statement says what the paper claims (step~1). Because all results share one framework, the dependencies between them are checked as well.

\paragraph{Related Work}
Before LLMs were widely used in research, formalization work in quantum computing focused on verified compilers and program logics, which prove quantum programs correct or show that circuit optimizations preserve their meaning~\cite{paykin2017qwire,hietala2021voqc,chareton2021qbricks,zhou2023coqq}. VyZX~\cite{lehmann2026vyzx} defines ZX-diagrams and their matrix semantics in the Rocq proof assistant, formerly Coq~\cite{bertot2004coqart,rocq2025prover}, and translates circuits into them. It proves the rewrite rules sound and relies on the literature for their completeness. 
Only a few circuit completeness results have been formalized, each in isolation, mostly by its authors. \citet{choudhury2022symmetries} formalize in Agda that the equations of the reversible programming language~$\Pi$ are complete for permutations of finite sets. Also in Agda, Bian and Selinger formalize their completeness proofs for two-qubit Clifford+\T{} and three-qubit Clifford+\CS{} circuits~\cite{bian2023cliffordt2,bian2023cliffordcs3}.

So far, there has been no scalable verification of circuit equational theories. Formalizing one result is already a large amount of work, and proof assistants have a steep learning curve. LLM agents now lower both barriers. Recent LLM-assisted work has formalized quantum program logics, algorithms, and complexity results~\cite{ren2026qedia,zhang2026leanquantumalg,lu2026formalflow}. Several concurrent projects divide the work as we do, where humans check the statements and LLM agents write the proofs. MerLean formalizes three quantum computing papers~\cite{ren2026merlean}, EconCSLib formalizes twenty papers in economics and computation~\cite{garg2026econcslib}, and in~\cite{paraskevopoulou2026compiler}, an LLM agent has proved part of a verified compiler correct. QECert, a Lean library for quantum error correction, likewise gathers many results in one place~\cite{he2026qecert}. \citet{shirobokov2026discovering} let LLM agents write quantum programs and prove in Lean that each program meets its specification. None of these projects verifies circuit equational theories, and to our knowledge EquaCert is the first to do so at scale.

\paragraph{Benefits of One Framework} Completeness results build on one another, so formalizing them in isolation leaves their dependencies unchecked. Bian and Selinger's formalizations assume the underlying matrix-group presentations~\cite{greylyn2014,bian2021un}. Cl\'ement's result for real Clifford+\CH{} circuits~\cite{clement2026realcliffordch} relies on a presentation of $O_n(\Z[1/\sqrt2])$~\cite{clement2019thesis,fang2026hadamard}. The completeness of $\sqrt{\Pi}$, a quantum extension of~$\Pi$~\cite{carette2024squareroots}, rests on the group presentations in~\cite{selinger2015clifford,bian2021un,bian2023cliffordt2}. A single framework such as EquaCert makes such dependencies checkable and lets us formalize a large collection of completeness results systematically, which can both catch errors in the literature and reduce the burden of refereeing new work.

\paragraph{Structure of the Paper} \Cref{sec:background} reviews equational theories and the main techniques for proving their completeness and minimality. \Cref{sec:form} introduces our framework EquaCert. \Cref{sec:alignment} discusses which parts have to be manually checked. \Cref{sec:corpus} presents an overview of the formalized results in Agda and Lean and the corrections to the source papers. \Cref{sec:xcxccx} contains the new result, a complete equational theory for four-bit reversible circuits over the gate set $\{\X,\CX,\CCX\}$, and explains how its proof is constructed and checked. \Cref{sec:conclusion} discusses limitations and future work.

\section{Preliminaries}\label{sec:background}

EquaCert verifies the completeness and minimality of rule sets over gates or multi-level matrices. \Cref{sec:families} introduces the main gate sets, their matrix groups, and the multi-level matrices that generate those groups. \Cref{sec:strategies} reviews how completeness and minimality are proved.

\subsection{Circuit Families and Their Matrix Groups}\label{sec:families}
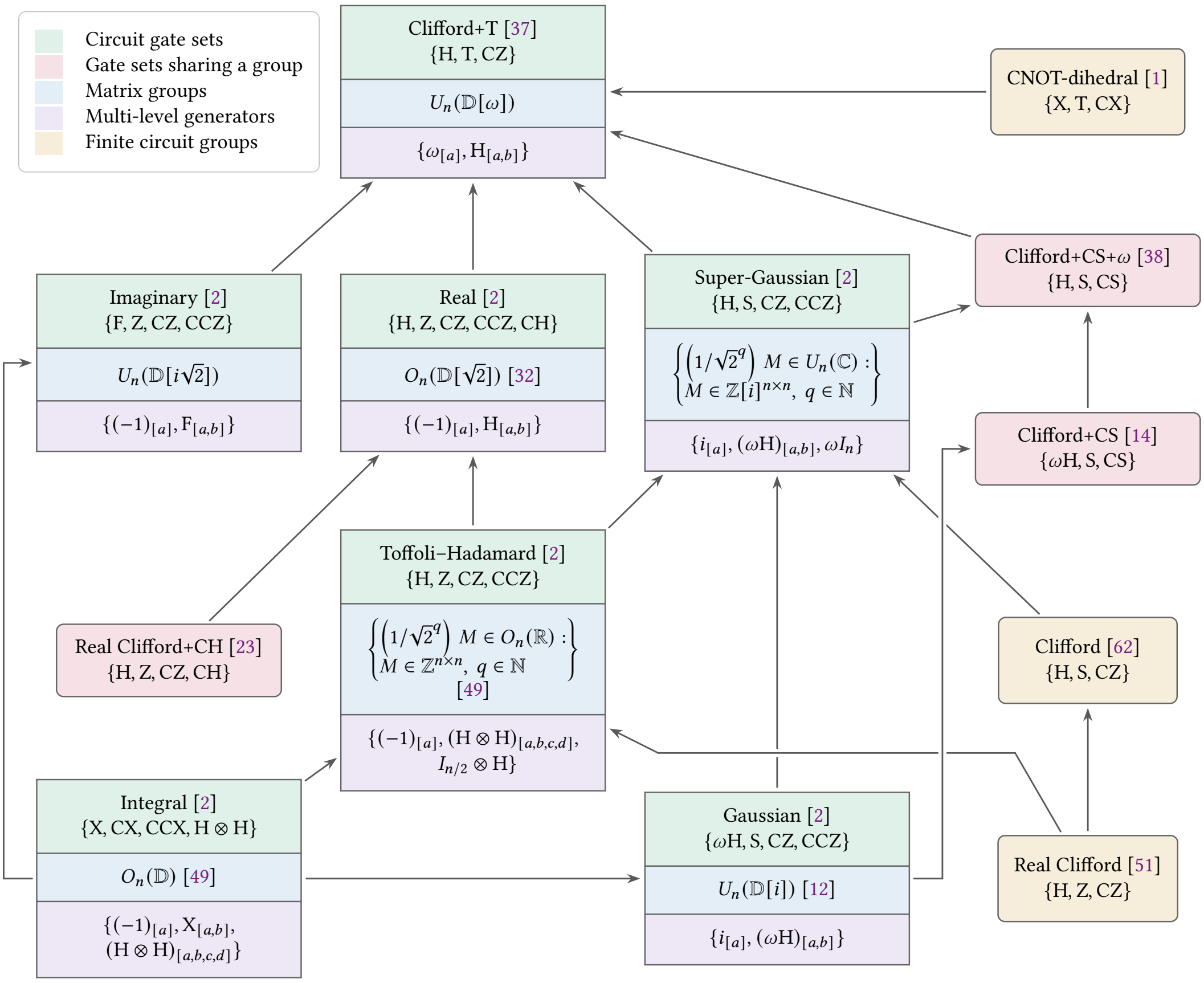
\begin{figure}[!htbp]
\centering
\resizebox{\linewidth}{!}{\begin{tikzpicture}
	\begin{pgfonlayer}{nodelayer}
		\node [style=frag family] (integral) at (0, 0) {Integral~\cite{amy2020numbertheoretic}\\$\{\X,\CX,\CCX,\Hg\otimes \Hg\}$ \nodepart{two}$O_n(\D)$~\cite{li2021on} \nodepart{three}$\{(-1)_{[a]},\X_{[a,b]},$\\ $\phantom{\{}(\Hg\otimes \Hg)_{[a,b,c,d]}\}$};
		\node [style=frag family] (th) at (4.6, 3.3) {Toffoli--Hadamard~\cite{amy2020numbertheoretic}\\$\{\Hg,\Zg,\CZ,\CCZ\}$ \nodepart{two}$\left\{\begin{array}{@{}l@{}} \left(1/\sqrt{2}^{q}\right)\,M\in O_n(\mathbb R):\\[-1pt] M\in\Z^{n\times n},\ q\in\mathbb N \end{array}\right\}$\\[-1pt] \cite{li2021on} \nodepart{three}$\{(-1)_{[a]},(\Hg\otimes \Hg)_{[a,b,c,d]},$\\ $\phantom{\{}I_{n/2}\otimes \Hg\}$};
		\node [style=frag family] (gaussian) at (9.2, 0) {Gaussian~\cite{amy2020numbertheoretic}\\$\{\omega \Hg,\Sg,\CZ,\CCZ\}$ \nodepart{two}$U_n(\D[i])$~\cite{bian2021un} \nodepart{three}$\{i_{[a]},(\omega \Hg)_{[a,b]}\}$};
		\node [style=frag family] (imaginary) at (0, 7.8) {Imaginary~\cite{amy2020numbertheoretic}\\$\{\F,\Zg,\CZ,\CCZ\}$ \nodepart{two}$U_n(\D[i\sqrt2])$ \nodepart{three}$\{(-1)_{[a]},\F_{[a,b]}\}$};
		\node [style=frag family] (real) at (4.6, 7.8) {Real~\cite{amy2020numbertheoretic}\\$\{\Hg,\Zg,\CZ,\CCZ,\CH\}$ \nodepart{two}$O_n(\D[\sqrt2])$~\cite{fang2026hadamard} \nodepart{three}$\{(-1)_{[a]},\Hg_{[a,b]}\}$};
		\node [style=frag family] (supergaussian) at (9.2, 7.8) {Super-Gaussian~\cite{amy2020numbertheoretic}\\$\{\Hg,\Sg,\CZ,\CCZ\}$ \nodepart{two}$\left\{\begin{array}{@{}l@{}} \left(1/\sqrt{2}^{q}\right)\,M\in U_n(\mathbb C):\\[-1pt] M\in\Z[i]^{n\times n},\ q\in\mathbb N \end{array}\right\}$ \nodepart{three}$\{i_{[a]},(\omega \Hg)_{[a,b]},\omega I_n\}$};
		\node [style=frag family] (ct) at (4.6, 11.9) {Clifford+\T~\cite{giles2013exact}\\$\{\Hg,\T,\CZ\}$ \nodepart{two}$U_n(\D[\omega])$ \nodepart{three}$\{\omega_{[a]},\Hg_{[a,b]}\}$};
		\node [style=frag finite] (rcliff) at (13.9, 0) {Real Clifford~\cite{makary2021real}\\$\{\Hg,\Zg,\CZ\}$};
		\node [style=frag finite] (cliff) at (13.9, 3.3) {Clifford~\cite{selinger2015clifford}\\$\{\Hg,\Sg,\CZ\}$};
		\node [style=frag finite] (dihedral) at (13.9, 11.9) {CNOT-dihedral~\cite{amy2018cnotdihedral}\\$\{\X,\T,\CX\}$};
		\node [style=frag shared] (rch) at (0, 3.3) {Real Clifford+\CH~\cite{clement2026realcliffordch}\\ $\{\Hg,\Zg,\CZ,\CH\}$};
		\node [style=frag shared] (cs) at (13.9, 6.5) {Clifford+\CS~\cite{bian2023cliffordcs3}\\ $\{\omega \Hg,\Sg,\CS\}$};
		\node [style=frag shared] (csomega) at (13.9, 9.2) {Clifford+\CS+$\omega$~\cite{glaudell2021optimal}\\ $\{\Hg,\Sg,\CS\}$};
		\node [style=frag legend] (legend) at (0, 11.9) {\begin{tabular}{@{}ll@{}} \colorbox{fragmentMint}{\rule{0pt}{1ex}\hspace{1.5ex}} & Circuit gate sets\\ \colorbox{fragmentRose}{\rule{0pt}{1ex}\hspace{1.5ex}} & Gate sets sharing a group\\ \colorbox{fragmentBlue}{\rule{0pt}{1ex}\hspace{1.5ex}} & Matrix groups\\ \colorbox{fragmentLavender}{\rule{0pt}{1ex}\hspace{1.5ex}} & Multi-level generators\\ \colorbox{fragmentIvory}{\rule{0pt}{1ex}\hspace{1.5ex}} & Finite circuit groups \end{tabular}};
		\node [style=none] (w1) at (-2.5, 0) {};
		\node [style=none] (w2) at (-2.5, 7.8) {};
		\node [style=none] (w3) at (12.8, 1.9) {};
		\node [style=none] (w4) at (7.4, 1.9) {};
		\node [style=none] (w5) at (11.7, 0) {};
		\node [style=none] (w6) at (11.7, 6.5) {};
	\end{pgfonlayer}
	\begin{pgfonlayer}{edgelayer}
		\draw [style=frag arrow] (integral) to (th);
		\draw [style=frag path start] (integral) to (w1.center);
		\draw [style=frag path] (w1.center) to (w2.center);
		\draw [style=frag path end] (w2.center) to (imaginary);
		\draw [style=frag arrow] (integral) to (gaussian);
		\draw [style=frag arrow] (rcliff) to (cliff);
		\draw [style=frag arrow] (th) to (real);
		\draw [style=frag arrow] (th) to (supergaussian);
		\draw [style=frag arrow] (gaussian) to (supergaussian);
		\draw [style=frag arrow] (cliff) to (supergaussian);
		\draw [style=frag underlay start] (rcliff) to (w3.center);
		\draw [style=frag underlay] (w3.center) to (w4.center);
		\draw [style=frag underlay end] (w4.center) to (th);
		\draw [style=frag path start] (rcliff) to (w3.center);
		\draw [style=frag path] (w3.center) to (w4.center);
		\draw [style=frag path end] (w4.center) to (th);
		\draw [style=frag arrow] (rch) to (real);
		\draw [style=frag underlay start] (gaussian) to (w5.center);
		\draw [style=frag underlay] (w5.center) to (w6.center);
		\draw [style=frag underlay end] (w6.center) to (cs);
		\draw [style=frag path start] (gaussian) to (w5.center);
		\draw [style=frag path] (w5.center) to (w6.center);
		\draw [style=frag path end] (w6.center) to (cs);
		\draw [style=frag arrow] (supergaussian) to (csomega);
		\draw [style=frag arrow] (cs) to (csomega);
		\draw [style=frag arrow] (csomega) to (ct);
		\draw [style=frag arrow] (imaginary) to (ct);
		\draw [style=frag arrow] (real) to (ct);
		\draw [style=frag arrow] (supergaussian) to (ct);
		\draw [style=frag arrow] (dihedral) to (ct);
	\end{pgfonlayer}
\end{tikzpicture}\unskip}
\caption{Restricted Clifford+\T{} circuit families and their underlying matrix groups, where $k$ is the number of qubits and $n=2^k$ is the dimension. The circuits over a gate set represent exactly the matrices of the group below it when allowing for at most one clean ancilla. Arrows denote inclusion. Here $\D=\Z[1/2]$, $\omega=e^{i\pi/4}$, and $\F=(\Hg+iI)/\sqrt2$. Clifford+\CS+$\omega$ denotes adjoining the scalar $\omega$ to Clifford+\CS. The top part of a box denotes the gates of the gate set, while the bottom part denotes the $m$-level matrices for that matrix group.}
\label{fig:qubit-fragments}
\Description{A diagram of thirteen circuit families joined by inclusion arrows. Seven boxes have three parts, a gate set, its matrix group, and multi-level generators of that group. They are the integral, Toffoli-Hadamard, Gaussian, imaginary, real, super-Gaussian, and Clifford+T families. Six further boxes show a gate set only. Three of them, real Clifford, Clifford, and CNOT-dihedral, are marked as finite circuit groups, and three, real Clifford+CH, Clifford+CS, and Clifford+CS with the scalar omega, as gate sets sharing a group. Arrows lead from the integral family to the Toffoli-Hadamard, Gaussian, and imaginary families, from Toffoli-Hadamard to the real and super-Gaussian families, from Gaussian to super-Gaussian and Clifford+CS, from real Clifford to Clifford and Toffoli-Hadamard, from Clifford to super-Gaussian, from real Clifford+CH to real, from super-Gaussian and Clifford+CS to Clifford+CS with omega, and from the imaginary, real, super-Gaussian, CNOT-dihedral, and Clifford+CS with omega families to Clifford+T. A legend distinguishes circuit gate sets, gate sets sharing a group, matrix groups, multi-level generators, and finite circuit groups.}
\end{figure}

Most of the circuit families we formalize are restricted Clifford+\T{} circuits~\cite{amy2020numbertheoretic}. Clifford+\T{} circuits represent exactly the unitary matrices over the ring $\Z\left[1/\sqrt2,i\right]$~\cite{giles2013exact}, and several of the restricted families represent exactly the unitary matrices over a subring of it~\cite{amy2020numbertheoretic}, in each case with at most one ancilla. Appendix~\ref{app:rings-gates} defines the gates, the underlying rings and matrix groups, and what it means for a circuit with ancillas to represent a matrix. These finitely generated rings are helpful for us, because in Agda we can then encode each element of $\Z\left[1/\sqrt2,i\right]$ and of its subrings $\Z\left[1/2,i\right]$, $\Z\left[1/\sqrt2\right]$, and $\Z\left[1/2\right]$ exactly, as a few integers with no rounding. For example, $(a+b\sqrt2)/\sqrt2^{\,q}\in\Z\left[1/\sqrt2\right]$ is encoded as the integers $a$, $b$, and $q$.\footnote{Circuits with continuous parameters, such as the universal circuits of~\cite{clement2023complete}, have matrix entries that cannot be encoded this way. See \Cref{sec:conclusion}, where we discuss the limitations of EquaCert and future work.}

\Cref{fig:qubit-fragments} displays the restricted Clifford+\T{} gate sets, their matrix groups, and multi-level generators (defined below). An arrow from one family to another means that every matrix represented by an ancilla-free circuit of the first is also represented by one of the second. If both boxes show a matrix group, then the first group is a subgroup of the second. \Cref{app:rings-gates} defines the remaining notation.

For an $m\times m$ matrix $M$ and distinct indices $a_0,\dots,a_{m-1}$ in $\{0,\dots,n-1\}$, the \emph{$m$-level} matrix (a \emph{multi-level} matrix) $M_{[a_0,\dots,a_{m-1}]}$ is the $n\times n$ matrix that acts as $M$ on the standard basis vectors $e_{a_0},\dots,e_{a_{m-1}}$ and as the identity on the others. For example, $(-1)_{[a]}$ negates $e_a$, and $\X_{[a,b]}$ exchanges $e_a$ and $e_b$. 
These $m$-level matrices are useful for providing presentations of matrix groups, since they allow for the localized simplification of a matrix, making it more straightforward to transform a matrix into the identity by multiplying with the right $m$-level matrices in a Gaussian-elimination-like fashion. This then gives a unique normal form, and the rewrite rules just have to specify how $m$-level matrices combine or commute.

There is no direct relationship between $m$-level matrices and quantum gates. In particular, an $m$-level matrix where $m$ is much smaller than the matrix dimension $n$ corresponds to a `highly controlled' quantum gate, where the gate has control wires on most qubits and it acts on all qubits at once. Transforming a completeness result specified by $m$-level matrices into a gate-level completeness result is hence not trivial.
\Cref{fig:qubit-progress} shows completeness results for both $m$-level matrices and gate sets, and we formalize results for both.

\subsection{Proof Strategies for Completeness and Minimality}\label{sec:strategies}
A circuit is a word over an alphabet~$\mathcal{G}$ of gates. A rewrite rule is then a relation between words over this alphabet, and a rule set $\mathcal{R}$ generates a congruence on circuits.\footnote{A congruence on circuits is an equivalence relation (i.e., reflexive, symmetric, and transitive) that is also compatible with composition. The congruence generated by $\mathcal{R}$, written $\rewrites{\mathcal{R}}$, is the smallest such relation that contains every rule of $\mathcal{R}$.} We associate an \emph{interpretation} $\llbracket C \rrbracket$ to each circuit $C$, namely its underlying matrix. A sound and complete rule set is then a \emph{presentation} of the group of matrices that circuits denote, with the gates as generators and the rules as relations. 

\begin{figure}[!thb]
\centering
\begin{subfigure}[b]{0.42\linewidth}
  \centering
  \scalebox{.8}{{\tikzstyle{every picture}=[tikzfig]\begin{tikzpicture}
	\begin{pgfonlayer}{nodelayer}
		\node [style=term] (0) at (-3, 1.75) {$C_1$};
		\node [style=term] (1) at (-3, -1.75) {$C_2$};
		\node [style=term] (2) at (1.95, 0) {$N$};
		\node [style=term] (3) at (-3.8, 0) {$\equiv_{u}$};
		\node [style=rule label, rotate=-22.43] (8) at (-0.27, 1.4) {$\mathcal{R}^*$};
		\node [style=rule label, rotate=22.43] (10) at (-0.27, -1.4) {$\mathcal{R}^*$};
	\end{pgfonlayer}
	\begin{pgfonlayer}{edgelayer}
		\draw [dashed] (0) to (1);
		\draw [<->, >=stealth] (0) to (2);
		\draw [<->, >=stealth] (1) to (2);
	\end{pgfonlayer}
\end{tikzpicture}}}
  \caption{The rewrites from $C_1$ and $C_2$ to their common normal form $N$ using $\mathcal{R}$ give rewrites from $C_1$ to $C_2$ using $\mathcal{R}$.}
  \label{fig:normalform}
\end{subfigure}\hfill
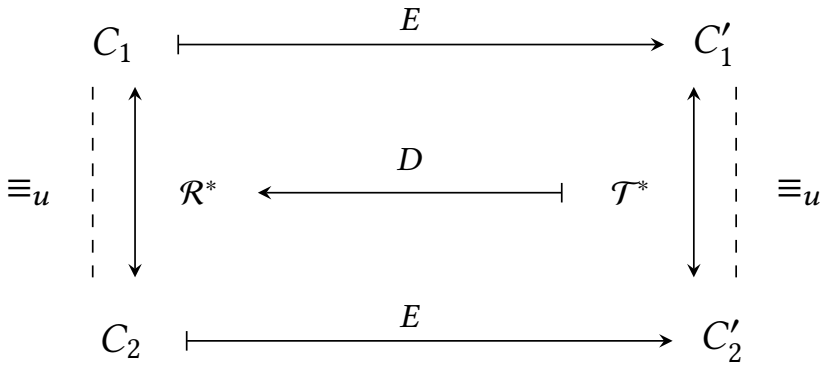
\begin{subfigure}[b]{0.52\linewidth}
  \centering
  \scalebox{.8}{{\tikzstyle{every picture}=[tikzfig]\begin{tikzpicture}
	\begin{pgfonlayer}{nodelayer}
		\node [style=none] (1) at (3.35, 1.25) {};
		\node [style=none] (2) at (-3.25, -1) {};
		\node [style=none] (3) at (3.35, -1) {};
		\node [style=rule label] (4) at (0, 2.05) {$E$};
		\node [style=rule label] (6) at (-2.5, 0) {$\mathcal{R}^*$};
		\node [style=rule label] (7) at (2.6, 0) {$\mathcal{T}^*$};
		\node [style=none] (8) at (1.8, 0) {};
		\node [style=none] (9) at (-1.8, 0) {};
		\node [style=rule label] (10) at (0, 0.4) {$D$};
		\node [style=none] (11) at (-3.75, 1.25) {};
		\node [style=none] (12) at (-3.75, -1) {};
		\node [style=none] (13) at (-4.5, 0) {$\equiv_{u}$};
		\node [style=none] (14) at (-3.5, 1.75) {$C_1$};
		\node [style=none] (15) at (-3.25, 1.25) {};
		\node [style=none] (16) at (-2.75, 1.75) {};
		\node [style=none] (17) at (3, 1.75) {};
		\node [style=none] (18) at (-3.4, -1.75) {$C_2$};
		\node [style=rule label] (19) at (0, -1.45) {$E$};
		\node [style=none] (20) at (-2.65, -1.75) {};
		\node [style=none] (21) at (3.1, -1.75) {};
		\node [style=none] (22) at (3.6, 1.75) {$C_1'$};
		\node [style=none] (23) at (3.7, -1.75) {$C_2'$};
		\node [style=none] (24) at (3.85, 1.25) {};
		\node [style=none] (25) at (3.85, -1) {};
		\node [style=none] (26) at (4.6, 0) {$\equiv_{u}$};
	\end{pgfonlayer}
	\begin{pgfonlayer}{edgelayer}
		\draw [<->, >=stealth] (1.center) to (3.center);
		\draw [style=translate back] (8.center) to (9.center);
		\draw [dashed] (11.center) to (12.center);
		\draw [<->, >=stealth] (15.center) to (2.center);
		\draw [style=translate] (16.center) to (17.center);
		\draw [style=translate] (20.center) to (21.center);
		\draw [dashed] (24.center) to (25.center);
	\end{pgfonlayer}
\end{tikzpicture}}}
  \caption{Completeness of $\mathcal{T}$ gives rewrites between $C_1'=E(C_1)$ and $C_2'=E(C_2)$. Translating this proof back gives rewrites between $C_1$ and $C_2$ using $\mathcal{R}$.}
  \label{fig:translation}
\end{subfigure}
\caption{Two strategies for proving completeness of $\mathcal{R}$ over a gate set $\mathcal{G}$. $\;\rewrites{\mathcal{R}}\;$ means applying a finite sequence of rewrites using $\mathcal{R}$ in either direction, where $*$ denotes zero or more steps. Dashed $\equiv_u$ lines assert equal matrices.}
\label{fig:strategies}
\Description{Two diagrams. In the first, circuits C1 and C2, joined by a dashed line asserting equal matrices, each have a two-headed arrow labelled R star to a common normal form N. In the second, C1 and C2, again joined by a dashed line, are sent by arrows labelled E to circuits C1 prime and C2 prime, which are joined by a dashed line and by a two-headed arrow labelled T star. An arrow labelled D carries that arrow back to a two-headed arrow labelled R star between C1 and C2.}
\end{figure}

There are two main strategies for proving completeness of a rule set $\mathcal{R}$ over a gate set $\mathcal{G}$, both supported in EquaCert. Consider any two circuits $C_1$ and $C_2$ over $\mathcal{G}$ that have the same interpretation, $\llbracket C_1\rrbracket = \llbracket C_2 \rrbracket$. We need to show that $C_1$ can be rewritten into $C_2$ using $\mathcal{R}$. \Cref{fig:normalform} outlines the first strategy. This strategy specifies a unique normal form for each matrix~\cite{lafont2003boolean,sakashita2013cnot,feng2026complete,selinger2015clifford,bian2026qupit,makary2021real,amy2018cnotdihedral,blake2026phaseaffine,li2025qutrit}, often by giving an exact synthesis algorithm~\cite{greylyn2014,bian2021un,li2021on,fang2026hadamard,clement2019thesis}, which writes each matrix as a word over the generators. Completeness follows by proving that every circuit can be transformed into its normal form using the rewrite rules. By soundness and uniqueness, $C_1$ and $C_2$ have the same normal form $N$. Reversing the path from $C_2$ to $N$ and concatenating it with the path from $C_1$ to $N$ then gives the desired path of rewrites.

The exact synthesis algorithms used by the first strategy consider groups of $n\times n$ matrices, such as $O_n(\Z[1/2])$ and $U_n(\Z[1/2,i])$, rather than circuits (the first block of \Cref{tab:corpus}). Their presentations by $m$-level matrices are stated and proved for every $n$. A circuit completeness result on $k$ qubits uses only the case $n=2^k$. 
For completeness proofs based on exact synthesis, the induction argument is the same in every formalization, so each such proof only has to relate the steps of its own algorithm, which reduces a matrix to the identity, to the rewrite rules. This separates the algorithm-specific case analysis, the main work in each formalization, from the common completeness proof. 

\Cref{fig:translation} illustrates the second strategy, which uses an already complete rule set $\mathcal{T}$ over a different gate set $\mathcal{G}'$~\cite{bian2023cliffordt2,bian2023cliffordcs3,clement2026realcliffordch,amy2024toffoli,blake2026simpler,clement2023complete,clement2024extensions,delorme2026control,schober2026control,blake2026qudit}. Here, $E$ and $D$ translate circuits from $\mathcal{G}$ to $\mathcal{G}'$ and back, replacing each gate with a circuit over the other gate set. Both $E$ and $D$ preserve circuit composition and the underlying matrix. Hence $C_1'=E(C_1)$ and $C_2'=E(C_2)$ have the same matrix, so completeness of $\mathcal{T}$ gives $C_1'\rewrites{\mathcal{T}}C_2'$. To transfer completeness from $\mathcal{T}$ to $\mathcal{R}$, we first show that every rule of $\mathcal{T}$, translated by $D$, can be derived using $\mathcal{R}$. We can then replace each step of these rewrites by its translated derivation, giving $D(C_1')\rewrites{\mathcal{R}}D(C_2')$. 
It then remains to derive $C_j\rewrites{\mathcal{R}}D(C_j')$ for $j\in\{1,2\}$, for which it suffices to derive the round-trip rewrites $g\rewrites{\mathcal{R}}D(E(g))$ for each $g\in\mathcal{G}$.
Sometimes the two strategies are combined, as in~\citet{li2021on}, who extend their presentation of $O_n(\Z[1/2])$ to the group $L_n$ of orthogonal matrices $M/\sqrt2^{\,q}$, where $M$ is an integer matrix and $q\ge0$.

Starting from a complete rule set, we can remove a redundant rule by deriving it from the other rules, thereby preserving completeness. To show that the resulting rule set is minimal it suffices to give for each remaining rule $r$ another compositional interpretation of circuits (not necessarily into matrices) that every other rule preserves but $r$ does not. Any derivation using the other rules preserves this interpretation, so $r$ cannot be derived from them~\cite{clement2024minimal,blake2026simpler}.

\begin{code}[hide]%
\>[0]\AgdaKeyword{module}\AgdaSpace{}%
\AgdaModule{pldi.lagda.app-permutations}\AgdaSpace{}%
\AgdaKeyword{where}\<%
\\
\\[\AgdaEmptyExtraSkip]%
\>[0]\AgdaKeyword{open}\AgdaSpace{}%
\AgdaKeyword{import}\AgdaSpace{}%
\AgdaModule{Data.Nat}\AgdaSpace{}%
\AgdaKeyword{using}\AgdaSpace{}%
\AgdaSymbol{(}\AgdaDatatype{ℕ}\AgdaSpace{}%
\AgdaSymbol{;}\AgdaSpace{}%
\AgdaInductiveConstructor{suc}\AgdaSymbol{)}\<%
\\
\>[0]\AgdaKeyword{open}\AgdaSpace{}%
\AgdaKeyword{import}\AgdaSpace{}%
\AgdaModule{Data.Product}\AgdaSpace{}%
\AgdaKeyword{using}\AgdaSpace{}%
\AgdaSymbol{(}\AgdaOperator{\AgdaFunction{\AgdaUnderscore{}×\AgdaUnderscore{}}}\AgdaSpace{}%
\AgdaSymbol{;}\AgdaSpace{}%
\AgdaOperator{\AgdaInductiveConstructor{\AgdaUnderscore{},\AgdaUnderscore{}}}\AgdaSpace{}%
\AgdaSymbol{;}\AgdaSpace{}%
\AgdaField{proj₁}\AgdaSpace{}%
\AgdaSymbol{;}\AgdaSpace{}%
\AgdaField{proj₂}\AgdaSymbol{)}\<%
\\
\>[0]\AgdaKeyword{open}\AgdaSpace{}%
\AgdaKeyword{import}\AgdaSpace{}%
\AgdaModule{Data.Unit}\AgdaSpace{}%
\AgdaKeyword{using}\AgdaSpace{}%
\AgdaSymbol{(}\AgdaRecord{⊤}\AgdaSymbol{)}\<%
\\
\>[0]\AgdaKeyword{open}\AgdaSpace{}%
\AgdaKeyword{import}\AgdaSpace{}%
\AgdaModule{Level}\AgdaSpace{}%
\AgdaKeyword{using}\AgdaSpace{}%
\AgdaSymbol{(}\AgdaFunction{0ℓ}\AgdaSpace{}%
\AgdaSymbol{;}\AgdaSpace{}%
\AgdaPostulate{Level}\AgdaSpace{}%
\AgdaSymbol{;}\AgdaSpace{}%
\AgdaOperator{\AgdaPrimitive{\AgdaUnderscore{}⊔\AgdaUnderscore{}}}\AgdaSymbol{)}\<%
\\
\>[0]\AgdaKeyword{open}\AgdaSpace{}%
\AgdaKeyword{import}\AgdaSpace{}%
\AgdaModule{Relation.Binary}\AgdaSpace{}%
\AgdaKeyword{using}\AgdaSpace{}%
\AgdaSymbol{(}\AgdaFunction{Rel}\AgdaSymbol{)}\<%
\\
\>[0]\AgdaKeyword{open}\AgdaSpace{}%
\AgdaKeyword{import}\AgdaSpace{}%
\AgdaModule{Algebra.Bundles}\AgdaSpace{}%
\AgdaKeyword{using}\AgdaSpace{}%
\AgdaSymbol{(}\AgdaRecord{Group}\AgdaSymbol{)}\<%
\\
\\[\AgdaEmptyExtraSkip]%
\>[0]\AgdaKeyword{open}\AgdaSpace{}%
\AgdaKeyword{import}\AgdaSpace{}%
\AgdaModule{Notations}\AgdaSpace{}%
\AgdaKeyword{using}\AgdaSpace{}%
\AgdaSymbol{(}\AgdaInductiveConstructor{₁₊}\AgdaSpace{}%
\AgdaSymbol{;}\AgdaSpace{}%
\AgdaInductiveConstructor{₂₊}\AgdaSpace{}%
\AgdaSymbol{;}\AgdaSpace{}%
\AgdaInductiveConstructor{₃₊}\AgdaSymbol{)}\<%
\\
\>[0]\AgdaKeyword{open}\AgdaSpace{}%
\AgdaKeyword{import}\AgdaSpace{}%
\AgdaModule{Word.Base}\AgdaSpace{}%
\AgdaKeyword{using}\AgdaSpace{}%
\AgdaSymbol{(}\AgdaDatatype{Word}\AgdaSpace{}%
\AgdaSymbol{;}\AgdaSpace{}%
\AgdaFunction{WRel}\AgdaSpace{}%
\AgdaSymbol{;}\AgdaSpace{}%
\AgdaOperator{\AgdaInductiveConstructor{[\AgdaUnderscore{}]ʷ}}\AgdaSpace{}%
\AgdaSymbol{;}\AgdaSpace{}%
\AgdaInductiveConstructor{ε}\AgdaSpace{}%
\AgdaSymbol{;}\AgdaSpace{}%
\AgdaOperator{\AgdaInductiveConstructor{\AgdaUnderscore{}•\AgdaUnderscore{}}}\AgdaSpace{}%
\AgdaSymbol{;}\AgdaSpace{}%
\AgdaFunction{wmap}\AgdaSymbol{)}\<%
\\
\>[0]\AgdaKeyword{open}\AgdaSpace{}%
\AgdaKeyword{import}\AgdaSpace{}%
\AgdaModule{Presentation.GroupLike}\AgdaSpace{}%
\AgdaKeyword{using}\AgdaSpace{}%
\AgdaSymbol{(}\AgdaFunction{Grouplike}\AgdaSymbol{)}\<%
\\
\>[0]\AgdaKeyword{open}\AgdaSpace{}%
\AgdaKeyword{import}\AgdaSpace{}%
\AgdaModule{Examples.Groups.Symmetric.Semantics}\AgdaSpace{}%
\AgdaKeyword{using}\AgdaSpace{}%
\AgdaSymbol{(}\AgdaFunction{Permutation′-group}\AgdaSymbol{)}\<%
\\
\>[0]\AgdaKeyword{import}\AgdaSpace{}%
\AgdaModule{Examples.Groups.Symmetric.Presentation}\AgdaSpace{}%
\AgdaSymbol{as}\AgdaSpace{}%
\AgdaModule{SymPres}\<%
\\
\\[\AgdaEmptyExtraSkip]%
\>[0]\AgdaKeyword{private}\AgdaSpace{}%
\AgdaKeyword{variable}\<%
\\
\>[0][@{}l@{\AgdaIndent{0}}]%
\>[2]\AgdaGeneralizable{n}\AgdaSpace{}%
\AgdaSymbol{:}\AgdaSpace{}%
\AgdaDatatype{ℕ}\<%
\\
\>[2]\AgdaGeneralizable{a}\AgdaSpace{}%
\AgdaGeneralizable{ℓ}\AgdaSpace{}%
\AgdaSymbol{:}\AgdaSpace{}%
\AgdaPostulate{Level}\<%
\\
\>[2]\AgdaGeneralizable{X}\AgdaSpace{}%
\AgdaSymbol{:}\AgdaSpace{}%
\AgdaPrimitive{Set}\<%
\\
\\[\AgdaEmptyExtraSkip]%
\>[0]\AgdaKeyword{postulate}\<%
\\
\>[0][@{}l@{\AgdaIndent{0}}]%
\>[2]\AgdaPostulate{proof-elided}\AgdaSpace{}%
\AgdaSymbol{:}\AgdaSpace{}%
\AgdaSymbol{∀}\AgdaSpace{}%
\AgdaSymbol{\{}\AgdaBound{ℓ}\AgdaSymbol{\}}\AgdaSpace{}%
\AgdaSymbol{\{}\AgdaBound{A}\AgdaSpace{}%
\AgdaSymbol{:}\AgdaSpace{}%
\AgdaPrimitive{Set}\AgdaSpace{}%
\AgdaBound{ℓ}\AgdaSymbol{\}}\AgdaSpace{}%
\AgdaSymbol{→}\AgdaSpace{}%
\AgdaBound{A}\<%
\\
\>[2]\AgdaPostulate{IsGroupIsomorphism}\AgdaSpace{}%
\AgdaSymbol{:}\AgdaSpace{}%
\AgdaSymbol{\{}\AgdaBound{G}\AgdaSpace{}%
\AgdaSymbol{:}\AgdaSpace{}%
\AgdaRecord{Group}\AgdaSpace{}%
\AgdaGeneralizable{a}\AgdaSpace{}%
\AgdaGeneralizable{ℓ}\AgdaSymbol{\}}\AgdaSpace{}%
\AgdaSymbol{→}\AgdaSpace{}%
\AgdaSymbol{(}\AgdaDatatype{Word}\AgdaSpace{}%
\AgdaGeneralizable{X}\AgdaSpace{}%
\AgdaSymbol{→}\AgdaSpace{}%
\AgdaField{Group.Carrier}\AgdaSpace{}%
\AgdaBound{G}\AgdaSymbol{)}\AgdaSpace{}%
\AgdaSymbol{→}\AgdaSpace{}%
\AgdaPrimitive{Set}\AgdaSpace{}%
\AgdaSymbol{(}\AgdaGeneralizable{a}\AgdaSpace{}%
\AgdaOperator{\AgdaPrimitive{⊔}}\AgdaSpace{}%
\AgdaGeneralizable{ℓ}\AgdaSymbol{)}\<%
\end{code}
\section{The EquaCert Framework}\label{sec:form}

EquaCert is an extension of an existing library for verifying
completeness of circuit equational theories~\cite{bian2027popl}. We
first introduce the basics through an example and then explain our
extensions. The example is the presentation of the symmetric group through circuits
of swap gates, which shows how gates, relations,
semantics, completeness, and presentations are defined in code.
\subsection{Gates, Generators, and Circuits}\label{app:sn-gates}

A gate set is a family $\aid{Gate} : \mathbb{N} \to \mathsf{Set}$
giving, for each arity, the gates of that arity; for permutation
circuits there is one gate, on two wires (the swap). A generic wrapper $\aid{Gen}$
turns any such family into wire-indexed \emph{generators}: a gate
placed at the bottom of the wires, or a generator shifted up by one
wire.

\begin{code}%
\>[0]\AgdaKeyword{data}\AgdaSpace{}%
\AgdaDatatype{Gate}\AgdaSpace{}%
\AgdaSymbol{:}\AgdaSpace{}%
\AgdaDatatype{ℕ}\AgdaSpace{}%
\AgdaSymbol{→}\AgdaSpace{}%
\AgdaPrimitive{Set}\AgdaSpace{}%
\AgdaKeyword{where}\<%
\\
\>[0][@{}l@{\AgdaIndent{0}}]%
\>[2]\AgdaInductiveConstructor{σ-gate}\AgdaSpace{}%
\AgdaSymbol{:}\AgdaSpace{}%
\AgdaDatatype{Gate}\AgdaSpace{}%
\AgdaNumber{2}\<%
\\
\>[0]\AgdaKeyword{data}\AgdaSpace{}%
\AgdaDatatype{Gen}\AgdaSpace{}%
\AgdaSymbol{:}\AgdaSpace{}%
\AgdaDatatype{ℕ}\AgdaSpace{}%
\AgdaSymbol{→}\AgdaSpace{}%
\AgdaPrimitive{Set}\AgdaSpace{}%
\AgdaKeyword{where}\<%
\\
\>[0][@{}l@{\AgdaIndent{0}}]%
\>[2]\AgdaInductiveConstructor{gate₁}\AgdaSpace{}%
\AgdaSymbol{:}\AgdaSpace{}%
\AgdaDatatype{Gate}\AgdaSpace{}%
\AgdaNumber{1}\AgdaSpace{}%
\AgdaSymbol{→}\AgdaSpace{}%
\AgdaDatatype{Gen}\AgdaSpace{}%
\AgdaSymbol{(}\AgdaInductiveConstructor{₁₊}\AgdaSpace{}%
\AgdaGeneralizable{n}\AgdaSymbol{)}%
\>[34]\AgdaComment{--\ a\ 1-ary\ gate\ on\ the\ bottom\ wire}\<%
\\
\>[2]\AgdaInductiveConstructor{gate₂}\AgdaSpace{}%
\AgdaSymbol{:}\AgdaSpace{}%
\AgdaDatatype{Gate}\AgdaSpace{}%
\AgdaNumber{2}\AgdaSpace{}%
\AgdaSymbol{→}\AgdaSpace{}%
\AgdaDatatype{Gen}\AgdaSpace{}%
\AgdaSymbol{(}\AgdaInductiveConstructor{₂₊}\AgdaSpace{}%
\AgdaGeneralizable{n}\AgdaSymbol{)}%
\>[34]\AgdaComment{--\ a\ 2-ary\ gate\ on\ the\ bottom\ two\ wires}\<%
\\
\>[2]\AgdaOperator{\AgdaInductiveConstructor{\AgdaUnderscore{}↥}}%
\>[7]\AgdaSymbol{:}\AgdaSpace{}%
\AgdaDatatype{Gen}\AgdaSpace{}%
\AgdaGeneralizable{n}\AgdaSpace{}%
\AgdaSymbol{→}\AgdaSpace{}%
\AgdaDatatype{Gen}\AgdaSpace{}%
\AgdaSymbol{(}\AgdaInductiveConstructor{₁₊}\AgdaSpace{}%
\AgdaGeneralizable{n}\AgdaSymbol{)}%
\>[34]\AgdaComment{--\ the\ same\ generator,\ one\ wire\ higher}\<%
\end{code}
\begin{code}[hide]%
\>[0]\AgdaFunction{Circuit}\AgdaSpace{}%
\AgdaSymbol{:}\AgdaSpace{}%
\AgdaDatatype{ℕ}\AgdaSpace{}%
\AgdaSymbol{→}\AgdaSpace{}%
\AgdaPrimitive{Set}\<%
\\
\>[0]\AgdaFunction{Circuit}\AgdaSpace{}%
\AgdaBound{n}\AgdaSpace{}%
\AgdaSymbol{=}\AgdaSpace{}%
\AgdaDatatype{Word}\AgdaSpace{}%
\AgdaSymbol{(}\AgdaDatatype{Gen}\AgdaSpace{}%
\AgdaBound{n}\AgdaSymbol{)}\<%
\\
\\[\AgdaEmptyExtraSkip]%
\>[0]\AgdaFunction{CRel}\AgdaSpace{}%
\AgdaSymbol{:}\AgdaSpace{}%
\AgdaDatatype{ℕ}\AgdaSpace{}%
\AgdaSymbol{→}\AgdaSpace{}%
\AgdaPrimitive{Set₁}\<%
\\
\>[0]\AgdaFunction{CRel}\AgdaSpace{}%
\AgdaBound{n}\AgdaSpace{}%
\AgdaSymbol{=}\AgdaSpace{}%
\AgdaFunction{Rel}\AgdaSpace{}%
\AgdaSymbol{(}\AgdaFunction{Circuit}\AgdaSpace{}%
\AgdaBound{n}\AgdaSymbol{)}\AgdaSpace{}%
\AgdaFunction{0ℓ}\<%
\\
\\[\AgdaEmptyExtraSkip]%
\>[0]\AgdaOperator{\AgdaFunction{\AgdaUnderscore{}↑}}\AgdaSpace{}%
\AgdaSymbol{:}\AgdaSpace{}%
\AgdaFunction{Circuit}\AgdaSpace{}%
\AgdaGeneralizable{n}\AgdaSpace{}%
\AgdaSymbol{→}\AgdaSpace{}%
\AgdaFunction{Circuit}\AgdaSpace{}%
\AgdaSymbol{(}\AgdaInductiveConstructor{₁₊}\AgdaSpace{}%
\AgdaGeneralizable{n}\AgdaSymbol{)}\<%
\\
\>[0]\AgdaOperator{\AgdaFunction{\AgdaUnderscore{}↑}}\AgdaSpace{}%
\AgdaSymbol{=}\AgdaSpace{}%
\AgdaFunction{wmap}\AgdaSpace{}%
\AgdaOperator{\AgdaInductiveConstructor{\AgdaUnderscore{}↥}}\<%
\\
\\[\AgdaEmptyExtraSkip]%
\>[0]\AgdaKeyword{pattern}\AgdaSpace{}%
\AgdaInductiveConstructor{σ-gen}\AgdaSpace{}%
\AgdaSymbol{=}\AgdaSpace{}%
\AgdaInductiveConstructor{gate₂}\AgdaSpace{}%
\AgdaInductiveConstructor{σ-gate}\<%
\\
\\[\AgdaEmptyExtraSkip]%
\>[0]\AgdaFunction{σ}\AgdaSpace{}%
\AgdaSymbol{:}\AgdaSpace{}%
\AgdaFunction{Circuit}\AgdaSpace{}%
\AgdaSymbol{(}\AgdaInductiveConstructor{₂₊}\AgdaSpace{}%
\AgdaGeneralizable{n}\AgdaSymbol{)}\<%
\\
\>[0]\AgdaFunction{σ}\AgdaSpace{}%
\AgdaSymbol{=}\AgdaSpace{}%
\AgdaOperator{\AgdaInductiveConstructor{[}}\AgdaSpace{}%
\AgdaInductiveConstructor{σ-gen}\AgdaSpace{}%
\AgdaOperator{\AgdaInductiveConstructor{]ʷ}}\<%
\\
\\[\AgdaEmptyExtraSkip]%
\>[0]\AgdaKeyword{infix}\AgdaSpace{}%
\AgdaNumber{4}\AgdaSpace{}%
\AgdaOperator{\AgdaDatatype{\AgdaUnderscore{}SRel,\AgdaUnderscore{}===\AgdaUnderscore{}}}\AgdaSpace{}%
\AgdaOperator{\AgdaDatatype{\AgdaUnderscore{}VRel,\AgdaUnderscore{}===\AgdaUnderscore{}}}\AgdaSpace{}%
\AgdaOperator{\AgdaPostulate{\AgdaUnderscore{}≈\AgdaUnderscore{}}}\<%
\\
\>[0]\AgdaKeyword{infixr}\AgdaSpace{}%
\AgdaNumber{10}\AgdaSpace{}%
\AgdaOperator{\AgdaInductiveConstructor{σ•\AgdaUnderscore{}}}\<%
\\
\\[\AgdaEmptyExtraSkip]%
\>[0]\AgdaKeyword{private}\AgdaSpace{}%
\AgdaKeyword{variable}\<%
\\
\>[0][@{}l@{\AgdaIndent{0}}]%
\>[2]\AgdaGeneralizable{w}\AgdaSpace{}%
\AgdaGeneralizable{v}\AgdaSpace{}%
\AgdaSymbol{:}\AgdaSpace{}%
\AgdaFunction{Circuit}\AgdaSpace{}%
\AgdaGeneralizable{n}\<%
\\
\\[\AgdaEmptyExtraSkip]%
\>[0]\AgdaKeyword{postulate}\<%
\\
\>[0][@{}l@{\AgdaIndent{0}}]%
\>[2]\AgdaOperator{\AgdaPostulate{\AgdaUnderscore{}≈\AgdaUnderscore{}}}\AgdaSpace{}%
\AgdaSymbol{:}\AgdaSpace{}%
\AgdaFunction{Circuit}\AgdaSpace{}%
\AgdaGeneralizable{n}\AgdaSpace{}%
\AgdaSymbol{→}\AgdaSpace{}%
\AgdaFunction{Circuit}\AgdaSpace{}%
\AgdaGeneralizable{n}\AgdaSpace{}%
\AgdaSymbol{→}\AgdaSpace{}%
\AgdaPrimitive{Set}\<%
\end{code}

Here $n$ is an uninstantiated parameter, so $\aid{gate₂}\;\aid{σ-gate}$
is a generator at any width from two upward.  An $n$-wire
\emph{circuit} is a word of generators,
$\aid{Circuit}\;n = \aid{Word}\;(\aid{Gen}\;n)$, which is either a single
generator $[\,g\,]$\aid{ʷ}, the empty circuit \aid{ε}, or a sequential
composition $c \aidop{•} c'$.  We write $\sigma$ for the one-letter
circuit $[\,\aid{gate₂}\;\aid{σ-gate}\;]$\aid{ʷ} and $c\;{\uparrow}$
for $c$ shifted up one wire. Read diagrammatically, with wires drawn
bottom-up and a word drawn left to right as written, $\sigma$ is a
crossing of the bottom two wires, $\sigma\;{\uparrow}$ the same
crossing one wire higher, and
$\sigma \aidop{•} \sigma\;{\uparrow} \aidop{•} \sigma$ the three-wire
braid on the left of the \aid{yang-baxter} equation drawn beside its
axiom below.

\subsection{Relations and Structural
  Relations}\label{app:sn-relations}

Relations are defined as a family of pairs indexed by the wire count, corresponding to the
uninstantiated $n$. We make a distinction between relations specific to
the circuit family, and structural relations that hold for every circuit family.
One relation covers every
width at which the relation fits. 
If we want to write ``$w = v$ is an axiom on $n$ wires''
we write $n\;\aid{SRel,}\;w \aidrel{===} v$.
This looks as follows in Agda:

\begin{center}
\begin{minipage}[c]{0.58\linewidth}
\begingroup\setlength{\mathindent}{0pt}
\begin{code}%
\>[0]\AgdaKeyword{data}\AgdaSpace{}%
\AgdaOperator{\AgdaDatatype{\AgdaUnderscore{}SRel,\AgdaUnderscore{}===\AgdaUnderscore{}}}\AgdaSpace{}%
\AgdaSymbol{:}\AgdaSpace{}%
\AgdaSymbol{(}\AgdaBound{n}\AgdaSpace{}%
\AgdaSymbol{:}\AgdaSpace{}%
\AgdaDatatype{ℕ}\AgdaSymbol{)}\AgdaSpace{}%
\AgdaSymbol{→}\AgdaSpace{}%
\AgdaFunction{WRel}\AgdaSpace{}%
\AgdaSymbol{(}\AgdaDatatype{Gen}\AgdaSpace{}%
\AgdaBound{n}\AgdaSymbol{)}\AgdaSpace{}%
\AgdaKeyword{where}\<%
\\
\>[0][@{}l@{\AgdaIndent{0}}]%
\>[2]\AgdaInductiveConstructor{order}%
\>[14]\AgdaSymbol{:}\AgdaSpace{}%
\AgdaSymbol{(}\AgdaInductiveConstructor{₂₊}\AgdaSpace{}%
\AgdaGeneralizable{n}\AgdaSymbol{)}\AgdaSpace{}%
\AgdaOperator{\AgdaDatatype{SRel,}}\AgdaSpace{}%
\AgdaFunction{σ}\AgdaSpace{}%
\AgdaOperator{\AgdaInductiveConstructor{•}}\AgdaSpace{}%
\AgdaFunction{σ}\AgdaSpace{}%
\AgdaOperator{\AgdaDatatype{===}}\AgdaSpace{}%
\AgdaInductiveConstructor{ε}\<%
\\
\>[2]\AgdaInductiveConstructor{yang-baxter}\AgdaSpace{}%
\AgdaSymbol{:}\AgdaSpace{}%
\AgdaSymbol{(}\AgdaInductiveConstructor{₃₊}\AgdaSpace{}%
\AgdaGeneralizable{n}\AgdaSymbol{)}\AgdaSpace{}%
\AgdaOperator{\AgdaDatatype{SRel,}}\AgdaSpace{}%
\AgdaFunction{σ}\AgdaSpace{}%
\AgdaOperator{\AgdaInductiveConstructor{•}}\AgdaSpace{}%
\AgdaFunction{σ}\AgdaSpace{}%
\AgdaOperator{\AgdaFunction{↑}}\AgdaSpace{}%
\AgdaOperator{\AgdaInductiveConstructor{•}}\AgdaSpace{}%
\AgdaFunction{σ}\AgdaSpace{}%
\AgdaOperator{\AgdaDatatype{===}}\AgdaSpace{}%
\AgdaFunction{σ}\AgdaSpace{}%
\AgdaOperator{\AgdaFunction{↑}}\AgdaSpace{}%
\AgdaOperator{\AgdaInductiveConstructor{•}}\AgdaSpace{}%
\AgdaFunction{σ}\AgdaSpace{}%
\AgdaOperator{\AgdaInductiveConstructor{•}}\AgdaSpace{}%
\AgdaFunction{σ}\AgdaSpace{}%
\AgdaOperator{\AgdaFunction{↑}}\<%
\end{code}
\endgroup
\end{minipage}\hspace{2.5em}%
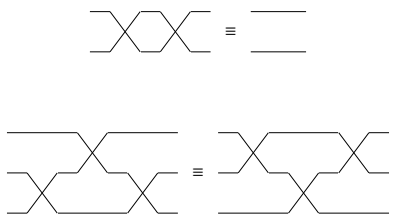
\begin{minipage}[c]{0.28\linewidth}\centering
  $\vcenter{\hbox{\scalebox{0.35}{{\tikzstyle{every picture}=[qtikzfig]\begin{tikzpicture}
\path [use as bounding box] (-0.3, -1.0) rectangle (11.55, 3.7);
\begin{pgfonlayer}{nodelayer}
\node [style=none] (n0y00tl) at (1.0, 2.0) {$$};
\node [style=none] (n0y00bl) at (1.0, 0.0) {$$};
\node [style=none] (n0y00br) at (2.5, 0.0) {$$};
\node [style=none] (n0y00tr) at (2.5, 2.0) {$$};
\node [style=none] (n0y00ftl) at (1.0, 2.15) {};
\node [style=none] (n0y00fbr) at (2.5, -0.15) {};
\node [style=none] (n0y01tl) at (3.5, 2.0) {$$};
\node [style=none] (n0y01bl) at (3.5, 0.0) {$$};
\node [style=none] (n0y01br) at (5.0, 0.0) {$$};
\node [style=none] (n0y01tr) at (5.0, 2.0) {$$};
\node [style=none] (n0y01ftl) at (3.5, 2.15) {};
\node [style=none] (n0y01fbr) at (5.0, -0.15) {};
\node [style=none] (lm0el00) at (0.0, 0.0){};
\node [style=none] (lm0el10) at (0.0, 2.0){};
\node [style=none] (lm0er00) at (6.0, 0.0){};
\node [style=none] (lm0er10) at (6.0, 2.0){};
\end{pgfonlayer}
\begin{pgfonlayer}{edgelayer}
\draw (lm0el00.center) to (lm0er00.center);
\draw (lm0el10.center) to (lm0er10.center);
\fill [white] (n0y00ftl.center) rectangle (n0y00fbr.center);
\draw (n0y00bl.center) to (n0y00tr.center);
\draw (n0y00tl.center) to (n0y00br.center);
\fill [white] (n0y01ftl.center) rectangle (n0y01fbr.center);
\draw (n0y01bl.center) to (n0y01tr.center);
\draw (n0y01tl.center) to (n0y01br.center);
\end{pgfonlayer}
\node [style=none] (equiv) at (7.0, 1.0) {$\equiv$};
\begin{pgfonlayer}{nodelayer}
\node [style=none] (lm8el00) at (8.0, 0.0){};
\node [style=none] (lm8el10) at (8.0, 2.0){};
\node [style=none] (lm8er00) at (10.75, 0.0){};
\node [style=none] (lm8er10) at (10.75, 2.0){};
\end{pgfonlayer}
\begin{pgfonlayer}{edgelayer}
\draw (lm8el00.center) to (lm8er00.center);
\draw (lm8el10.center) to (lm8er10.center);
\end{pgfonlayer}
\end{tikzpicture}
}}}}$\\[4pt]
  $\vcenter{\hbox{\scalebox{0.35}{{\tikzstyle{every picture}=[qtikzfig]\begin{tikzpicture}
\path [use as bounding box] (-0.3, -1.0) rectangle (19.8, 5.7);
\begin{pgfonlayer}{nodelayer}
\node [style=none] (n0y00tl) at (1.0, 2.0) {$$};
\node [style=none] (n0y00bl) at (1.0, 0.0) {$$};
\node [style=none] (n0y00br) at (2.5, 0.0) {$$};
\node [style=none] (n0y00tr) at (2.5, 2.0) {$$};
\node [style=none] (n0y00ftl) at (1.0, 2.15) {};
\node [style=none] (n0y00fbr) at (2.5, -0.15) {};
\node [style=none] (n0y01tl) at (3.5, 4.0) {$$};
\node [style=none] (n0y01bl) at (3.5, 2.0) {$$};
\node [style=none] (n0y01br) at (5.0, 2.0) {$$};
\node [style=none] (n0y01tr) at (5.0, 4.0) {$$};
\node [style=none] (n0y01ftl) at (3.5, 4.15) {};
\node [style=none] (n0y01fbr) at (5.0, 1.85) {};
\node [style=none] (n0y02tl) at (6.0, 2.0) {$$};
\node [style=none] (n0y02bl) at (6.0, 0.0) {$$};
\node [style=none] (n0y02br) at (7.5, 0.0) {$$};
\node [style=none] (n0y02tr) at (7.5, 2.0) {$$};
\node [style=none] (n0y02ftl) at (6.0, 2.15) {};
\node [style=none] (n0y02fbr) at (7.5, -0.15) {};
\node [style=none] (lm0el00) at (0.0, 0.0){};
\node [style=none] (lm0el10) at (0.0, 2.0){};
\node [style=none] (lm0el20) at (0.0, 4.0){};
\node [style=none] (lm0er00) at (8.5, 0.0){};
\node [style=none] (lm0er10) at (8.5, 2.0){};
\node [style=none] (lm0er20) at (8.5, 4.0){};
\end{pgfonlayer}
\begin{pgfonlayer}{edgelayer}
\draw (lm0el00.center) to (lm0er00.center);
\draw (lm0el10.center) to (lm0er10.center);
\draw (lm0el20.center) to (lm0er20.center);
\fill [white] (n0y00ftl.center) rectangle (n0y00fbr.center);
\draw (n0y00bl.center) to (n0y00tr.center);
\draw (n0y00tl.center) to (n0y00br.center);
\fill [white] (n0y01ftl.center) rectangle (n0y01fbr.center);
\draw (n0y01bl.center) to (n0y01tr.center);
\draw (n0y01tl.center) to (n0y01br.center);
\fill [white] (n0y02ftl.center) rectangle (n0y02fbr.center);
\draw (n0y02bl.center) to (n0y02tr.center);
\draw (n0y02tl.center) to (n0y02br.center);
\end{pgfonlayer}
\node [style=none] (equiv) at (9.5, 2.0) {$\equiv$};
\begin{pgfonlayer}{nodelayer}
\node [style=none] (n10y00tl) at (11.5, 4.0) {$$};
\node [style=none] (n10y00bl) at (11.5, 2.0) {$$};
\node [style=none] (n10y00br) at (13.0, 2.0) {$$};
\node [style=none] (n10y00tr) at (13.0, 4.0) {$$};
\node [style=none] (n10y00ftl) at (11.5, 4.15) {};
\node [style=none] (n10y00fbr) at (13.0, 1.85) {};
\node [style=none] (n10y01tl) at (14.0, 2.0) {$$};
\node [style=none] (n10y01bl) at (14.0, 0.0) {$$};
\node [style=none] (n10y01br) at (15.5, 0.0) {$$};
\node [style=none] (n10y01tr) at (15.5, 2.0) {$$};
\node [style=none] (n10y01ftl) at (14.0, 2.15) {};
\node [style=none] (n10y01fbr) at (15.5, -0.15) {};
\node [style=none] (n10y02tl) at (16.5, 4.0) {$$};
\node [style=none] (n10y02bl) at (16.5, 2.0) {$$};
\node [style=none] (n10y02br) at (18.0, 2.0) {$$};
\node [style=none] (n10y02tr) at (18.0, 4.0) {$$};
\node [style=none] (n10y02ftl) at (16.5, 4.15) {};
\node [style=none] (n10y02fbr) at (18.0, 1.85) {};
\node [style=none] (lm10el00) at (10.5, 0.0){};
\node [style=none] (lm10el10) at (10.5, 2.0){};
\node [style=none] (lm10el20) at (10.5, 4.0){};
\node [style=none] (lm10er00) at (19.0, 0.0){};
\node [style=none] (lm10er10) at (19.0, 2.0){};
\node [style=none] (lm10er20) at (19.0, 4.0){};
\end{pgfonlayer}
\begin{pgfonlayer}{edgelayer}
\draw (lm10el00.center) to (lm10er00.center);
\draw (lm10el10.center) to (lm10er10.center);
\draw (lm10el20.center) to (lm10er20.center);
\fill [white] (n10y00ftl.center) rectangle (n10y00fbr.center);
\draw (n10y00bl.center) to (n10y00tr.center);
\draw (n10y00tl.center) to (n10y00br.center);
\fill [white] (n10y01ftl.center) rectangle (n10y01fbr.center);
\draw (n10y01bl.center) to (n10y01tr.center);
\draw (n10y01tl.center) to (n10y01br.center);
\fill [white] (n10y02ftl.center) rectangle (n10y02fbr.center);
\draw (n10y02bl.center) to (n10y02tr.center);
\draw (n10y02tl.center) to (n10y02br.center);
\end{pgfonlayer}
\end{tikzpicture}
}}}}$
\end{minipage}
\end{center}

\noindent Note that Agda names may be mixfix: each
underscore in \aid{{\_}SRel,{\_}==={\_}} marks an argument position.
These two axioms are two thirds of the Coxeter presentation
of $S_n$: $\sigma^2 = \varepsilon$ and the braid relation.  
The third Coxeter relation, that swaps on disjoint wires commute, is not specific
to permutations. It is one of the relations every circuit theory
needs, whatever its gates.  In code, \aid{Lift-Relation} extends any
relation family with the structural relations to the full relation set
\aid{{\_}VRel,{\_}==={\_}}:

\begin{code}%
\>[0]\AgdaKeyword{data}\AgdaSpace{}%
\AgdaOperator{\AgdaDatatype{\AgdaUnderscore{}VRel,\AgdaUnderscore{}===\AgdaUnderscore{}}}\AgdaSpace{}%
\AgdaSymbol{:}\AgdaSpace{}%
\AgdaSymbol{(}\AgdaBound{n}\AgdaSpace{}%
\AgdaSymbol{:}\AgdaSpace{}%
\AgdaDatatype{ℕ}\AgdaSymbol{)}\AgdaSpace{}%
\AgdaSymbol{→}\AgdaSpace{}%
\AgdaFunction{CRel}\AgdaSpace{}%
\AgdaBound{n}\AgdaSpace{}%
\AgdaKeyword{where}\<%
\\
\>[0][@{}l@{\AgdaIndent{0}}]%
\>[2]\AgdaInductiveConstructor{srel}%
\>[8]\AgdaSymbol{:}\AgdaSpace{}%
\AgdaGeneralizable{n}\AgdaSpace{}%
\AgdaOperator{\AgdaDatatype{SRel,}}\AgdaSpace{}%
\AgdaGeneralizable{w}\AgdaSpace{}%
\AgdaOperator{\AgdaDatatype{===}}\AgdaSpace{}%
\AgdaGeneralizable{v}\AgdaSpace{}%
\AgdaSymbol{→}\AgdaSpace{}%
\AgdaGeneralizable{n}\AgdaSpace{}%
\AgdaOperator{\AgdaDatatype{VRel,}}\AgdaSpace{}%
\AgdaGeneralizable{w}\AgdaSpace{}%
\AgdaOperator{\AgdaDatatype{===}}\AgdaSpace{}%
\AgdaGeneralizable{v}\<%
\\
\>[2]\AgdaInductiveConstructor{cong↑}\AgdaSpace{}%
\AgdaSymbol{:}\AgdaSpace{}%
\AgdaGeneralizable{n}\AgdaSpace{}%
\AgdaOperator{\AgdaDatatype{VRel,}}\AgdaSpace{}%
\AgdaGeneralizable{w}\AgdaSpace{}%
\AgdaOperator{\AgdaDatatype{===}}\AgdaSpace{}%
\AgdaGeneralizable{v}\AgdaSpace{}%
\AgdaSymbol{→}\AgdaSpace{}%
\AgdaSymbol{(}\AgdaInductiveConstructor{₁₊}\AgdaSpace{}%
\AgdaGeneralizable{n}\AgdaSymbol{)}\AgdaSpace{}%
\AgdaOperator{\AgdaDatatype{VRel,}}\AgdaSpace{}%
\AgdaGeneralizable{w}\AgdaSpace{}%
\AgdaOperator{\AgdaFunction{↑}}\AgdaSpace{}%
\AgdaOperator{\AgdaDatatype{===}}\AgdaSpace{}%
\AgdaGeneralizable{v}\AgdaSpace{}%
\AgdaOperator{\AgdaFunction{↑}}\<%
\\
\>[2]\AgdaInductiveConstructor{comm₁}\AgdaSpace{}%
\AgdaSymbol{:}\AgdaSpace{}%
\AgdaSymbol{(}\AgdaBound{h}\AgdaSpace{}%
\AgdaSymbol{:}\AgdaSpace{}%
\AgdaDatatype{Gate}\AgdaSpace{}%
\AgdaNumber{1}\AgdaSymbol{)}\AgdaSpace{}%
\AgdaSymbol{(}\AgdaBound{g}\AgdaSpace{}%
\AgdaSymbol{:}\AgdaSpace{}%
\AgdaDatatype{Gen}\AgdaSpace{}%
\AgdaGeneralizable{n}\AgdaSymbol{)}\AgdaSpace{}%
\AgdaSymbol{→}\AgdaSpace{}%
\AgdaSymbol{(}\AgdaInductiveConstructor{₁₊}\AgdaSpace{}%
\AgdaGeneralizable{n}\AgdaSymbol{)}\AgdaSpace{}%
\AgdaOperator{\AgdaDatatype{VRel,}}\AgdaSpace{}%
\AgdaOperator{\AgdaInductiveConstructor{[}}\AgdaSpace{}%
\AgdaBound{g}\AgdaSpace{}%
\AgdaOperator{\AgdaInductiveConstructor{↥}}\AgdaSpace{}%
\AgdaOperator{\AgdaInductiveConstructor{]ʷ}}\AgdaSpace{}%
\AgdaOperator{\AgdaInductiveConstructor{•}}\AgdaSpace{}%
\AgdaOperator{\AgdaInductiveConstructor{[}}\AgdaSpace{}%
\AgdaInductiveConstructor{gate₁}\AgdaSpace{}%
\AgdaBound{h}\AgdaSpace{}%
\AgdaOperator{\AgdaInductiveConstructor{]ʷ}}\AgdaSpace{}%
\AgdaOperator{\AgdaDatatype{===}}\AgdaSpace{}%
\AgdaOperator{\AgdaInductiveConstructor{[}}\AgdaSpace{}%
\AgdaInductiveConstructor{gate₁}\AgdaSpace{}%
\AgdaBound{h}\AgdaSpace{}%
\AgdaOperator{\AgdaInductiveConstructor{]ʷ}}\AgdaSpace{}%
\AgdaOperator{\AgdaInductiveConstructor{•}}\AgdaSpace{}%
\AgdaOperator{\AgdaInductiveConstructor{[}}\AgdaSpace{}%
\AgdaBound{g}\AgdaSpace{}%
\AgdaOperator{\AgdaInductiveConstructor{↥}}\AgdaSpace{}%
\AgdaOperator{\AgdaInductiveConstructor{]ʷ}}\<%
\\
\>[2]\AgdaInductiveConstructor{comm₂}\AgdaSpace{}%
\AgdaSymbol{:}\AgdaSpace{}%
\AgdaSymbol{(}\AgdaBound{h}\AgdaSpace{}%
\AgdaSymbol{:}\AgdaSpace{}%
\AgdaDatatype{Gate}\AgdaSpace{}%
\AgdaNumber{2}\AgdaSymbol{)}\AgdaSpace{}%
\AgdaSymbol{(}\AgdaBound{g}\AgdaSpace{}%
\AgdaSymbol{:}\AgdaSpace{}%
\AgdaDatatype{Gen}\AgdaSpace{}%
\AgdaGeneralizable{n}\AgdaSymbol{)}\AgdaSpace{}%
\AgdaSymbol{→}\AgdaSpace{}%
\AgdaSymbol{(}\AgdaInductiveConstructor{₂₊}\AgdaSpace{}%
\AgdaGeneralizable{n}\AgdaSymbol{)}\AgdaSpace{}%
\AgdaOperator{\AgdaDatatype{VRel,}}\AgdaSpace{}%
\AgdaOperator{\AgdaInductiveConstructor{[}}\AgdaSpace{}%
\AgdaBound{g}\AgdaSpace{}%
\AgdaOperator{\AgdaInductiveConstructor{↥}}\AgdaSpace{}%
\AgdaOperator{\AgdaInductiveConstructor{↥}}\AgdaSpace{}%
\AgdaOperator{\AgdaInductiveConstructor{]ʷ}}\AgdaSpace{}%
\AgdaOperator{\AgdaInductiveConstructor{•}}\AgdaSpace{}%
\AgdaOperator{\AgdaInductiveConstructor{[}}\AgdaSpace{}%
\AgdaInductiveConstructor{gate₂}\AgdaSpace{}%
\AgdaBound{h}\AgdaSpace{}%
\AgdaOperator{\AgdaInductiveConstructor{]ʷ}}\AgdaSpace{}%
\AgdaOperator{\AgdaDatatype{===}}\AgdaSpace{}%
\AgdaOperator{\AgdaInductiveConstructor{[}}\AgdaSpace{}%
\AgdaInductiveConstructor{gate₂}\AgdaSpace{}%
\AgdaBound{h}\AgdaSpace{}%
\AgdaOperator{\AgdaInductiveConstructor{]ʷ}}\AgdaSpace{}%
\AgdaOperator{\AgdaInductiveConstructor{•}}\AgdaSpace{}%
\AgdaOperator{\AgdaInductiveConstructor{[}}\AgdaSpace{}%
\AgdaBound{g}\AgdaSpace{}%
\AgdaOperator{\AgdaInductiveConstructor{↥}}\AgdaSpace{}%
\AgdaOperator{\AgdaInductiveConstructor{↥}}\AgdaSpace{}%
\AgdaOperator{\AgdaInductiveConstructor{]ʷ}}\<%
\end{code}

Here $\aid{WRel}\;(\aid{Gen}\;n)$ and $\aid{CRel}\;n$ both denote the
type of relations on $n$-wire circuits.
We use $\approx$ to denote the monoid congruence generated by
$n\;\aid{VRel,{\_}==={\_}}$, i.e., the least relation containing the
axioms and closed under reflexivity, symmetry, transitivity,
congruence of \aidop{•}, associativity, and the unit laws.

\subsection{Semantics, Soundness, Completeness, and
  Minimality}\label{app:sn-semantics}

\begin{figure}[!htbp]
\centering
\begingroup
\definecolor{scBlue}{HTML}{205886}
\definecolor{scGreen}{HTML}{32866B}
\definecolor{scGreenText}{HTML}{23674F}
\definecolor{scMint}{HTML}{EFF9F3}
\definecolor{scMintAccent}{HTML}{D1ECDE}
\definecolor{scInk}{HTML}{233447}
\begin{tikzpicture}[
  x=1cm,y=1cm,line cap=round,line join=round,
  sc arrow/.style={-{Stealth[length=1.6mm,width=1.4mm]},
    draw=scBlue,line width=.85pt},
  sc sound/.style={-{Stealth[length=1.7mm,width=1.5mm]},
    draw=scGreen,line width=1.1pt},
  sc card/.style={draw=scBlue!30,fill=white,rounded corners=1.5mm,
    line width=.6pt},
  sc title/.style={font=\sffamily\bfseries\fontsize{9}{10.5}\selectfont,
    text=scInk,align=center,inner sep=0pt,text width=5.7cm},
  sc text/.style={font=\sffamily\fontsize{7.7}{9.1}\selectfont,
    text=scInk,align=center,inner sep=0pt,text width=5.65cm},
  sc math/.style={font=\fontsize{10}{11.5}\selectfont,
    text=scInk,inner sep=0pt}
]
\fill[scMint,rounded corners=2.5mm] (0,.75) rectangle (6.22,7.85);
\fill[scBlue!4,rounded corners=2.5mm] (7.52,.75) rectangle (13.74,7.85);
\node[sc title,text=scGreenText] at (3.11,7.52)
  {(a) Soundness of $\mathcal R$};
\node[sc title,text=scBlue] at (10.63,7.52)
  {(b) Completeness of $\mathcal R$};

\path[draw=scGreen,fill=scMintAccent,rounded corners=1.8mm,line width=1.1pt]
  (.20,5.25) rectangle (6.02,7.10);
\node[sc title,text=scGreenText] at (3.11,6.81)
  {1. Interpret generators};
\node[sc text] at (3.11,6.43) {Gates or multi-level matrices};
\node[sc math,font=\fontsize{12}{13}\selectfont] at (3.11,6.00)
  {$g\longmapsto M_g\in U_n(\D[\omega])$};
\node[sc text,font=\sffamily\bfseries\fontsize{7.7}{9.1}\selectfont,
  text=scGreenText] at (3.11,5.55)
  {Uniform matrix semantics};
\draw[sc arrow] (3.11,5.25) -- (3.11,4.95);

\path[sc card] (.20,3.25) rectangle (6.02,4.95);
\node[sc title] at (3.11,4.62) {2. Lift to circuits / words};
\node[sc math] at (3.11,4.18)
  {$g_1\cdots g_k\quad\longmapsto\quad M_{g_1}\cdots M_{g_k}$};
\node[sc text] at (3.11,3.65)
  {Generic lifting handles\\composition and wire placement.};
\draw[sc arrow] (3.11,3.25) -- (3.11,2.95);

\path[sc card] (.20,1.00) rectangle (6.02,2.95);
\node[sc title] at (3.11,2.62) {3. Compare both sides of every rule};
\node[sc text] at (3.11,2.25) {For each $(C=C')\in\mathcal R$, check};
\node[sc math,font=\fontsize{12}{13}\selectfont] at (3.11,1.80)
  {$\llbracket C\rrbracket=\llbracket C'\rrbracket$};
\node[sc text,text=scGreenText,
  font=\sffamily\bfseries\fontsize{7.7}{9.1}\selectfont] at (3.11,1.28)
  {Every $\mathcal R$-rewrite preserves its matrix.};

\path[sc card] (7.72,5.25) rectangle (13.54,7.10);
\node[sc title] at (10.63,6.81) {1. Fix a complete reference set};
\node[sc math,font=\fontsize{12}{13}\selectfont] at (10.63,6.28)
  {$\mathcal T=\{A=B,\ldots\}$};
\node[sc text] at (10.63,5.72)
  {Known complete, possibly redundant;\\same language and matrix semantics as $\mathcal R$.};
\draw[sc arrow] (10.63,5.25) -- (10.63,4.95);

\path[sc card] (7.72,2.60) rectangle (13.54,4.95);
\node[sc title] at (10.63,4.62) {2. Derive every reference equation};
\node[sc text] at (10.63,4.20)
  {For every $(A=B)\in\mathcal T$, construct};
\node[sc math] at (8.40,3.62) {$A=C_0$};
\node[sc math] at (9.89,3.62) {$C_1$};
\node[sc math] at (10.97,3.62) {$\cdots$};
\node[sc math] at (12.53,3.62) {$C_k=B$};
\foreach \a/\b in {9.00/9.48,10.19/10.59,11.34/11.91} {
  \draw[{Stealth[length=1.1mm]}-{Stealth[length=1.1mm]},
    draw=scGreen,line width=.8pt] (\a,3.62) -- (\b,3.62);
  \node[font=\fontsize{7.5}{8.5}\selectfont,text=scGreenText,inner sep=0pt]
    at ({(\a+\b)/2},3.89) {$\mathcal R$};
}
\node[sc text,text=scGreenText,fill=scMint,rounded corners=1mm,
  inner sep=3pt,text width=5.10cm,
  font=\sffamily\bfseries\fontsize{7.7}{9.1}\selectfont]
  (sound-steps) at (10.63,3.08)
  {Each step uses a sound rule from $\mathcal R$.};
\draw[sc arrow] (10.63,2.60) -- (10.63,2.30);

\path[sc card] (7.72,1.00) rectangle (13.54,2.30);
\node[sc title] at (10.63,1.99) {3. Conclude $\mathcal R$ is complete};
\node[sc text] at (10.63,1.43)
  {\mbox{Every valid equation is derivable from $\mathcal R$.}};

\draw[sc sound] (6.02,1.80) -- (6.87,1.80) -- (6.87,3.08) -- (sound-steps.west);
\end{tikzpicture}
\endgroup
\caption{Proving soundness and completeness. The left column checks
  every rule of $\mathcal R$; the right derives every rule of a known
  complete set $\mathcal T$. Each rewrite step uses a rule of
  $\mathcal R$. The same group $U_n(\D[\omega])$ semantics is used in
  many of our sixteen certifications, see \Cref{sec:corpus}.}
\label{fig:equacert-soundness-completeness}
\Description{Two columns of three numbered cards. The left column, soundness of R, interprets each generator, a gate or multi-level matrix, as a matrix, lifts the interpretation to circuits and words, and checks for each rule of R that both sides have the same matrix. The right column, completeness of R, fixes a known complete reference set T, derives each equation of T by a chain of rewrites that each use a sound rule of R, and concludes that every valid equation is derivable from R. An arrow leads from the third card of the left column to the second card of the right column.}
\end{figure}
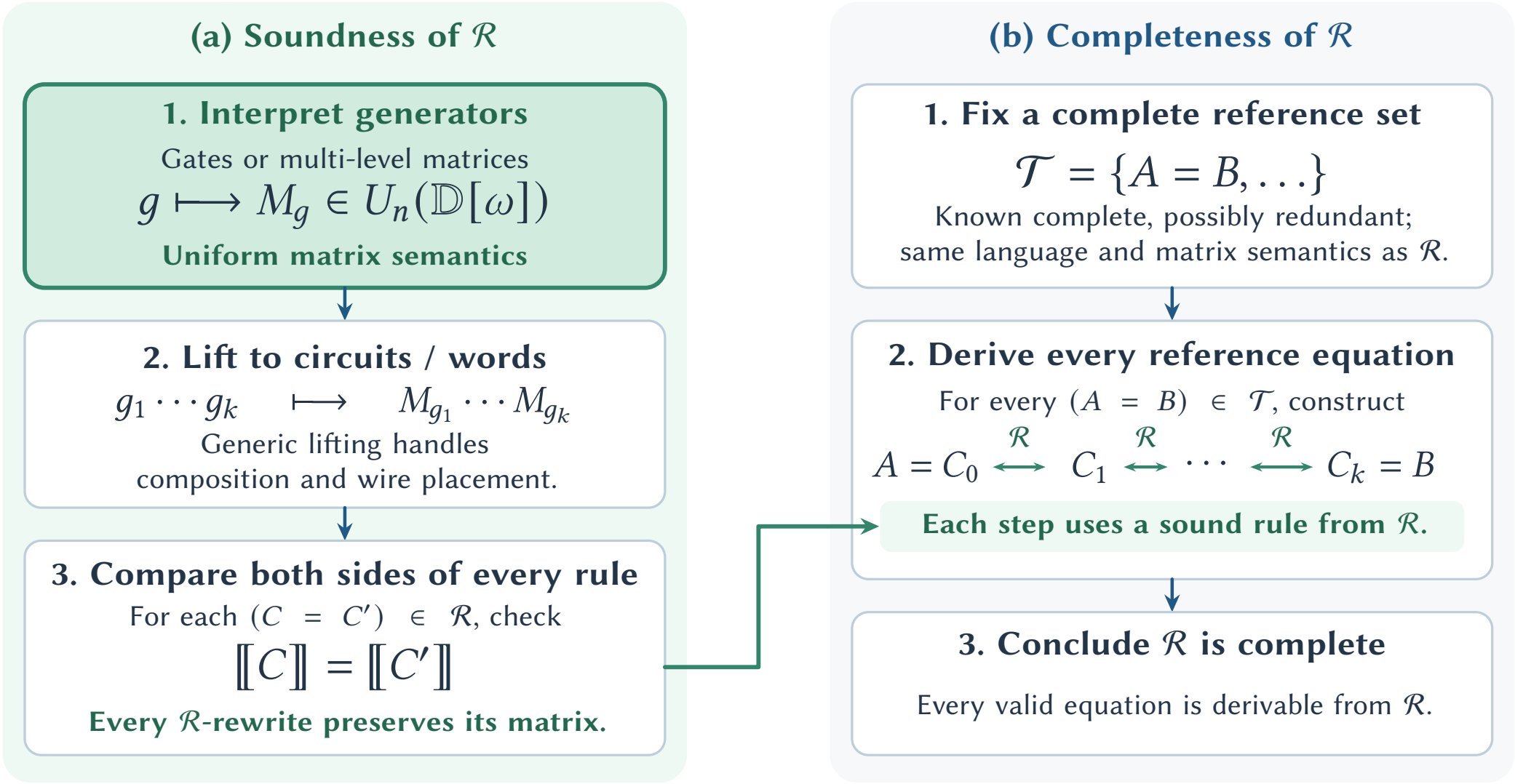

So far everything was syntax. Throughout, we use monoids or groups as
semantics. An interpretation $\aid{⟦}\_\aid{⟧}$ is a monoid
homomorphism from circuits to a monoid, which is usually obtained by
extending an interpretation map of gates. \emph{Soundness}
($w \approx v$ implies $\aid{⟦}w\aid{⟧} \doteq \aid{⟦}v\aid{⟧}$, where $\doteq$ is equality in the monoid) is a
small case analysis over the axioms.  But \emph{completeness}
($\aid{⟦}w\aid{⟧} \doteq \aid{⟦}v\aid{⟧}$ implies $w \approx v$) is
usually rather convoluted to prove.
\Cref{fig:equacert-soundness-completeness} shows one way of proving
soundness and completeness.

$\aid{\_IsComplete}$ packs completeness into a type;
$\aid{\_IsSubPresentationOf\_}$ packs soundness (the interpretation
is well defined) and completeness
(the interpretation is injective) into a record;
$\aid{\_IsPresentationOf\_}$ also packs the surjectivity of
$\aid{⟦}\_\aid{⟧}$. $\aid{\_IsMinimal}$ packs minimality into a
type. In code, for example, these properties are

\noindent\begin{minipage}{\linewidth}
\begin{agdacode}[escapechar=@]
presentation : ∀ n → (n CRel,_===_) IsSubPresentationOf U (2 ^ n)@\agdatag{agda:stab}@
presentation : ∀ n → (n MRel,_===_) IsPresentationOf (O n)@\agdatag{agda:hpi}@
complete : ∀ {n} {w v : Circuit n} → ⟦ w ⟧ ≈ᵁ ⟦ v ⟧ → ⊢ w ≈ v@\agdatag{agda:complete}@
sound : ∀ {n} {w v : Circuit n} → ⊢ w ≈ v → ⟦ w ⟧ ≈ᵁ ⟦ v ⟧@\agdatag{agda:sound}@
minimal-complete : ∀ {n} → (n ⊢_===_) IsMinimal × (n ⊢_===_) IsComplete@\agdatag{agda:minimal}@
\end{agdacode}
\end{minipage}

\noindent Here $n\;\aid{CRel,{\_}==={\_}}$ and $n\;\aid{⊢{\_}==={\_}}$
both name the relation set $n\;\aid{VRel,{\_}==={\_}}$ of a circuit
family, and $n\;\aid{MRel,{\_}==={\_}}$ is its analogue for words of
multi-level matrices of dimension~$n$. The statement
$\aid{⊢}\;w \aidrel{≈} v$ says that $w \approx v$ holds for these relations, and
$\aidrel{≈ᵁ}$ is the equality $\doteq$ of matrices over $\D[\omega]$.

\subsection{Extensions to the Earlier Library}\label{sec:delta}
EquaCert extends the library of~\citet{bian2027popl} in four ways.

\paragraph{Matrix Semantics}
We provide matrix interpretations for circuit families over rings such
as $\D$, $\D[i]$, $\D[\sqrt2]$, and $\D[\omega]$, together with the
corresponding orthogonal and unitary groups. Gates are assigned
matrices; sequential and parallel composition are interpreted by
matrix multiplication and tensor product. Exact arithmetic allows
circuit equations to be checked without numerical approximation.

\begin{figure}[!htbp]
\centering
\input{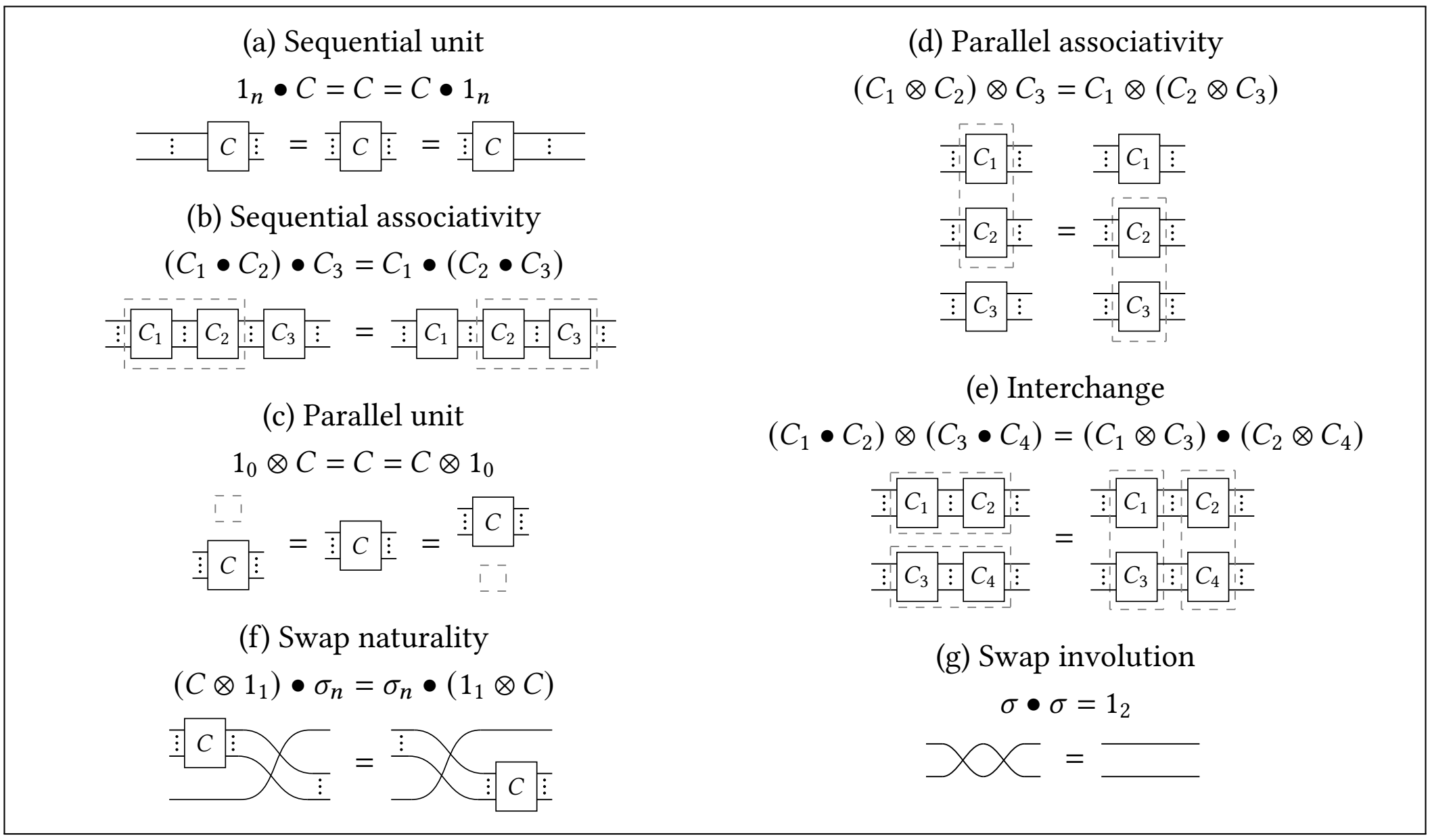}
\caption{The seven PROP laws, following~\cite[Fig.~1]{clement2026realcliffordch}.
Here $C,C_i$ are circuits of compatible widths, $1_n$ is the identity
on $n$ wires, and $1_0$ is the empty circuit. Sequential composition
$\bullet$ runs left to right; $C\otimes D$ places $C$ above $D$.
The swap $\sigma$ exchanges two adjacent wires, and $\sigma_n$ moves
an upper bundle of $n$ wires below one wire. Dots indicate wire
bundles; dashed outlines show grouping or the empty circuit.
Laws (a)--(e) give the PRO structure; (f) and (g) add the symmetry
that makes it a PROP.}
\label{fig:equacert-structural}
\Description{Seven algebraic equations paired with circuit diagrams:
the unit and associativity laws for sequential composition, the unit
and associativity laws for parallel composition, interchange of
sequential and parallel composition, naturality of the swap at a
circuit, and cancellation of two consecutive swaps. Boxes represent
circuits on bundles of wires; dashed outlines indicate parentheses
or the empty circuit.}
\end{figure}

\paragraph{PROP Support}
The earlier library already supports the structure of a \emph{PRO}:
circuits with sequential and parallel composition satisfying
laws~(a)--(e) of \Cref{fig:equacert-structural}. A \emph{PROP}
additionally treats wire permutations as part of the circuit structure.
EquaCert designates a two-wire gate as the swap and supplies its
involution and naturality rules, which describe how gates move across
wire permutations. These rules let an equation stated on its original
wires be applied to any chosen wires of a larger circuit. Each source
rule set therefore states only its own relations, while the framework
supplies the structural rules.

\paragraph{Independence Support}
A rule is independent if it cannot be derived from the remaining
rules. EquaCert supports such proofs through compositional
interpretations into monoids: if an interpretation satisfies every
remaining rule but gives different values to the two sides of the
omitted rule, that rule is independent. Applying this argument to
each rule of a complete set establishes minimality.

\paragraph{Nullary and Ternary Gates}
The circuit syntax now includes nullary (zero-wire) gates
(\aid{gate₀}), which represent scalars such as global phases, and
ternary (three-wire) gates (\aid{gate₃}), such as Toffoli. Their
structural rules identify all shifted occurrences of a scalar and
allow a three-wire gate to commute with generators on disjoint wires.
The swap example above needs neither extension, so we omitted them
there.

\section{Human-Checked Alignment}\label{sec:alignment}

Agda checks that a proof establishes the theorem expressed by its
type. To certify a result from a paper, we must also check that this
type and the definitions it uses express the paper's claim. 
This has to be done manually. EquaCert makes the
comparison manageable by separating each theorem statement from its
proof and using shared definitions of circuits, semantics, and
presentations.

The file \texttt{MainTheorems.agda} indexes all our certified results. 
Each result has a \aid{MainTheorem} module that collects its statement and the
definitions it mentions, with references to the modules that prove
it. A reader starts from this statement and follows the definitions
needed for three checks.

\begin{enumerate}
\item \textbf{Relations.} The generators, equations, and side
  conditions must match those of the source paper. This includes
  gate arities, wire placements, and the structural rules under
  which an equation can be used in a larger circuit.
\item \textbf{Semantics.} The target group and the interpretation of
  each generator must express the intended meaning of the circuits.
  The reader checks the ring of matrix entries, the order of
  composition, and the equality used in the target, including whether
  global phases are retained. If a gate's matrix is defined by
  translating it into multi-level generators, that translation is
  part of the check.
\item \textbf{Theorem.} The quantifiers and hypotheses must have the
  scope claimed in the paper, including parameters inherited from
  enclosing modules and bounds on the number of wires. The statement
  must also distinguish a presentation of the whole target group
  from one of the subgroup generated by the gates, and specify which
  rules are removed when asserting minimality.
\end{enumerate}

For matrix-based results, the target group is defined through its
matrices, independently of the circuit equations being certified.
For the qudit Clifford completeness result we formalize,
we instead target an algebraic model
built from Pauli and symplectic groups and scalar extensions. Its
identification with the source paper's matrix group is an additional
mathematical check outside the Agda theorem.

The shared definitions need to be checked once for the results that
use them. Agda then checks that each proof uses these definitions and
discharges the hypotheses of the general results it invokes, such as
the Reidemeister--Schreier method, which carries a presentation of a group over to a subgroup, and the presentation of a
semidirect product. If a correction is needed that changes a source rule set, the
formal theorem names the corrected rule set. This distinguishes repairing
a proof from changing the theorem being proved (\Cref{sec:findings}).

Across the sixteen formalizations in \Cref{tab:corpus}, the theorem
statements and definitions that need to be directly reviewed occupy about
$8{,}200$ of $377{,}000$ code lines ($2.2\%$), counting shared
definitions once. This estimate excludes imported ring and matrix
definitions and some generic group constructions used by the qudit
model; these remain part of the mathematical background needed to
understand the statements.

\section{Certifications at Scale}\label{sec:corpus}

\begin{figure}[!tbp]
\centering
\resizebox{\linewidth}{!}{\begin{tikzpicture}
	\begin{pgfonlayer}{nodelayer}
		\node [style=status family] (integral) at (0, 0) {Integral~\cite{amy2024toffoli}\\ $k\le2:\ {-}\quad k=3:\ \pchecked^{\ast}$\\ $k\ge4:\ \popen$ \nodepart{two}$O_n(\D)\quad\pchecked$~\cite{li2021on}};
		\node [style=status family] (th) at (4.05, 2.9) {Toffoli--Hadamard~\cite{amy2024toffoli}\\ $k\le2:\ \pchecked\quad k=3:\ \pchecked^{\ast}$\\ $k\ge4:\ \popen$ \nodepart{two}$L_n\quad\pchecked$~\cite{li2021on}\\ $n\ \text{even}$};
		\node [style=status family] (gaussian) at (8.1, 0) {Gaussian\\ $k\le3:\ {-}\quad k\ge4:\ \popen$ \nodepart{two}$U_n(\D[i])\quad\pchecked$~\cite{bian2021un}};
		\node [style=status family] (imaginary) at (0, 6.8) {Imaginary\\ ${-}$ \nodepart{two}$U_n(\D[i\sqrt2])\quad{-}$};
		\node [style=status family] (real) at (4.05, 6.8) {Real\\ $k\le2:\ \pchecked\quad k=3:\ \popen$\\ $k\ge4:\ {-}$ \nodepart{two}$O_n(\D[\sqrt2])\quad\pchecked^{\ast}$\\ \cite{fang2026hadamard,clement2019thesis}};
		\node [style=status family] (supergaussian) at (8.1, 6.8) {Super-Gaussian\\ $k\le2:\ \pchecked\quad k=3:\ {-}$\\ $k\ge4:\ \popen$ \nodepart{two}$\langle\omega I_n\rangle\,U_n(\D[i])\quad{-}$};
		\node [style=status family] (ct) at (4.05, 10.5) {Clifford+\T~\cite{bian2023cliffordt2,blake2026simpler}\\ $k\le2:\ \pchecked\quad k\ge3:\ \popen$ \nodepart{two}$U_n(\D[\omega])$~\cite{greylyn2014}\\ $n\le4:\ \pchecked\quad n\ge5:\ \popen$};
		\node [style=status finite] (rcliff) at (12.2, 0) {Real Clifford~\cite{makary2021real}\\$\pchecked$};
		\node [style=status finite] (cliff) at (12.2, 2.9) {Clifford~\cite{selinger2015clifford}\\$\pchecked$};
		\node [style=status finite] (dihedral) at (12.2, 10.5) {CNOT-dihedral~\cite{amy2018cnotdihedral}\\$\pchecked$};
		\node [style=status shared] (rch) at (0, 2.9) {Real Clifford+\CH~\cite{clement2026realcliffordch}\\$\pchecked$};
		\node [style=status shared] (cs) at (12.2, 5.6) {Clifford+\CS~\cite{bian2023cliffordcs3,glaudell2021optimal}\\ $k\le2:\ \pdone\quad k=3:\ \pchecked$\\ $k\ge4:\ \popen$};
		\node [style=status shared] (csomega) at (12.2, 8.1) {Clifford+\CS+$\omega$~\cite{blake2026simpler}\\ $k\le3:\ \pchecked\quad k\ge4:\ \popen$};
		\node [style=status legend] (legend) at (0, 10.7) {\begin{tabular}{@{}cl@{}} $\pdone$ & Complete relations\\ $\pchecked$ & Checked in EquaCert\\ $\popen$ & Open\\ $-$ & Not treated\\ $\ast$ & Source repaired (\S\ref{sec:findings}) \end{tabular}\\[3pt] Unqualified: all widths.\\ \colorbox{fragmentMint}{\rule{0pt}{1ex}\hspace{1ex}} Circuits ($k$ qubits)\\ \colorbox{fragmentRose}{\rule{0pt}{1ex}\hspace{1ex}} Circuits sharing a group\\ \colorbox{fragmentBlue}{\rule{0pt}{1ex}\hspace{1ex}} Matrices (dimension $n$)\\ \colorbox{fragmentIvory}{\rule{0pt}{1ex}\hspace{1ex}} Finite circuit groups};
		\node [style=none] (w1) at (-2.15, 0) {};
		\node [style=none] (w2) at (-2.15, 6.8) {};
		\node [style=none] (w3) at (11.0, 1.65) {};
		\node [style=none] (w4) at (6.5, 1.65) {};
		\node [style=none] (w5) at (10.15, 0) {};
		\node [style=none] (w6) at (10.15, 5.6) {};
	\end{pgfonlayer}
	\begin{pgfonlayer}{edgelayer}
		\draw [style=status arrow] (integral) to (th);
		\draw [style=status path start] (integral) to (w1.center);
		\draw [style=status path] (w1.center) to (w2.center);
		\draw [style=status path end] (w2.center) to (imaginary);
		\draw [style=status arrow] (integral) to (gaussian);
		\draw [style=status arrow] (rcliff) to (cliff);
		\draw [style=status arrow] (th) to (real);
		\draw [style=status arrow] (th) to (supergaussian);
		\draw [style=status arrow] (gaussian) to (supergaussian);
		\draw [style=status arrow] (cliff) to (supergaussian);
		\draw [style=status underlay start] (rcliff) to (w3.center);
		\draw [style=status underlay] (w3.center) to (w4.center);
		\draw [style=status underlay end] (w4.center) to (th);
		\draw [style=status path start] (rcliff) to (w3.center);
		\draw [style=status path] (w3.center) to (w4.center);
		\draw [style=status path end] (w4.center) to (th);
		\draw [style=status arrow] (rch) to (real);
		\draw [style=status underlay start] (gaussian) to (w5.center);
		\draw [style=status underlay] (w5.center) to (w6.center);
		\draw [style=status underlay end] (w6.center) to (cs);
		\draw [style=status path start] (gaussian) to (w5.center);
		\draw [style=status path] (w5.center) to (w6.center);
		\draw [style=status path end] (w6.center) to (cs);
		\draw [style=status arrow] (supergaussian) to (csomega);
		\draw [style=status arrow] (cs) to (csomega);
		\draw [style=status arrow] (csomega) to (ct);
		\draw [style=status arrow] (imaginary) to (ct);
		\draw [style=status arrow] (real) to (ct);
		\draw [style=status arrow] (supergaussian) to (ct);
		\draw [style=status arrow] (dihedral) to (ct);
	\end{pgfonlayer}
\end{tikzpicture}\unskip}
\caption{Overview of completeness and formalization on the same families and inclusion arrows as \Cref{fig:qubit-fragments}. 
The top half of the block describes the gate set, the lower half the corresponding matrix group. Here $k$ denotes the number of qubits and $n$ is the matrix dimension ($n=2^k$ for a circuit). We write a $\checkmark$ for a known completeness result, and $\checkmark_E$ for one formalized in EquaCert. A cross $\times$ denotes that the question of completeness is still open, a dash -- that we do not consider this case, and an asterisk $^*$ denotes an error in the original publication that we correct.
}\label{fig:qubit-progress}
\Description{A status companion to Figure 2 preserves all thirteen families and their inclusion arrows. Two-compartment nodes distinguish circuit relations from matrix presentations. A legend distinguishes complete relations, EquaCert-checked results, open problems, and untreated cases. Width bounds identify small-qubit results, and asterisks identify the real-matrix and three-qubit Toffoli-Hadamard source repairs. The imaginary family is marked as not treated, and Toffoli-Hadamard circuits beyond three qubits as open.}
\end{figure}
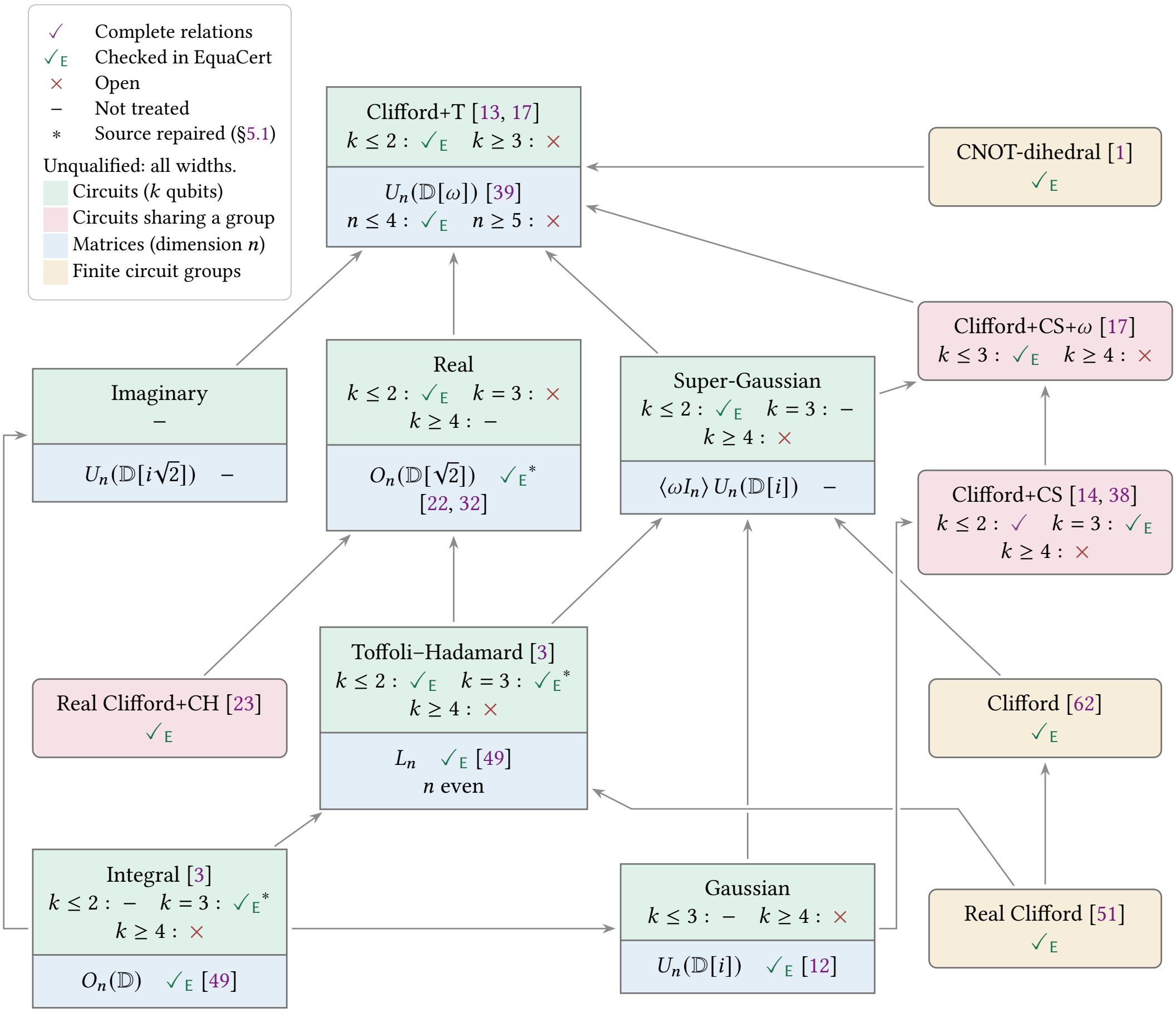

The sixteen papers of which we formalize the results are presented in \Cref{tab:corpus}, and the corresponding web of formalized completeness results for qubit Clifford+\T{} fragments is presented in \Cref{fig:qubit-progress}.

We used LLM coding agents to develop the Agda formalizations from the
source papers and EquaCert's library. The agents adapted existing Agda
proofs where available, wrote new proofs, and generated long
derivations with scripts. The authors checked the formal definitions
and theorem statements against the source papers
(\Cref{sec:alignment}), while Agda checked the proofs, including the
generated derivations. The Lean formalization is a translation of the
Agda formalization by LLM coding agents.

\begin{table}[tbp]
\small
\setlength{\tabcolsep}{4pt}
\renewcommand{\arraystretch}{1.3}
\begin{tabularx}{\linewidth}{@{}l Y Y c r r r@{}}
\toprule
Source & Object & Result & Proof & \shortstack{Agda\\Mod} & \shortstack{Agda\\time (s)} & \shortstack{Lean\\time (s)} \\
\midrule
\multicolumn{7}{@{}l}{\emph{Groups of $m$-level matrices}}\\
\tabcite{greylyn2014} & $U_n(\Z[1/\sqrt2,i])$ & presentation, $n\le4$ & S & 34 & 37.28 & 145.34 \\
\tabcite{bian2021un} & $U_n(\Z[1/2,i])$ & presentation & S & 39 & 53.73 & 126.99 \\
\tabcite{li2021on} & $O_n(\Z[1/2])$, $L_n$ & presentations & S & 71 & 84.52 & 185.32 \\
\tabcite{fang2026hadamard} & $O_n(\Z[1/\sqrt2])$ & presentation & S & 46 & 48.33 & 231.57 \\
\tabcite{clement2019thesis} & $O_n(\Z[1/\sqrt2])$ & presentation & S & 43 & 67.72 & 51.99 \\
\midrule
\multicolumn{7}{@{}l}{\emph{Circuits}}\\
\tabcite{selinger2015clifford} & Clifford & sub-presentation & S & 32 & 35.01 & 88.24 \\
\citetalias{bian2026qupit}~[\citeyear{bian2026qupit}] & Clifford, odd prime~$p$ & presentation of a~model & P & 216 & 499.37 & 197.32 \\
\tabcite{makary2021real} & real Clifford & sub-presentation & S & 31 & 37.94 & 79.75 \\
\tabcite{amy2018cnotdihedral} & CNOT-dihedral & sub-presentation & S & 31 & 21.24 & 101.22 \\
\tabcite{blake2026phaseaffine} & phase-affine, prime~$d$ & sub-presentations & S & 57 & 83.30 & 257.24 \\
\tabcite{bian2023cliffordt2} & two-qubit Clifford+\T{} & sub-presentation in~$U_4$ & P & 63 & 135.79 & 356.79 \\
\tabcite{bian2023cliffordcs3} & three-qubit Clifford+\CS{} & sub-presentation in~$U_8$ & P & 125 & 298.29 & 1330.89 \\
\tabcite{clement2026realcliffordch} & real Clifford+\CH{} & sub-presentation & S & 348 & 419.99 & 5478.79 \\
\tabcite{amy2024toffoli} & three-qubit Toffoli--Hadamard & presentation of $L_8$ & S & 203 & 111.17 & 134.91 \\
\tabcite{li2025qutrit} & qutrit Clifford & presentation & S & 90 & 285.58 & 179.60 \\
\midrule
\multicolumn{7}{@{}l}{\emph{Minimality}}\\
\tabcite{blake2026simpler} & six fragments & minimal, complete & S & 80 & 180.10 & 358.87 \\
\midrule
Total & & & & 1{,}509 & 2{,}399.36 & 9{,}304.83 \\
\bottomrule
\end{tabularx}
\captionsetup{position=bottom}
\caption{Completeness and minimality results formalized in EquaCert. 
\textbf{Object} is the group or circuit family of which a presentation is formalized; see Appendix~\ref{app:rings-gates} for the precise definitions. 
\textbf{Result} states whether we formalized a full surjective presentation of the whole group, or just a sub-presentation, that is, a presentation of the subgroup generated by the gates.
\textbf{Proof} specifies the origin of the Agda proof: S means we formalize from the source paper; P means there was a pre-existing Agda proof we fit into our framework.
\textbf{Agda Mod} states how many files are in the formalization of that result. \textbf{Agda time} and \textbf{Lean time} measure how long it takes to type-check the formalization, not counting the time for common framework files.
}
\label{tab:corpus}
\end{table}

The Agda code of all these formalizations contains about 377{,}000 lines. About 253{,}000 were written by LLMs, 58{,}000 come from the pre-existing Agda proof of the qudit Clifford theorem of~\quditcite{}, and 66{,}000 are ported from the Agda proofs of~\cite{bian2023cliffordt2,bian2023cliffordcs3}. Every module is checked with Agda's \texttt{-{}-safe} flag, so no proof uses a postulate. 

We make three qualifications about the Agda formalizations presented in \Cref{tab:corpus}. 
First, the two-qubit Clifford+\T{} and three-qubit Clifford+\CS{} formalizations~\cite{bian2023cliffordt2,bian2023cliffordcs3} reuse the authors' Agda proofs and we just connect them to EquaCert's shared matrix presentations (\Cref{sec:form}). 
Second, the qudit Clifford theorem of~\quditcite{} presents an independently constructed algebraic model in Agda that does not fit into the EquaCert framework.
Third, the Toffoli--Hadamard formalization does not follow the proof of the paper, since a formalization of that proof was slow to type-check. We instead formalize a streamlined proof.

\subsection{Corrections to Published Results}\label{sec:findings}

The formalizations in \Cref{tab:corpus} identified two kinds of issues in the source papers. Most are typos, and some of them appear in statements that the proofs rely on. These are easy to fix, and Appendix~\ref{app:corrections} lists them by source. Two others are harder to repair. One is a gap in a proof, and the other is a relation missing from a theorem. We describe both below, and Appendix~\ref{app:corrections} gives the counterexamples to the lemmas and the interpretation that shows the necessity of the missing relation.

First, the gap is in the proof of Theorem~4.14 of Hadamard-$\Pi$~\cite{fang2026hadamard}, which states that the relations in its Figure~6
present the group $O_n\left(\Z\left[1/\sqrt2\right]\right)$. One case of the proof relies on their Lemmas~A.16 and~A.17, which have counterexamples in dimension~$6$, and the case analysis built on them misses a matrix in dimension~$9$.
Their main result is however still correct: Cl\'ement's unpublished internship report~\cite{clement2019thesis} presents the same group with different relations, and his case analysis covers the missing case, using which the formalization of Theorem~4.14 is completed. We also prove that the two sets of relations are equivalent in every dimension and formalize Cl\'ement's proof~\cite{equacert2026artifact}.

Second, the missing relation is from Theorem~5.2 of~\cite{amy2024toffoli}. It states that the relations in its Figures~4 and~7, over the Toffoli and $\K = \Hg\otimes\Hg$ gates, present the group $O_8\left(\Z\left[1/2\right]\right)$. This is the first of two steps toward presenting the scaled dyadic orthogonal group $L_8$ by three-qubit Toffoli--Hadamard circuits. The relation $r_{\K}$ in its Section~5.5, which splits $\K$ on two qubits into two copies controlled by the remaining qubit, one for each of its values, is in neither figure, nor can it be derived from them (as we show). Hence, their Theorem~5.2 fails as stated. Our formalization~\cite{equacert2026artifact} shows that $r_{\K}$ is independent by giving an interpretation of circuits that every other relation preserves but $r_{\K}$ does not, and proves the presentations of $O_8\left(\Z\left[1/2\right]\right)$ and $L_8$ with $r_{\K}$ added as an axiom.

\section{A New Result: Complete Equations for Four-Bit Reversible Circuits}\label{sec:xcxccx}

EquaCert also supports the discovery and verification of new equational
theories. We use it to prove that the seven equations of
\Cref{fig:xcxccx-rules} are complete for classical reversible circuits
over $\{\X,\CX,\CCX\}$ on at most four wires, without ancillas.
The proof reuses the library's presentations of symmetric and
alternating groups, and combines them with circuit derivations found
by search. It also gives every four-wire circuit a unique canonical
form. Whether the seven equations are independent, or remain complete
on five or more wires, is open.

The gates $\X$ (NOT), $\CX$ (CNOT), and $\CCX$ (Toffoli) permute bit
strings. On $k\le3$ wires they generate all permutations of length-$k$ bit strings, $\mathrm{Sym}(2^k)$; on
$k\ge4$ wires they generate exactly the even permutations,
$\mathrm{Alt}(2^k)$~\cite{shende2003synthesis}.
Existing completeness results cover linear reversible
circuits~\cite{lafont2003boolean,sakashita2013cnot}, circuits over
multi-controlled Toffoli gates~\cite{feng2026complete}, and theories
with ancillary bits over CNOT~\cite{cockett2018cnot},
Toffoli~\cite{cockett2019tof}, or multi-controlled
Toffoli gates~\cite{iwama2002transformation}.
In the ancilla-based theories, intermediate circuits in a derivation
may use additional wires. Our result establishes completeness at a
fixed width: a derivation between four-wire circuits uses only four
wires.

\subsection{Rules and Completeness}

A circuit $C$ on $k$ wires denotes a permutation
$\llbracket C\rrbracket$ of the $2^k$ possible values of length-$k$ bit strings. Wires are numbered
from~0 at the bottom, and bit strings list the top wire first.
Circuits and permutations compose from left to right: $pq$ applies
$p$ and then $q$.
In the diagrams, $\oplus$ is a NOT target and a pair of crossed wires denotes
a swap. A filled control tests~1; an open control tests~0 and abbreviates
a filled control with an $\X$ gate before and after it on the control wire.
The basic CNOT and Toffoli act on adjacent wires with the target
below the controls; other placements abbreviate conjugation by swaps.

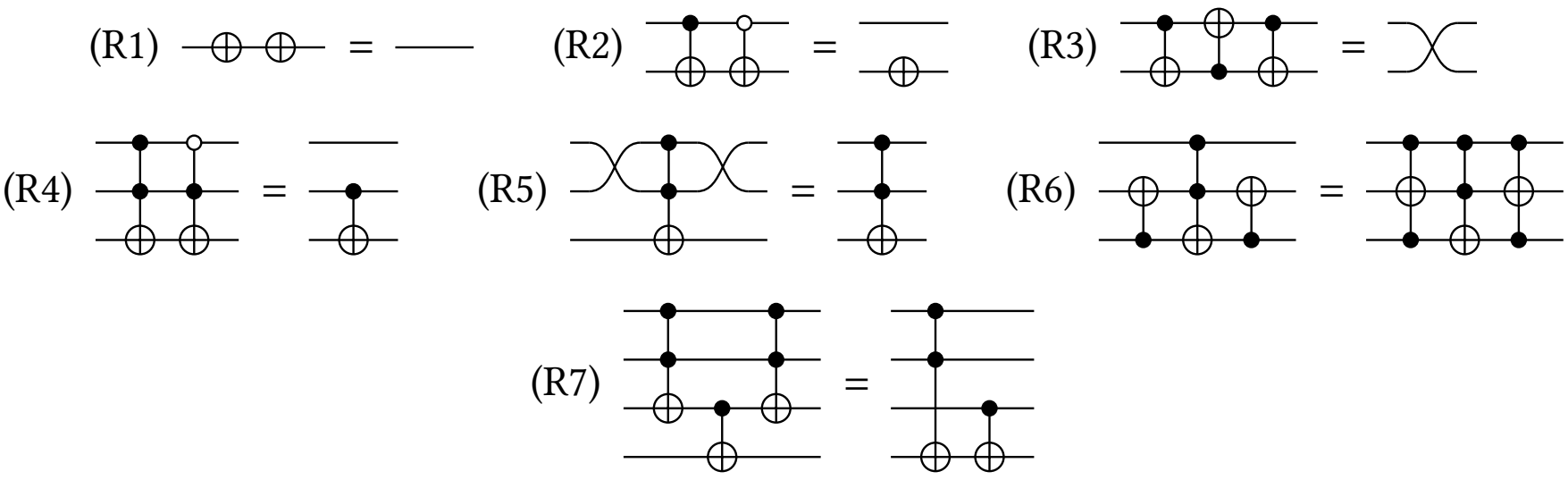
\begin{figure}[!htbp]
\centering
\small
\begin{tabular}{@{}c@{\hspace{.5cm}}c@{\hspace{.5cm}}c@{}}
\xrule{1}\enspace\begin{tikzpicture}[x=1cm,y=1cm,baseline={([yshift=-0.25em]mid)},line width=.45pt]
\coordinate (mid) at (0,-0.000);
\draw (0,0.000)--(1.060,0.000);
\draw[fill=white] (0.330,0.000) circle[radius=3pt];
\draw (0.225,0.000)--(0.435,0.000) (0.330,-0.105)--(0.330,0.105);
\draw[fill=white] (0.730,0.000) circle[radius=3pt];
\draw (0.625,0.000)--(0.835,0.000) (0.730,-0.105)--(0.730,0.105);
\end{tikzpicture}\xeq\begin{tikzpicture}[x=1cm,y=1cm,baseline={([yshift=-0.25em]mid)},line width=.45pt]
\coordinate (mid) at (0,-0.000);
\draw (0,0.000)--(0.580,0.000);
\end{tikzpicture} &
\xrule{2}\enspace\begin{tikzpicture}[x=1cm,y=1cm,baseline={([yshift=-0.25em]mid)},line width=.45pt]
\coordinate (mid) at (0,-0.180);
\draw (0,0.000)--(1.060,0.000);
\draw (0,-0.360)--(1.060,-0.360);
\draw (0.330,0.000)--(0.330,-0.360);
\filldraw[fill=black] (0.330,0.000) circle[radius=1.5pt];
\draw[fill=white] (0.330,-0.360) circle[radius=3pt];
\draw (0.225,-0.360)--(0.435,-0.360) (0.330,-0.465)--(0.330,-0.255);
\draw (0.730,0.000)--(0.730,-0.360);
\filldraw[fill=white] (0.730,0.000) circle[radius=1.5pt];
\draw[fill=white] (0.730,-0.360) circle[radius=3pt];
\draw (0.625,-0.360)--(0.835,-0.360) (0.730,-0.465)--(0.730,-0.255);
\end{tikzpicture}\xeq\begin{tikzpicture}[x=1cm,y=1cm,baseline={([yshift=-0.25em]mid)},line width=.45pt]
\coordinate (mid) at (0,-0.180);
\draw (0,0.000)--(0.660,0.000);
\draw (0,-0.360)--(0.660,-0.360);
\draw[fill=white] (0.330,-0.360) circle[radius=3pt];
\draw (0.225,-0.360)--(0.435,-0.360) (0.330,-0.465)--(0.330,-0.255);
\end{tikzpicture} &
\xrule{3}\enspace\begin{tikzpicture}[x=1cm,y=1cm,baseline={([yshift=-0.25em]mid)},line width=.45pt]
\coordinate (mid) at (0,-0.180);
\draw (0,0.000)--(1.460,0.000);
\draw (0,-0.360)--(1.460,-0.360);
\draw (0.330,0.000)--(0.330,-0.360);
\filldraw[fill=black] (0.330,0.000) circle[radius=1.5pt];
\draw[fill=white] (0.330,-0.360) circle[radius=3pt];
\draw (0.225,-0.360)--(0.435,-0.360) (0.330,-0.465)--(0.330,-0.255);
\draw (0.730,0.000)--(0.730,-0.360);
\filldraw[fill=black] (0.730,-0.360) circle[radius=1.5pt];
\draw[fill=white] (0.730,0.000) circle[radius=3pt];
\draw (0.625,0.000)--(0.835,0.000) (0.730,-0.105)--(0.730,0.105);
\draw (1.130,0.000)--(1.130,-0.360);
\filldraw[fill=black] (1.130,0.000) circle[radius=1.5pt];
\draw[fill=white] (1.130,-0.360) circle[radius=3pt];
\draw (1.025,-0.360)--(1.235,-0.360) (1.130,-0.465)--(1.130,-0.255);
\end{tikzpicture}\xeq\begin{tikzpicture}[x=1cm,y=1cm,baseline={([yshift=-0.25em]mid)},line width=.45pt]
\coordinate (mid) at (0,-0.180);
\draw (0,0.000)--(0.140,0.000) (0.520,0.000)--(0.660,0.000);
\draw (0,-0.360)--(0.140,-0.360) (0.520,-0.360)--(0.660,-0.360);
\draw (0.140,0.000) to[out=0,in=180] (0.520,-0.360);
\draw (0.140,-0.360) to[out=0,in=180] (0.520,0.000);
\end{tikzpicture}\\
\end{tabular}
\par\vspace{1em}
\begin{tabular}{@{}c@{\hspace{.5cm}}c@{\hspace{.5cm}}c@{}}
\xrule{4}\enspace\begin{tikzpicture}[x=1cm,y=1cm,baseline={([yshift=-0.25em]mid)},line width=.45pt]
\coordinate (mid) at (0,-0.360);
\draw (0,0.000)--(1.060,0.000);
\draw (0,-0.360)--(1.060,-0.360);
\draw (0,-0.720)--(1.060,-0.720);
\draw (0.330,0.000)--(0.330,-0.720);
\filldraw[fill=black] (0.330,0.000) circle[radius=1.5pt];
\filldraw[fill=black] (0.330,-0.360) circle[radius=1.5pt];
\draw[fill=white] (0.330,-0.720) circle[radius=3pt];
\draw (0.225,-0.720)--(0.435,-0.720) (0.330,-0.825)--(0.330,-0.615);
\draw (0.730,0.000)--(0.730,-0.720);
\filldraw[fill=white] (0.730,0.000) circle[radius=1.5pt];
\filldraw[fill=black] (0.730,-0.360) circle[radius=1.5pt];
\draw[fill=white] (0.730,-0.720) circle[radius=3pt];
\draw (0.625,-0.720)--(0.835,-0.720) (0.730,-0.825)--(0.730,-0.615);
\end{tikzpicture}\xeq\begin{tikzpicture}[x=1cm,y=1cm,baseline={([yshift=-0.25em]mid)},line width=.45pt]
\coordinate (mid) at (0,-0.360);
\draw (0,0.000)--(0.660,0.000);
\draw (0,-0.360)--(0.660,-0.360);
\draw (0,-0.720)--(0.660,-0.720);
\draw (0.330,-0.360)--(0.330,-0.720);
\filldraw[fill=black] (0.330,-0.360) circle[radius=1.5pt];
\draw[fill=white] (0.330,-0.720) circle[radius=3pt];
\draw (0.225,-0.720)--(0.435,-0.720) (0.330,-0.825)--(0.330,-0.615);
\end{tikzpicture} &
\xrule{5}\enspace\begin{tikzpicture}[x=1cm,y=1cm,baseline={([yshift=-0.25em]mid)},line width=.45pt]
\coordinate (mid) at (0,-0.360);
\draw (0,0.000)--(0.140,0.000) (0.520,0.000)--(0.940,0.000) (1.320,0.000)--(1.460,0.000);
\draw (0,-0.360)--(0.140,-0.360) (0.520,-0.360)--(0.940,-0.360) (1.320,-0.360)--(1.460,-0.360);
\draw (0,-0.720)--(1.460,-0.720);
\draw (0.140,0.000) to[out=0,in=180] (0.520,-0.360);
\draw (0.140,-0.360) to[out=0,in=180] (0.520,0.000);
\draw (0.730,0.000)--(0.730,-0.720);
\filldraw[fill=black] (0.730,0.000) circle[radius=1.5pt];
\filldraw[fill=black] (0.730,-0.360) circle[radius=1.5pt];
\draw[fill=white] (0.730,-0.720) circle[radius=3pt];
\draw (0.625,-0.720)--(0.835,-0.720) (0.730,-0.825)--(0.730,-0.615);
\draw (0.940,0.000) to[out=0,in=180] (1.320,-0.360);
\draw (0.940,-0.360) to[out=0,in=180] (1.320,0.000);
\end{tikzpicture}\xeq\begin{tikzpicture}[x=1cm,y=1cm,baseline={([yshift=-0.25em]mid)},line width=.45pt]
\coordinate (mid) at (0,-0.360);
\draw (0,0.000)--(0.660,0.000);
\draw (0,-0.360)--(0.660,-0.360);
\draw (0,-0.720)--(0.660,-0.720);
\draw (0.330,0.000)--(0.330,-0.720);
\filldraw[fill=black] (0.330,0.000) circle[radius=1.5pt];
\filldraw[fill=black] (0.330,-0.360) circle[radius=1.5pt];
\draw[fill=white] (0.330,-0.720) circle[radius=3pt];
\draw (0.225,-0.720)--(0.435,-0.720) (0.330,-0.825)--(0.330,-0.615);
\end{tikzpicture} &
\xrule{6}\enspace\begin{tikzpicture}[x=1cm,y=1cm,baseline={([yshift=-0.25em]mid)},line width=.45pt]
\coordinate (mid) at (0,-0.360);
\draw (0,0.000)--(1.460,0.000);
\draw (0,-0.360)--(1.460,-0.360);
\draw (0,-0.720)--(1.460,-0.720);
\draw (0.330,-0.360)--(0.330,-0.720);
\filldraw[fill=black] (0.330,-0.720) circle[radius=1.5pt];
\draw[fill=white] (0.330,-0.360) circle[radius=3pt];
\draw (0.225,-0.360)--(0.435,-0.360) (0.330,-0.465)--(0.330,-0.255);
\draw (0.730,0.000)--(0.730,-0.720);
\filldraw[fill=black] (0.730,0.000) circle[radius=1.5pt];
\filldraw[fill=black] (0.730,-0.360) circle[radius=1.5pt];
\draw[fill=white] (0.730,-0.720) circle[radius=3pt];
\draw (0.625,-0.720)--(0.835,-0.720) (0.730,-0.825)--(0.730,-0.615);
\draw (1.130,-0.360)--(1.130,-0.720);
\filldraw[fill=black] (1.130,-0.720) circle[radius=1.5pt];
\draw[fill=white] (1.130,-0.360) circle[radius=3pt];
\draw (1.025,-0.360)--(1.235,-0.360) (1.130,-0.465)--(1.130,-0.255);
\end{tikzpicture}\xeq\begin{tikzpicture}[x=1cm,y=1cm,baseline={([yshift=-0.25em]mid)},line width=.45pt]
\coordinate (mid) at (0,-0.360);
\draw (0,0.000)--(1.460,0.000);
\draw (0,-0.360)--(1.460,-0.360);
\draw (0,-0.720)--(1.460,-0.720);
\draw (0.330,0.000)--(0.330,-0.720);
\filldraw[fill=black] (0.330,0.000) circle[radius=1.5pt];
\filldraw[fill=black] (0.330,-0.720) circle[radius=1.5pt];
\draw[fill=white] (0.330,-0.360) circle[radius=3pt];
\draw (0.225,-0.360)--(0.435,-0.360) (0.330,-0.465)--(0.330,-0.255);
\draw (0.730,0.000)--(0.730,-0.720);
\filldraw[fill=black] (0.730,0.000) circle[radius=1.5pt];
\filldraw[fill=black] (0.730,-0.360) circle[radius=1.5pt];
\draw[fill=white] (0.730,-0.720) circle[radius=3pt];
\draw (0.625,-0.720)--(0.835,-0.720) (0.730,-0.825)--(0.730,-0.615);
\draw (1.130,0.000)--(1.130,-0.720);
\filldraw[fill=black] (1.130,0.000) circle[radius=1.5pt];
\filldraw[fill=black] (1.130,-0.720) circle[radius=1.5pt];
\draw[fill=white] (1.130,-0.360) circle[radius=3pt];
\draw (1.025,-0.360)--(1.235,-0.360) (1.130,-0.465)--(1.130,-0.255);
\end{tikzpicture}\\
\end{tabular}
\par\vspace{1em}
\xrule{7}\enspace\begin{tikzpicture}[x=1cm,y=1cm,baseline={([yshift=-0.25em]mid)},line width=.45pt]
\coordinate (mid) at (0,-0.540);
\draw (0,0.000)--(1.460,0.000);
\draw (0,-0.360)--(1.460,-0.360);
\draw (0,-0.720)--(1.460,-0.720);
\draw (0,-1.080)--(1.460,-1.080);
\draw (0.330,0.000)--(0.330,-0.720);
\filldraw[fill=black] (0.330,0.000) circle[radius=1.5pt];
\filldraw[fill=black] (0.330,-0.360) circle[radius=1.5pt];
\draw[fill=white] (0.330,-0.720) circle[radius=3pt];
\draw (0.225,-0.720)--(0.435,-0.720) (0.330,-0.825)--(0.330,-0.615);
\draw (0.730,-0.720)--(0.730,-1.080);
\filldraw[fill=black] (0.730,-0.720) circle[radius=1.5pt];
\draw[fill=white] (0.730,-1.080) circle[radius=3pt];
\draw (0.625,-1.080)--(0.835,-1.080) (0.730,-1.185)--(0.730,-0.975);
\draw (1.130,0.000)--(1.130,-0.720);
\filldraw[fill=black] (1.130,0.000) circle[radius=1.5pt];
\filldraw[fill=black] (1.130,-0.360) circle[radius=1.5pt];
\draw[fill=white] (1.130,-0.720) circle[radius=3pt];
\draw (1.025,-0.720)--(1.235,-0.720) (1.130,-0.825)--(1.130,-0.615);
\end{tikzpicture}\xeq\begin{tikzpicture}[x=1cm,y=1cm,baseline={([yshift=-0.25em]mid)},line width=.45pt]
\coordinate (mid) at (0,-0.540);
\draw (0,0.000)--(1.060,0.000);
\draw (0,-0.360)--(1.060,-0.360);
\draw (0,-0.720)--(1.060,-0.720);
\draw (0,-1.080)--(1.060,-1.080);
\draw (0.330,0.000)--(0.330,-1.080);
\filldraw[fill=black] (0.330,0.000) circle[radius=1.5pt];
\filldraw[fill=black] (0.330,-0.360) circle[radius=1.5pt];
\draw[fill=white] (0.330,-1.080) circle[radius=3pt];
\draw (0.225,-1.080)--(0.435,-1.080) (0.330,-1.185)--(0.330,-0.975);
\draw (0.730,-0.720)--(0.730,-1.080);
\filldraw[fill=black] (0.730,-0.720) circle[radius=1.5pt];
\draw[fill=white] (0.730,-1.080) circle[radius=3pt];
\draw (0.625,-1.080)--(0.835,-1.080) (0.730,-1.185)--(0.730,-0.975);
\end{tikzpicture}\unskip
\caption{The seven equations of $\mathcal{R}$. Time runs left to right,
and wire~0 is at the bottom. Each equation may be used in either
direction and on any choice and ordering of wires, using the
structural laws of \Cref{fig:equacert-structural}.}
\label{fig:xcxccx-rules}
\Description{Seven circuit equations: X is an involution; a CNOT followed by the CNOT with the opposite control polarity is X on the target; three alternating CNOTs are a swap; a Toffoli followed by the Toffoli with one control negated is a CNOT; the two controls of a Toffoli are interchangeable; a CNOT conjugates a Toffoli onto its control into three Toffolis; and on four wires a Toffoli conjugates a CNOT from its target into a Toffoli onto the CNOT's target followed by that CNOT.}

\end{figure}

Let $\mathcal{R}$ be the set of seven equations of \Cref{fig:xcxccx-rules}.
Two circuits are \emph{equal modulo $\mathcal{R}$} when these
equations, together with the structural
laws of \Cref{fig:equacert-structural}, rewrite one into the other.
The structural laws allow an equation to be applied within a larger
circuit and on any choice and ordering of wires.

\begin{theorem}[soundness and completeness]\label{thm:xcxccx-complete}
On any number of wires, two circuits that are equal modulo~$\mathcal{R}$ denote the same permutation. Conversely, for $1\le k\le4$, two circuits on $k$ wires that denote the same permutation are equal modulo~$\mathcal{R}$, and the circuits on $k$ wires modulo~$\mathcal{R}$ form a group that $C\mapsto\llbracket C\rrbracket$ maps isomorphically onto the symmetric group $\mathrm{Sym}(2^k)$ for $k\le3$ and onto the alternating group $\mathrm{Alt}(16)$ for $k=4$.
\end{theorem}

\subsection{Canonical Circuits}

We prove completeness by reducing to another set of equations that are known to be complete,
namely Lafont's presentation of the alternating groups~\cite{lafont2003boolean}.
That proof is based on reduction to a unique normal form that we will present here.

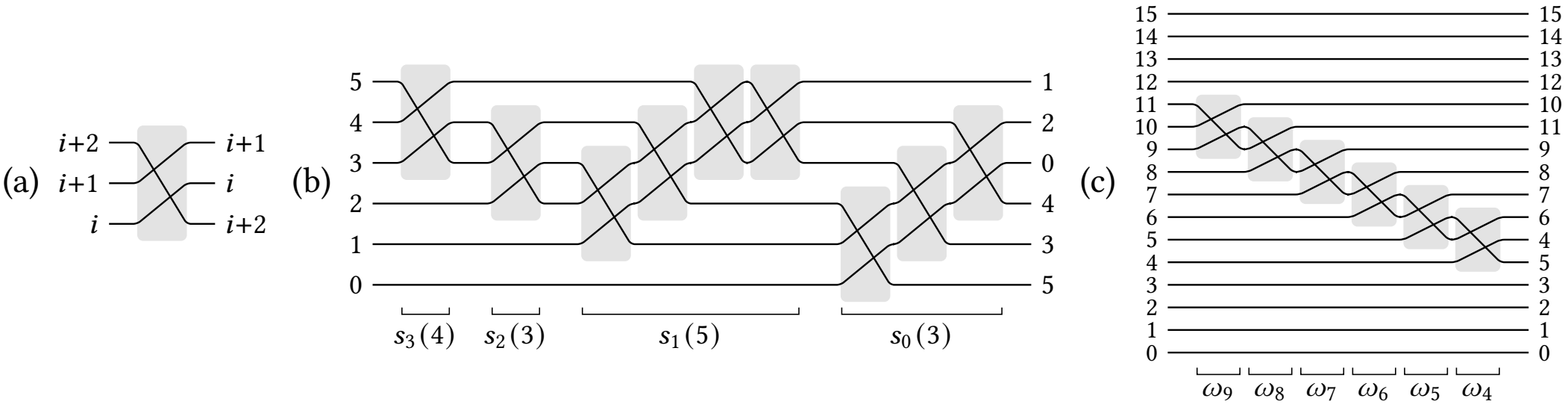
\begin{figure}[!htbp]
\centering
\small
\makebox[\linewidth]{\textup{(a)}\enspace\begin{tikzpicture}[x=1cm,y=1cm,baseline={([yshift=-0.25em]mid)},line width=.45pt]
\coordinate (mid) at (0,-0.360);
\fill[black!11,rounded corners=1.5pt] (0.250,-0.871) rectangle (0.690,0.151);
\draw[rounded corners=1pt] (0.000,-0.720)--(0.250,-0.720)--(0.690,-0.360)--(0.940,-0.360);
\node[anchor=east,font=\scriptsize,inner sep=0pt] at (-.08,-0.720) {$i$};
\node[anchor=west,font=\scriptsize,inner sep=0pt] at (1.020,-0.360) {$i$};
\draw[rounded corners=1pt] (0.000,-0.360)--(0.250,-0.360)--(0.690,0.000)--(0.940,0.000);
\node[anchor=east,font=\scriptsize,inner sep=0pt] at (-.08,-0.360) {$i{+}1$};
\node[anchor=west,font=\scriptsize,inner sep=0pt] at (1.020,0.000) {$i{+}1$};
\draw[rounded corners=1pt] (0.000,0.000)--(0.250,0.000)--(0.690,-0.720)--(0.940,-0.720);
\node[anchor=east,font=\scriptsize,inner sep=0pt] at (-.08,0.000) {$i{+}2$};
\node[anchor=west,font=\scriptsize,inner sep=0pt] at (1.020,-0.720) {$i{+}2$};
\end{tikzpicture}\hfill
\textup{(b)}\enspace\begin{tikzpicture}[x=1cm,y=1cm,baseline={([yshift=-0.25em]mid)},line width=.45pt]
\coordinate (mid) at (0,-0.900);
\fill[black!11,rounded corners=1.5pt] (0.250,-0.871) rectangle (0.690,0.151);
\fill[black!11,rounded corners=1.5pt] (1.050,-1.231) rectangle (1.490,-0.209);
\fill[black!11,rounded corners=1.5pt] (1.850,-1.591) rectangle (2.290,-0.569);
\fill[black!11,rounded corners=1.5pt] (2.350,-1.231) rectangle (2.790,-0.209);
\fill[black!11,rounded corners=1.5pt] (2.850,-0.871) rectangle (3.290,0.151);
\fill[black!11,rounded corners=1.5pt] (3.350,-0.871) rectangle (3.790,0.151);
\fill[black!11,rounded corners=1.5pt] (4.150,-1.951) rectangle (4.590,-0.929);
\fill[black!11,rounded corners=1.5pt] (4.650,-1.591) rectangle (5.090,-0.569);
\fill[black!11,rounded corners=1.5pt] (5.150,-1.231) rectangle (5.590,-0.209);
\draw[rounded corners=1pt] (0.000,-1.800)--(4.150,-1.800)--(4.590,-1.440)--(4.650,-1.440)--(5.090,-1.080)--(5.150,-1.080)--(5.590,-0.720)--(5.840,-0.720);
\node[anchor=east,font=\scriptsize,inner sep=0pt] at (-.08,-1.800) {$0$};
\node[anchor=west,font=\scriptsize,inner sep=0pt] at (5.920,-0.720) {$0$};
\draw[rounded corners=1pt] (0.000,-1.440)--(1.850,-1.440)--(2.290,-1.080)--(2.350,-1.080)--(2.790,-0.720)--(2.850,-0.720)--(3.290,-0.360)--(3.350,-0.360)--(3.790,0.000)--(5.840,0.000);
\node[anchor=east,font=\scriptsize,inner sep=0pt] at (-.08,-1.440) {$1$};
\node[anchor=west,font=\scriptsize,inner sep=0pt] at (5.920,0.000) {$1$};
\draw[rounded corners=1pt] (0.000,-1.080)--(1.050,-1.080)--(1.490,-0.720)--(1.850,-0.720)--(2.290,-1.440)--(4.150,-1.440)--(4.590,-1.080)--(4.650,-1.080)--(5.090,-0.720)--(5.150,-0.720)--(5.590,-0.360)--(5.840,-0.360);
\node[anchor=east,font=\scriptsize,inner sep=0pt] at (-.08,-1.080) {$2$};
\node[anchor=west,font=\scriptsize,inner sep=0pt] at (5.920,-0.360) {$2$};
\draw[rounded corners=1pt] (0.000,-0.720)--(0.250,-0.720)--(0.690,-0.360)--(1.050,-0.360)--(1.490,-1.080)--(1.850,-1.080)--(2.290,-0.720)--(2.350,-0.720)--(2.790,-0.360)--(2.850,-0.360)--(3.290,0.000)--(3.350,0.000)--(3.790,-0.720)--(4.650,-0.720)--(5.090,-1.440)--(5.840,-1.440);
\node[anchor=east,font=\scriptsize,inner sep=0pt] at (-.08,-0.720) {$3$};
\node[anchor=west,font=\scriptsize,inner sep=0pt] at (5.920,-1.440) {$3$};
\draw[rounded corners=1pt] (0.000,-0.360)--(0.250,-0.360)--(0.690,0.000)--(2.850,0.000)--(3.290,-0.720)--(3.350,-0.720)--(3.790,-0.360)--(5.150,-0.360)--(5.590,-1.080)--(5.840,-1.080);
\node[anchor=east,font=\scriptsize,inner sep=0pt] at (-.08,-0.360) {$4$};
\node[anchor=west,font=\scriptsize,inner sep=0pt] at (5.920,-1.080) {$4$};
\draw[rounded corners=1pt] (0.000,0.000)--(0.250,0.000)--(0.690,-0.720)--(1.050,-0.720)--(1.490,-0.360)--(2.350,-0.360)--(2.790,-1.080)--(4.150,-1.080)--(4.590,-1.800)--(5.840,-1.800);
\node[anchor=east,font=\scriptsize,inner sep=0pt] at (-.08,0.000) {$5$};
\node[anchor=west,font=\scriptsize,inner sep=0pt] at (5.920,-1.800) {$5$};
\draw[line width=.3pt] (0.260,-2.001)--(0.260,-2.061)--(0.680,-2.061)--(0.680,-2.001);
\node[anchor=north,font=\scriptsize,inner sep=2pt] at (0.470,-2.061) {$s_{3}(4)$};
\draw[line width=.3pt] (1.060,-2.001)--(1.060,-2.061)--(1.480,-2.061)--(1.480,-2.001);
\node[anchor=north,font=\scriptsize,inner sep=2pt] at (1.270,-2.061) {$s_{2}(3)$};
\draw[line width=.3pt] (1.860,-2.001)--(1.860,-2.061)--(3.780,-2.061)--(3.780,-2.001);
\node[anchor=north,font=\scriptsize,inner sep=2pt] at (2.820,-2.061) {$s_{1}(5)$};
\draw[line width=.3pt] (4.160,-2.001)--(4.160,-2.061)--(5.580,-2.061)--(5.580,-2.001);
\node[anchor=north,font=\scriptsize,inner sep=2pt] at (4.870,-2.061) {$s_{0}(3)$};
\end{tikzpicture}\hfill
\textup{(c)}\enspace\begin{tikzpicture}[x=1cm,y=1cm,baseline={([yshift=-0.25em]mid)},line width=.45pt]
\coordinate (mid) at (0,-1.500);
\fill[black!11,rounded corners=1.5pt] (0.250,-1.284) rectangle (0.650,-0.716);
\fill[black!11,rounded corners=1.5pt] (0.710,-1.484) rectangle (1.110,-0.916);
\fill[black!11,rounded corners=1.5pt] (1.170,-1.684) rectangle (1.570,-1.116);
\fill[black!11,rounded corners=1.5pt] (1.630,-1.884) rectangle (2.030,-1.316);
\fill[black!11,rounded corners=1.5pt] (2.090,-2.084) rectangle (2.490,-1.516);
\fill[black!11,rounded corners=1.5pt] (2.550,-2.284) rectangle (2.950,-1.716);
\draw[rounded corners=1pt] (0.000,-3.000)--(3.200,-3.000);
\node[anchor=east,font=\tiny,inner sep=0pt] at (-.08,-3.000) {$0$};
\node[anchor=west,font=\tiny,inner sep=0pt] at (3.280,-3.000) {$0$};
\draw[rounded corners=1pt] (0.000,-2.800)--(3.200,-2.800);
\node[anchor=east,font=\tiny,inner sep=0pt] at (-.08,-2.800) {$1$};
\node[anchor=west,font=\tiny,inner sep=0pt] at (3.280,-2.800) {$1$};
\draw[rounded corners=1pt] (0.000,-2.600)--(3.200,-2.600);
\node[anchor=east,font=\tiny,inner sep=0pt] at (-.08,-2.600) {$2$};
\node[anchor=west,font=\tiny,inner sep=0pt] at (3.280,-2.600) {$2$};
\draw[rounded corners=1pt] (0.000,-2.400)--(3.200,-2.400);
\node[anchor=east,font=\tiny,inner sep=0pt] at (-.08,-2.400) {$3$};
\node[anchor=west,font=\tiny,inner sep=0pt] at (3.280,-2.400) {$3$};
\draw[rounded corners=1pt] (0.000,-2.200)--(2.550,-2.200)--(2.950,-2.000)--(3.200,-2.000);
\node[anchor=east,font=\tiny,inner sep=0pt] at (-.08,-2.200) {$4$};
\node[anchor=west,font=\tiny,inner sep=0pt] at (3.280,-2.000) {$4$};
\draw[rounded corners=1pt] (0.000,-2.000)--(2.090,-2.000)--(2.490,-1.800)--(2.550,-1.800)--(2.950,-2.200)--(3.200,-2.200);
\node[anchor=east,font=\tiny,inner sep=0pt] at (-.08,-2.000) {$5$};
\node[anchor=west,font=\tiny,inner sep=0pt] at (3.280,-2.200) {$5$};
\draw[rounded corners=1pt] (0.000,-1.800)--(1.630,-1.800)--(2.030,-1.600)--(2.090,-1.600)--(2.490,-2.000)--(2.550,-2.000)--(2.950,-1.800)--(3.200,-1.800);
\node[anchor=east,font=\tiny,inner sep=0pt] at (-.08,-1.800) {$6$};
\node[anchor=west,font=\tiny,inner sep=0pt] at (3.280,-1.800) {$6$};
\draw[rounded corners=1pt] (0.000,-1.600)--(1.170,-1.600)--(1.570,-1.400)--(1.630,-1.400)--(2.030,-1.800)--(2.090,-1.800)--(2.490,-1.600)--(3.200,-1.600);
\node[anchor=east,font=\tiny,inner sep=0pt] at (-.08,-1.600) {$7$};
\node[anchor=west,font=\tiny,inner sep=0pt] at (3.280,-1.600) {$7$};
\draw[rounded corners=1pt] (0.000,-1.400)--(0.710,-1.400)--(1.110,-1.200)--(1.170,-1.200)--(1.570,-1.600)--(1.630,-1.600)--(2.030,-1.400)--(3.200,-1.400);
\node[anchor=east,font=\tiny,inner sep=0pt] at (-.08,-1.400) {$8$};
\node[anchor=west,font=\tiny,inner sep=0pt] at (3.280,-1.400) {$8$};
\draw[rounded corners=1pt] (0.000,-1.200)--(0.250,-1.200)--(0.650,-1.000)--(0.710,-1.000)--(1.110,-1.400)--(1.170,-1.400)--(1.570,-1.200)--(3.200,-1.200);
\node[anchor=east,font=\tiny,inner sep=0pt] at (-.08,-1.200) {$9$};
\node[anchor=west,font=\tiny,inner sep=0pt] at (3.280,-1.200) {$9$};
\draw[rounded corners=1pt] (0.000,-1.000)--(0.250,-1.000)--(0.650,-0.800)--(3.200,-0.800);
\node[anchor=east,font=\tiny,inner sep=0pt] at (-.08,-1.000) {$10$};
\node[anchor=west,font=\tiny,inner sep=0pt] at (3.280,-0.800) {$10$};
\draw[rounded corners=1pt] (0.000,-0.800)--(0.250,-0.800)--(0.650,-1.200)--(0.710,-1.200)--(1.110,-1.000)--(3.200,-1.000);
\node[anchor=east,font=\tiny,inner sep=0pt] at (-.08,-0.800) {$11$};
\node[anchor=west,font=\tiny,inner sep=0pt] at (3.280,-1.000) {$11$};
\draw[rounded corners=1pt] (0.000,-0.600)--(3.200,-0.600);
\node[anchor=east,font=\tiny,inner sep=0pt] at (-.08,-0.600) {$12$};
\node[anchor=west,font=\tiny,inner sep=0pt] at (3.280,-0.600) {$12$};
\draw[rounded corners=1pt] (0.000,-0.400)--(3.200,-0.400);
\node[anchor=east,font=\tiny,inner sep=0pt] at (-.08,-0.400) {$13$};
\node[anchor=west,font=\tiny,inner sep=0pt] at (3.280,-0.400) {$13$};
\draw[rounded corners=1pt] (0.000,-0.200)--(3.200,-0.200);
\node[anchor=east,font=\tiny,inner sep=0pt] at (-.08,-0.200) {$14$};
\node[anchor=west,font=\tiny,inner sep=0pt] at (3.280,-0.200) {$14$};
\draw[rounded corners=1pt] (0.000,0.000)--(3.200,0.000);
\node[anchor=east,font=\tiny,inner sep=0pt] at (-.08,0.000) {$15$};
\node[anchor=west,font=\tiny,inner sep=0pt] at (3.280,0.000) {$15$};
\draw[line width=.3pt] (0.260,-3.134)--(0.260,-3.194)--(0.640,-3.194)--(0.640,-3.134);
\node[anchor=north,font=\scriptsize,inner sep=2pt] at (0.450,-3.194) {$\omega_{9}$};
\draw[line width=.3pt] (0.720,-3.134)--(0.720,-3.194)--(1.100,-3.194)--(1.100,-3.134);
\node[anchor=north,font=\scriptsize,inner sep=2pt] at (0.910,-3.194) {$\omega_{8}$};
\draw[line width=.3pt] (1.180,-3.134)--(1.180,-3.194)--(1.560,-3.194)--(1.560,-3.134);
\node[anchor=north,font=\scriptsize,inner sep=2pt] at (1.370,-3.194) {$\omega_{7}$};
\draw[line width=.3pt] (1.640,-3.134)--(1.640,-3.194)--(2.020,-3.194)--(2.020,-3.134);
\node[anchor=north,font=\scriptsize,inner sep=2pt] at (1.830,-3.194) {$\omega_{6}$};
\draw[line width=.3pt] (2.100,-3.134)--(2.100,-3.194)--(2.480,-3.194)--(2.480,-3.134);
\node[anchor=north,font=\scriptsize,inner sep=2pt] at (2.290,-3.194) {$\omega_{5}$};
\draw[line width=.3pt] (2.560,-3.134)--(2.560,-3.194)--(2.940,-3.194)--(2.940,-3.134);
\node[anchor=north,font=\scriptsize,inner sep=2pt] at (2.750,-3.194) {$\omega_{4}$};
\end{tikzpicture}}
\caption{Lafont's canonical forms, drawn with one strand per
\emph{position}, rather than per circuit wire. Time runs left to right,
position~0 is at the bottom, and each grey box is a cycle.
(a)~The cycle $\omega_i$.
(b)~The canonical form $s_3(4)\,s_2(3)\,s_1(5)\,s_0(3)$ on six positions;
the stair to the last position repeats its final cycle.
(c)~The product $\omega_9\,\omega_8\,\omega_7\,\omega_6\,\omega_5\,\omega_4$
exchanges positions 4 and~5, and 10 and~11. It is the permutation
of the Toffoli gate in \Cref{fig:xcxccx-canon}(b).}
\label{fig:xcxccx-lafont}
\Description{Three drawings of wires that cross inside grey boxes. In the first, three wires labelled i, i+1, and i+2 from the bottom pass through one box: the wires of i and i+1 each move up one place, and the wire of i+2 comes down to the bottom. In the second, six wires labelled 0 to 5 from the bottom pass through nine boxes in four groups, labelled s3(4), s2(3), s1(5), and s0(3): one box on the wires 3 to 5, one on the wires 2 to 4, four boxes that climb from the wires 1 to 3 up to the wires 3 to 5 with the last box repeated, and three boxes that climb from the wires 0 to 2 up to the wires 2 to 4. At the right the strands arrive, from the bottom, in the order 5, 3, 4, 0, 2, 1. In the third, sixteen wires labelled 0 to 15 pass through six boxes labelled omega 9 down to omega 4, which step down from the wires 9 to 11 to the wires 4 to 6. At the right the strands of 4 and 5 have changed places, as have those of 10 and 11, and every other strand is back at its own height.}
\end{figure}

We permute $N$ \emph{positions}, numbered 0 to $N-1$.
Let $\omega_i$ be the $3$-cycle that maps $i$ to $i+1$, $i+1$ to $i+2$, and $i+2$ back
to $i$, fixing the other positions. These cycles generate all even
permutations. A \emph{stair} $s_d(j)$ takes a position~$d$ to a
\emph{target}~$j$ while fixing all positions below~$d$:
\[
s_d(j)=
\begin{cases}
\omega_d\,\omega_{d+1}\cdots\omega_{j-1},
  & d\le j\le N-2,\\
s_d(N-2)\,\omega_{N-3}, & j=N-1.
\end{cases}
\]
Here $0\le d\le N-3$, and $s_d(d)$ is the empty word.
A stair climbs through consecutive positions; reaching the last position
requires repeating its final cycle.
Lafont's canonical form is a product of stairs in descending order,
\[
s_{N-3}(j_{N-3})\cdots s_1(j_1)\,s_0(j_0),
\qquad d\le j_d\le N-1.
\]
Every even permutation has exactly one such form~\cite[Lemma~6]{lafont2003boolean}.
Thus a tuple of targets determines the permutation uniquely.
\Cref{fig:xcxccx-lafont} illustrates the cycles and stairs.

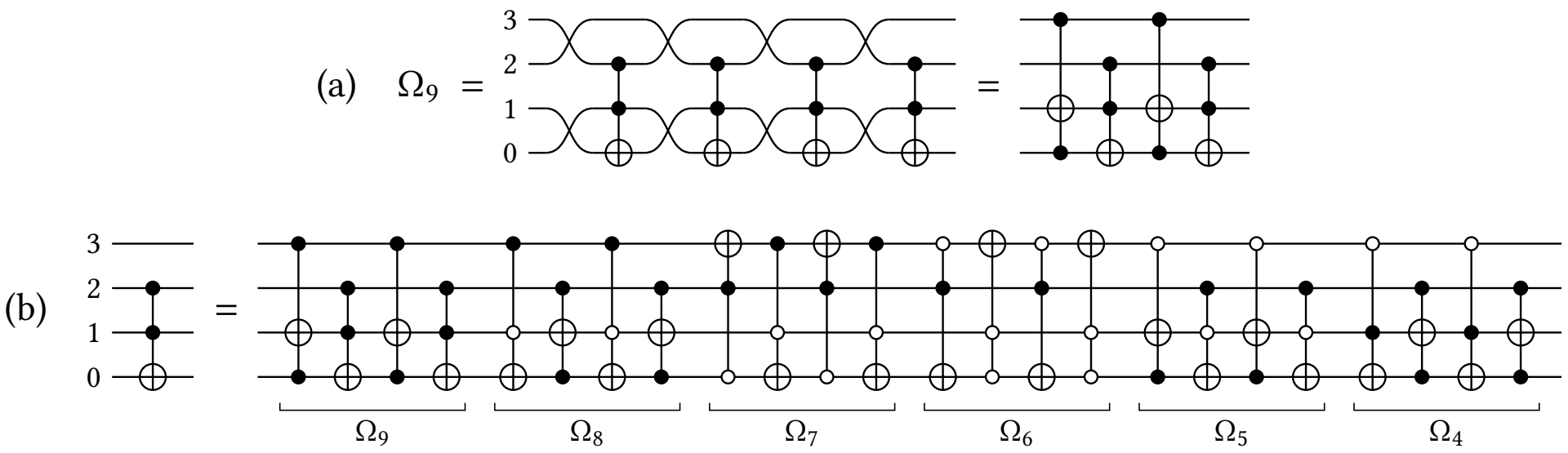
\begin{figure}[!htbp]
\centering
\small
\textup{(a)}\quad$\Omega_9$\xeq\begin{tikzpicture}[x=1cm,y=1cm,baseline={([yshift=-0.25em]mid)},line width=.45pt]
\coordinate (mid) at (0,-0.540);
\draw (0,0.000)--(0.140,0.000) (0.520,0.000)--(0.940,0.000) (1.320,0.000)--(1.740,0.000) (2.120,0.000)--(2.540,0.000) (2.920,0.000)--(3.460,0.000);
\node[anchor=east,font=\scriptsize,inner sep=0pt] at (-.08,0.000) {$3$};
\draw (0,-0.360)--(0.140,-0.360) (0.520,-0.360)--(0.940,-0.360) (1.320,-0.360)--(1.740,-0.360) (2.120,-0.360)--(2.540,-0.360) (2.920,-0.360)--(3.460,-0.360);
\node[anchor=east,font=\scriptsize,inner sep=0pt] at (-.08,-0.360) {$2$};
\draw (0,-0.720)--(0.140,-0.720) (0.520,-0.720)--(0.940,-0.720) (1.320,-0.720)--(1.740,-0.720) (2.120,-0.720)--(2.540,-0.720) (2.920,-0.720)--(3.460,-0.720);
\node[anchor=east,font=\scriptsize,inner sep=0pt] at (-.08,-0.720) {$1$};
\draw (0,-1.080)--(0.140,-1.080) (0.520,-1.080)--(0.940,-1.080) (1.320,-1.080)--(1.740,-1.080) (2.120,-1.080)--(2.540,-1.080) (2.920,-1.080)--(3.460,-1.080);
\node[anchor=east,font=\scriptsize,inner sep=0pt] at (-.08,-1.080) {$0$};
\draw (0.140,-0.720) to[out=0,in=180] (0.520,-1.080);
\draw (0.140,-1.080) to[out=0,in=180] (0.520,-0.720);
\draw (0.140,0.000) to[out=0,in=180] (0.520,-0.360);
\draw (0.140,-0.360) to[out=0,in=180] (0.520,0.000);
\draw (0.730,-0.360)--(0.730,-1.080);
\filldraw[fill=black] (0.730,-0.360) circle[radius=1.5pt];
\filldraw[fill=black] (0.730,-0.720) circle[radius=1.5pt];
\draw[fill=white] (0.730,-1.080) circle[radius=3pt];
\draw (0.625,-1.080)--(0.835,-1.080) (0.730,-1.185)--(0.730,-0.975);
\draw (0.940,-0.720) to[out=0,in=180] (1.320,-1.080);
\draw (0.940,-1.080) to[out=0,in=180] (1.320,-0.720);
\draw (0.940,0.000) to[out=0,in=180] (1.320,-0.360);
\draw (0.940,-0.360) to[out=0,in=180] (1.320,0.000);
\draw (1.530,-0.360)--(1.530,-1.080);
\filldraw[fill=black] (1.530,-0.360) circle[radius=1.5pt];
\filldraw[fill=black] (1.530,-0.720) circle[radius=1.5pt];
\draw[fill=white] (1.530,-1.080) circle[radius=3pt];
\draw (1.425,-1.080)--(1.635,-1.080) (1.530,-1.185)--(1.530,-0.975);
\draw (1.740,-0.720) to[out=0,in=180] (2.120,-1.080);
\draw (1.740,-1.080) to[out=0,in=180] (2.120,-0.720);
\draw (1.740,0.000) to[out=0,in=180] (2.120,-0.360);
\draw (1.740,-0.360) to[out=0,in=180] (2.120,0.000);
\draw (2.330,-0.360)--(2.330,-1.080);
\filldraw[fill=black] (2.330,-0.360) circle[radius=1.5pt];
\filldraw[fill=black] (2.330,-0.720) circle[radius=1.5pt];
\draw[fill=white] (2.330,-1.080) circle[radius=3pt];
\draw (2.225,-1.080)--(2.435,-1.080) (2.330,-1.185)--(2.330,-0.975);
\draw (2.540,-0.720) to[out=0,in=180] (2.920,-1.080);
\draw (2.540,-1.080) to[out=0,in=180] (2.920,-0.720);
\draw (2.540,0.000) to[out=0,in=180] (2.920,-0.360);
\draw (2.540,-0.360) to[out=0,in=180] (2.920,0.000);
\draw (3.130,-0.360)--(3.130,-1.080);
\filldraw[fill=black] (3.130,-0.360) circle[radius=1.5pt];
\filldraw[fill=black] (3.130,-0.720) circle[radius=1.5pt];
\draw[fill=white] (3.130,-1.080) circle[radius=3pt];
\draw (3.025,-1.080)--(3.235,-1.080) (3.130,-1.185)--(3.130,-0.975);
\end{tikzpicture}\xeq\begin{tikzpicture}[x=1cm,y=1cm,baseline={([yshift=-0.25em]mid)},line width=.45pt]
\coordinate (mid) at (0,-0.540);
\draw (0,0.000)--(1.860,0.000);
\draw (0,-0.360)--(1.860,-0.360);
\draw (0,-0.720)--(1.860,-0.720);
\draw (0,-1.080)--(1.860,-1.080);
\draw (0.330,0.000)--(0.330,-1.080);
\filldraw[fill=black] (0.330,0.000) circle[radius=1.5pt];
\filldraw[fill=black] (0.330,-1.080) circle[radius=1.5pt];
\draw[fill=white] (0.330,-0.720) circle[radius=3pt];
\draw (0.225,-0.720)--(0.435,-0.720) (0.330,-0.825)--(0.330,-0.615);
\draw (0.730,-0.360)--(0.730,-1.080);
\filldraw[fill=black] (0.730,-0.360) circle[radius=1.5pt];
\filldraw[fill=black] (0.730,-0.720) circle[radius=1.5pt];
\draw[fill=white] (0.730,-1.080) circle[radius=3pt];
\draw (0.625,-1.080)--(0.835,-1.080) (0.730,-1.185)--(0.730,-0.975);
\draw (1.130,0.000)--(1.130,-1.080);
\filldraw[fill=black] (1.130,0.000) circle[radius=1.5pt];
\filldraw[fill=black] (1.130,-1.080) circle[radius=1.5pt];
\draw[fill=white] (1.130,-0.720) circle[radius=3pt];
\draw (1.025,-0.720)--(1.235,-0.720) (1.130,-0.825)--(1.130,-0.615);
\draw (1.530,-0.360)--(1.530,-1.080);
\filldraw[fill=black] (1.530,-0.360) circle[radius=1.5pt];
\filldraw[fill=black] (1.530,-0.720) circle[radius=1.5pt];
\draw[fill=white] (1.530,-1.080) circle[radius=3pt];
\draw (1.425,-1.080)--(1.635,-1.080) (1.530,-1.185)--(1.530,-0.975);
\end{tikzpicture}
\par\vspace{1.5em}
\textup{(b)}\quad\begin{tikzpicture}[x=1cm,y=1cm,baseline={([yshift=-0.25em]mid)},line width=.45pt]
\coordinate (mid) at (0,-0.540);
\draw (0,0.000)--(0.660,0.000);
\node[anchor=east,font=\scriptsize,inner sep=0pt] at (-.08,0.000) {$3$};
\draw (0,-0.360)--(0.660,-0.360);
\node[anchor=east,font=\scriptsize,inner sep=0pt] at (-.08,-0.360) {$2$};
\draw (0,-0.720)--(0.660,-0.720);
\node[anchor=east,font=\scriptsize,inner sep=0pt] at (-.08,-0.720) {$1$};
\draw (0,-1.080)--(0.660,-1.080);
\node[anchor=east,font=\scriptsize,inner sep=0pt] at (-.08,-1.080) {$0$};
\draw (0.330,-0.360)--(0.330,-1.080);
\filldraw[fill=black] (0.330,-0.360) circle[radius=1.5pt];
\filldraw[fill=black] (0.330,-0.720) circle[radius=1.5pt];
\draw[fill=white] (0.330,-1.080) circle[radius=3pt];
\draw (0.225,-1.080)--(0.435,-1.080) (0.330,-1.185)--(0.330,-0.975);
\end{tikzpicture}\xeq\begin{tikzpicture}[x=1cm,y=1cm,baseline={([yshift=-0.25em]mid)},line width=.45pt]
\coordinate (mid) at (0,-0.540);
\draw (0,0.000)--(10.560,0.000);
\draw (0,-0.360)--(10.560,-0.360);
\draw (0,-0.720)--(10.560,-0.720);
\draw (0,-1.080)--(10.560,-1.080);
\draw (0.330,0.000)--(0.330,-1.080);
\filldraw[fill=black] (0.330,0.000) circle[radius=1.5pt];
\filldraw[fill=black] (0.330,-1.080) circle[radius=1.5pt];
\draw[fill=white] (0.330,-0.720) circle[radius=3pt];
\draw (0.225,-0.720)--(0.435,-0.720) (0.330,-0.825)--(0.330,-0.615);
\draw (0.730,-0.360)--(0.730,-1.080);
\filldraw[fill=black] (0.730,-0.360) circle[radius=1.5pt];
\filldraw[fill=black] (0.730,-0.720) circle[radius=1.5pt];
\draw[fill=white] (0.730,-1.080) circle[radius=3pt];
\draw (0.625,-1.080)--(0.835,-1.080) (0.730,-1.185)--(0.730,-0.975);
\draw (1.130,0.000)--(1.130,-1.080);
\filldraw[fill=black] (1.130,0.000) circle[radius=1.5pt];
\filldraw[fill=black] (1.130,-1.080) circle[radius=1.5pt];
\draw[fill=white] (1.130,-0.720) circle[radius=3pt];
\draw (1.025,-0.720)--(1.235,-0.720) (1.130,-0.825)--(1.130,-0.615);
\draw (1.530,-0.360)--(1.530,-1.080);
\filldraw[fill=black] (1.530,-0.360) circle[radius=1.5pt];
\filldraw[fill=black] (1.530,-0.720) circle[radius=1.5pt];
\draw[fill=white] (1.530,-1.080) circle[radius=3pt];
\draw (1.425,-1.080)--(1.635,-1.080) (1.530,-1.185)--(1.530,-0.975);
\draw (2.070,0.000)--(2.070,-1.080);
\filldraw[fill=black] (2.070,0.000) circle[radius=1.5pt];
\filldraw[fill=white] (2.070,-0.720) circle[radius=1.5pt];
\draw[fill=white] (2.070,-1.080) circle[radius=3pt];
\draw (1.965,-1.080)--(2.175,-1.080) (2.070,-1.185)--(2.070,-0.975);
\draw (2.470,-0.360)--(2.470,-1.080);
\filldraw[fill=black] (2.470,-0.360) circle[radius=1.5pt];
\filldraw[fill=black] (2.470,-1.080) circle[radius=1.5pt];
\draw[fill=white] (2.470,-0.720) circle[radius=3pt];
\draw (2.365,-0.720)--(2.575,-0.720) (2.470,-0.825)--(2.470,-0.615);
\draw (2.870,0.000)--(2.870,-1.080);
\filldraw[fill=black] (2.870,0.000) circle[radius=1.5pt];
\filldraw[fill=white] (2.870,-0.720) circle[radius=1.5pt];
\draw[fill=white] (2.870,-1.080) circle[radius=3pt];
\draw (2.765,-1.080)--(2.975,-1.080) (2.870,-1.185)--(2.870,-0.975);
\draw (3.270,-0.360)--(3.270,-1.080);
\filldraw[fill=black] (3.270,-0.360) circle[radius=1.5pt];
\filldraw[fill=black] (3.270,-1.080) circle[radius=1.5pt];
\draw[fill=white] (3.270,-0.720) circle[radius=3pt];
\draw (3.165,-0.720)--(3.375,-0.720) (3.270,-0.825)--(3.270,-0.615);
\draw (3.810,0.000)--(3.810,-1.080);
\filldraw[fill=black] (3.810,-0.360) circle[radius=1.5pt];
\filldraw[fill=white] (3.810,-1.080) circle[radius=1.5pt];
\draw[fill=white] (3.810,0.000) circle[radius=3pt];
\draw (3.705,0.000)--(3.915,0.000) (3.810,-0.105)--(3.810,0.105);
\draw (4.210,0.000)--(4.210,-1.080);
\filldraw[fill=black] (4.210,0.000) circle[radius=1.5pt];
\filldraw[fill=white] (4.210,-0.720) circle[radius=1.5pt];
\draw[fill=white] (4.210,-1.080) circle[radius=3pt];
\draw (4.105,-1.080)--(4.315,-1.080) (4.210,-1.185)--(4.210,-0.975);
\draw (4.610,0.000)--(4.610,-1.080);
\filldraw[fill=black] (4.610,-0.360) circle[radius=1.5pt];
\filldraw[fill=white] (4.610,-1.080) circle[radius=1.5pt];
\draw[fill=white] (4.610,0.000) circle[radius=3pt];
\draw (4.505,0.000)--(4.715,0.000) (4.610,-0.105)--(4.610,0.105);
\draw (5.010,0.000)--(5.010,-1.080);
\filldraw[fill=black] (5.010,0.000) circle[radius=1.5pt];
\filldraw[fill=white] (5.010,-0.720) circle[radius=1.5pt];
\draw[fill=white] (5.010,-1.080) circle[radius=3pt];
\draw (4.905,-1.080)--(5.115,-1.080) (5.010,-1.185)--(5.010,-0.975);
\draw (5.550,0.000)--(5.550,-1.080);
\filldraw[fill=white] (5.550,0.000) circle[radius=1.5pt];
\filldraw[fill=black] (5.550,-0.360) circle[radius=1.5pt];
\draw[fill=white] (5.550,-1.080) circle[radius=3pt];
\draw (5.445,-1.080)--(5.655,-1.080) (5.550,-1.185)--(5.550,-0.975);
\draw (5.950,0.000)--(5.950,-1.080);
\filldraw[fill=white] (5.950,-0.720) circle[radius=1.5pt];
\filldraw[fill=white] (5.950,-1.080) circle[radius=1.5pt];
\draw[fill=white] (5.950,0.000) circle[radius=3pt];
\draw (5.845,0.000)--(6.055,0.000) (5.950,-0.105)--(5.950,0.105);
\draw (6.350,0.000)--(6.350,-1.080);
\filldraw[fill=white] (6.350,0.000) circle[radius=1.5pt];
\filldraw[fill=black] (6.350,-0.360) circle[radius=1.5pt];
\draw[fill=white] (6.350,-1.080) circle[radius=3pt];
\draw (6.245,-1.080)--(6.455,-1.080) (6.350,-1.185)--(6.350,-0.975);
\draw (6.750,0.000)--(6.750,-1.080);
\filldraw[fill=white] (6.750,-0.720) circle[radius=1.5pt];
\filldraw[fill=white] (6.750,-1.080) circle[radius=1.5pt];
\draw[fill=white] (6.750,0.000) circle[radius=3pt];
\draw (6.645,0.000)--(6.855,0.000) (6.750,-0.105)--(6.750,0.105);
\draw (7.290,0.000)--(7.290,-1.080);
\filldraw[fill=white] (7.290,0.000) circle[radius=1.5pt];
\filldraw[fill=black] (7.290,-1.080) circle[radius=1.5pt];
\draw[fill=white] (7.290,-0.720) circle[radius=3pt];
\draw (7.185,-0.720)--(7.395,-0.720) (7.290,-0.825)--(7.290,-0.615);
\draw (7.690,-0.360)--(7.690,-1.080);
\filldraw[fill=black] (7.690,-0.360) circle[radius=1.5pt];
\filldraw[fill=white] (7.690,-0.720) circle[radius=1.5pt];
\draw[fill=white] (7.690,-1.080) circle[radius=3pt];
\draw (7.585,-1.080)--(7.795,-1.080) (7.690,-1.185)--(7.690,-0.975);
\draw (8.090,0.000)--(8.090,-1.080);
\filldraw[fill=white] (8.090,0.000) circle[radius=1.5pt];
\filldraw[fill=black] (8.090,-1.080) circle[radius=1.5pt];
\draw[fill=white] (8.090,-0.720) circle[radius=3pt];
\draw (7.985,-0.720)--(8.195,-0.720) (8.090,-0.825)--(8.090,-0.615);
\draw (8.490,-0.360)--(8.490,-1.080);
\filldraw[fill=black] (8.490,-0.360) circle[radius=1.5pt];
\filldraw[fill=white] (8.490,-0.720) circle[radius=1.5pt];
\draw[fill=white] (8.490,-1.080) circle[radius=3pt];
\draw (8.385,-1.080)--(8.595,-1.080) (8.490,-1.185)--(8.490,-0.975);
\draw (9.030,0.000)--(9.030,-1.080);
\filldraw[fill=white] (9.030,0.000) circle[radius=1.5pt];
\filldraw[fill=black] (9.030,-0.720) circle[radius=1.5pt];
\draw[fill=white] (9.030,-1.080) circle[radius=3pt];
\draw (8.925,-1.080)--(9.135,-1.080) (9.030,-1.185)--(9.030,-0.975);
\draw (9.430,-0.360)--(9.430,-1.080);
\filldraw[fill=black] (9.430,-0.360) circle[radius=1.5pt];
\filldraw[fill=black] (9.430,-1.080) circle[radius=1.5pt];
\draw[fill=white] (9.430,-0.720) circle[radius=3pt];
\draw (9.325,-0.720)--(9.535,-0.720) (9.430,-0.825)--(9.430,-0.615);
\draw (9.830,0.000)--(9.830,-1.080);
\filldraw[fill=white] (9.830,0.000) circle[radius=1.5pt];
\filldraw[fill=black] (9.830,-0.720) circle[radius=1.5pt];
\draw[fill=white] (9.830,-1.080) circle[radius=3pt];
\draw (9.725,-1.080)--(9.935,-1.080) (9.830,-1.185)--(9.830,-0.975);
\draw (10.230,-0.360)--(10.230,-1.080);
\filldraw[fill=black] (10.230,-0.360) circle[radius=1.5pt];
\filldraw[fill=black] (10.230,-1.080) circle[radius=1.5pt];
\draw[fill=white] (10.230,-0.720) circle[radius=3pt];
\draw (10.125,-0.720)--(10.335,-0.720) (10.230,-0.825)--(10.230,-0.615);
\draw[line width=.3pt] (0.180,-1.290)--(0.180,-1.350)--(1.680,-1.350)--(1.680,-1.290);
\node[anchor=north,font=\scriptsize,inner sep=2pt] at (0.930,-1.350) {$\Omega_{9}$};
\draw[line width=.3pt] (1.920,-1.290)--(1.920,-1.350)--(3.420,-1.350)--(3.420,-1.290);
\node[anchor=north,font=\scriptsize,inner sep=2pt] at (2.670,-1.350) {$\Omega_{8}$};
\draw[line width=.3pt] (3.660,-1.290)--(3.660,-1.350)--(5.160,-1.350)--(5.160,-1.290);
\node[anchor=north,font=\scriptsize,inner sep=2pt] at (4.410,-1.350) {$\Omega_{7}$};
\draw[line width=.3pt] (5.400,-1.290)--(5.400,-1.350)--(6.900,-1.350)--(6.900,-1.290);
\node[anchor=north,font=\scriptsize,inner sep=2pt] at (6.150,-1.350) {$\Omega_{6}$};
\draw[line width=.3pt] (7.140,-1.290)--(7.140,-1.350)--(8.640,-1.350)--(8.640,-1.290);
\node[anchor=north,font=\scriptsize,inner sep=2pt] at (7.890,-1.350) {$\Omega_{5}$};
\draw[line width=.3pt] (8.880,-1.290)--(8.880,-1.350)--(10.380,-1.350)--(10.380,-1.290);
\node[anchor=north,font=\scriptsize,inner sep=2pt] at (9.630,-1.350) {$\Omega_{4}$};
\end{tikzpicture}
\caption{Canonical forms as four-wire circuits.
(a)~The definition of $\Omega_9$ (two swaps followed by a Toffoli,
repeated four times) and an equal commutator of two Toffoli gates.
(b)~A Toffoli gate and its canonical circuit
$\Omega_9\,\Omega_8\,\Omega_7\,\Omega_6\,\Omega_5\,\Omega_4$,
corresponding to \Cref{fig:xcxccx-lafont}(c).
Each cycle is drawn in its commutator form; all equalities are
derivable from $\mathcal{R}$.}
\label{fig:xcxccx-canon}
\Description{Two rows of circuits on four wires. In the first row, the cycle Omega 9 is drawn as a block repeated four times: two crossings, of the wires 0 and 1 and of the wires 2 and 3, and then a Toffoli gate with its controls on the wires 2 and 1 and its target on wire 0. It equals a circuit of four Toffoli gates: one with its controls on the wires 3 and 0 and its target on wire 1, one with its controls on the wires 2 and 1 and its target on wire 0, and the same two again. In the second row, a single Toffoli gate with its controls on the wires 2 and 1 and its target on wire 0 equals a circuit of twenty-four Toffoli gates in six groups of four, labelled Omega 9 down to Omega 4. Each group is a commutator of two Toffoli gates, some with open controls.}
\end{figure}

For four-wire circuits, the positions are the sixteen bit strings.
We number them along the reflected Gray code: position~$i$ is the
bit string representing $i\oplus\lfloor i/2\rfloor$, where $\oplus$
here means bitwise exclusive-or. Written out, the positions
$0,1,\dots,15$ are the bit strings
\[
\mbox{\small\setlength{\arraycolsep}{3.2pt}$\begin{array}{@{}*{16}{c}@{}}
0&1&2&3&4&5&6&7&8&9&10&11&12&13&14&15\\
0000&0001&0011&0010&0110&0111&0101&0100&1100&1101&1111&1110&1010&1011&1001&1000
\end{array}$}
\]
Consecutive positions differ on
one wire. Each cycle $\omega_i$ is realized by a circuit $\Omega_i$,
which we prove equal modulo~$\mathcal{R}$ to a commutator of two
Toffoli gates, possibly with open controls
(\Cref{fig:xcxccx-canon}(a)).
Replacing each $\omega_i$ in a canonical form by $\Omega_i$ gives
the \emph{canonical circuit} $\mathrm{Can}(j_0,\dots,j_{13})$.

\begin{theorem}[normal form]\label{thm:xcxccx-nf}
Every four-wire circuit $C$ is equal modulo~$\mathcal{R}$ to exactly one canonical circuit, the one with the targets of the permutation that $C$ carries out. Moreover, $(j_0,\dots,j_{13})\mapsto\llbracket\mathrm{Can}(j_0,\dots,j_{13})\rrbracket$ is a bijection from the $16!/2$ tuples of targets onto $\mathrm{Alt}(16)$.
\end{theorem}

For example, the Toffoli in \Cref{fig:xcxccx-canon}(b) has its
controls on wires 2 and~1 and its target on wire~0. It flips the
last bit of a bit string exactly when the two middle bits are both~$1$,
so it exchanges $0110$ with $0111$, and $1111$ with $1110$. These are
positions 4 and~5, and 10 and~11. Its permutation has canonical
form $\omega_9\,\omega_8\,\omega_7\,\omega_6\,\omega_5\,\omega_4$:
six stairs of one cycle each, with the remaining stairs empty.
The corresponding canonical circuit is
$\Omega_9\,\Omega_8\,\Omega_7\,\Omega_6\,\Omega_5\,\Omega_4$.

The formalization's \aid{MainTheorem} module exposes soundness,
completeness, the presentation of $\mathrm{Alt}(16)$, and the two
normal-form properties~\cite{equacert2026artifact}.
In the statements below, $\vdash^{\mathsf{R}}$ denotes equality
modulo~$\mathcal{R}$ and $\doteq$ denotes pointwise equality of
functions on bit strings. The type \aid{NF} contains the tuples of
targets, \aid{canon x} constructs the corresponding circuit, and
\aid{nf w} returns the targets of the permutation denoted by \aid{w}.
The last two statements assert that normalization preserves the
circuit modulo~$\mathcal{R}$ and that distinct tuples denote
distinct permutations.

\par\vskip\medskipamount\noindent\begin{minipage}{\linewidth}
\begin{agdacode}[escapechar=@]
soundᴿ : ∀ {n} {w v : Circuit n} → ⊢ᴿ w ≈ v → ⟦ w ⟧ ≐ ⟦ v ⟧@\agdatag{agda:x-sound}@
completeᴿ : ∀ {w v : Circuit 4} → ⟦ w ⟧ ≐ ⟦ v ⟧ → ⊢ᴿ w ≈ v@\agdatag{agda:x-complete}@
presentationᴿ : (4 RRel,_===_) IsPresentationOf Alt-group 16@\agdatag{agda:x-alt}@
normal-formᴿ : (w : Circuit 4) → ⊢ᴿ canon (nf w) ≈ w@\agdatag{agda:x-nf}@
canon-unique : ∀ {x y : NF} → ⟦ canon x ⟧ ≐ ⟦ canon y ⟧ → x ≡ y@\agdatag{agda:x-unique}@
\end{agdacode}
\end{minipage}\par\vskip\medskipamount

\FloatBarrier
\subsection{Constructing and Checking the Proof}\label{sec:xcxccx-construction}

The proof follows the transfer strategy of \Cref{fig:translation}.
Lafont's presentation~$\mathcal{T}$ of $\mathrm{Alt}(16)$ and its canonical forms
are already proved in EquaCert. We connect that presentation to
$\mathcal{R}$ by two changes of presentation.
This reduces the new completeness theorem to concrete equations
between circuits.

\paragraph{Translating the Known Presentation}
The first change of presentation replaces Lafont's cycles by the
circuits $\Omega_i$. The resulting \emph{translated relation}
contains 111 equations: 105 relations between the cycles and 6
equations expressing the three basic gates and the three adjacent
swaps as products of cycles. The framework proves this relation
complete by checking the translations and their inverse properties.

\paragraph{Deriving the Circuit Equations}
To derive those 111 equations from $\mathcal{R}$, we first prove
completeness on at most three wires by transfer from the library's
Coxeter presentation of the symmetric groups. Search based on 
the Knuth--Bendix completion algorithm finds the
required derivations from the seven rules.
This smaller completeness result then supplies steps for the
four-wire proof: an equality between circuits on three adjacent
wires can be established by directly comparing their permutations.
Together with thirteen rule instances involving all four wires,
these steps form the basis of the search.
Additional lemmas about $\X$ gates and swaps transform rewrite rules
to other wire placements.

The search derives the 105 cycle relations and the 6 gate
equations. Each resulting derivation uses only $\mathcal{R}$ and
previously proved lemmas.

\paragraph{Transferring Completeness and Normal Forms}
The second change of presentation identifies equality generated
by the translated relation with equality modulo~$\mathcal{R}$.
Completeness of the translated relation therefore gives
\Cref{thm:xcxccx-complete}. Translating Lafont's canonical forms
back to circuits gives existence of the normal form, and their
semantic uniqueness gives \Cref{thm:xcxccx-nf}.
The new proof thus reuses the group presentations and their
normal-form results, while the generated derivations establish
the connection to the seven circuit equations.

\paragraph{Checking the Search Output}
A small proof engine checks the generated derivations.
It represents an equation as two lists of generators together
with a proof that their circuits are equal. Each rewrite step
names a previously established equation, a direction, and a
position at which to apply it. Agda evaluates the side conditions
and checks the resulting proof.
The search scripts need not be trusted: their output is accepted
only through this engine.

The scripts use Knuth--Bendix completion for the two- and three-wire
derivations and bounded search for the four-wire relations.
They also expand intermediate lemmas into steps of the engine.
The four-wire output contains 788 equations and 15,607 steps,
which Agda replays in about 20~seconds.

\begin{figure}[!htbp]
\centering
\small
\textup{(a)}\quad\begin{tikzpicture}[x=1cm,y=1cm,baseline={([yshift=-0.25em]mid)},line width=.45pt]
\coordinate (mid) at (0,-0.360);
\fill[black!11,rounded corners=1.5pt] (0.250,-0.871) rectangle (0.690,0.151);
\fill[black!11,rounded corners=1.5pt] (0.910,-0.871) rectangle (1.350,0.151);
\fill[black!11,rounded corners=1.5pt] (1.570,-0.871) rectangle (2.010,0.151);
\draw[rounded corners=1pt] (0.000,-0.720)--(0.250,-0.720)--(0.690,-0.360)--(0.910,-0.360)--(1.350,0.000)--(1.570,0.000)--(2.010,-0.720)--(2.260,-0.720);
\node[anchor=east,font=\scriptsize,inner sep=0pt] at (-.08,-0.720) {$9$};
\node[anchor=west,font=\scriptsize,inner sep=0pt] at (2.340,-0.720) {$9$};
\draw[rounded corners=1pt] (0.000,-0.360)--(0.250,-0.360)--(0.690,0.000)--(0.910,0.000)--(1.350,-0.720)--(1.570,-0.720)--(2.010,-0.360)--(2.260,-0.360);
\node[anchor=east,font=\scriptsize,inner sep=0pt] at (-.08,-0.360) {$10$};
\node[anchor=west,font=\scriptsize,inner sep=0pt] at (2.340,-0.360) {$10$};
\draw[rounded corners=1pt] (0.000,0.000)--(0.250,0.000)--(0.690,-0.720)--(0.910,-0.720)--(1.350,-0.360)--(1.570,-0.360)--(2.010,0.000)--(2.260,0.000);
\node[anchor=east,font=\scriptsize,inner sep=0pt] at (-.08,0.000) {$11$};
\node[anchor=west,font=\scriptsize,inner sep=0pt] at (2.340,0.000) {$11$};
\draw[line width=.3pt] (0.260,-0.921)--(0.260,-0.981)--(0.680,-0.981)--(0.680,-0.921);
\node[anchor=north,font=\scriptsize,inner sep=2pt] at (0.470,-0.981) {$\omega_9$};
\draw[line width=.3pt] (0.920,-0.921)--(0.920,-0.981)--(1.340,-0.981)--(1.340,-0.921);
\node[anchor=north,font=\scriptsize,inner sep=2pt] at (1.130,-0.981) {$\omega_9$};
\draw[line width=.3pt] (1.580,-0.921)--(1.580,-0.981)--(2.000,-0.981)--(2.000,-0.921);
\node[anchor=north,font=\scriptsize,inner sep=2pt] at (1.790,-0.981) {$\omega_9$};
\end{tikzpicture}\xeq\begin{tikzpicture}[x=1cm,y=1cm,baseline={([yshift=-0.25em]mid)},line width=.45pt]
\coordinate (mid) at (0,-0.360);
\draw[rounded corners=1pt] (0.000,-0.720)--(0.440,-0.720);
\node[anchor=east,font=\scriptsize,inner sep=0pt] at (-.08,-0.720) {$9$};
\node[anchor=west,font=\scriptsize,inner sep=0pt] at (0.520,-0.720) {$9$};
\draw[rounded corners=1pt] (0.000,-0.360)--(0.440,-0.360);
\node[anchor=east,font=\scriptsize,inner sep=0pt] at (-.08,-0.360) {$10$};
\node[anchor=west,font=\scriptsize,inner sep=0pt] at (0.520,-0.360) {$10$};
\draw[rounded corners=1pt] (0.000,0.000)--(0.440,0.000);
\node[anchor=east,font=\scriptsize,inner sep=0pt] at (-.08,0.000) {$11$};
\node[anchor=west,font=\scriptsize,inner sep=0pt] at (0.520,0.000) {$11$};
\end{tikzpicture}\unskip
\hspace{1.2cm}%
\textup{(b)}\quad\begin{tikzpicture}[x=1cm,y=1cm,baseline={([yshift=-0.25em]mid)},line width=.45pt]
\coordinate (mid) at (0,-0.540);
\draw (0,0.000)--(2.260,0.000);
\node[anchor=east,font=\scriptsize,inner sep=0pt] at (-.08,0.000) {$3$};
\draw (0,-0.360)--(2.260,-0.360);
\node[anchor=east,font=\scriptsize,inner sep=0pt] at (-.08,-0.360) {$2$};
\draw (0,-0.720)--(2.260,-0.720);
\node[anchor=east,font=\scriptsize,inner sep=0pt] at (-.08,-0.720) {$1$};
\draw (0,-1.080)--(2.260,-1.080);
\node[anchor=east,font=\scriptsize,inner sep=0pt] at (-.08,-1.080) {$0$};
\draw (0.330,-0.360)--(0.330,-1.080);
\filldraw[fill=black] (0.330,-0.360) circle[radius=1.5pt];
\filldraw[fill=black] (0.330,-1.080) circle[radius=1.5pt];
\draw[fill=white] (0.330,-0.720) circle[radius=3pt];
\draw (0.225,-0.720)--(0.435,-0.720) (0.330,-0.825)--(0.330,-0.615);
\draw (0.730,0.000)--(0.730,-1.080);
\filldraw[fill=black] (0.730,0.000) circle[radius=1.5pt];
\filldraw[fill=black] (0.730,-0.720) circle[radius=1.5pt];
\draw[fill=white] (0.730,-1.080) circle[radius=3pt];
\draw (0.625,-1.080)--(0.835,-1.080) (0.730,-1.185)--(0.730,-0.975);
\draw (1.130,-0.360)--(1.130,-1.080);
\filldraw[fill=black] (1.130,-0.360) circle[radius=1.5pt];
\filldraw[fill=black] (1.130,-1.080) circle[radius=1.5pt];
\draw[fill=white] (1.130,-0.720) circle[radius=3pt];
\draw (1.025,-0.720)--(1.235,-0.720) (1.130,-0.825)--(1.130,-0.615);
\draw (1.530,0.000)--(1.530,-1.080);
\filldraw[fill=black] (1.530,0.000) circle[radius=1.5pt];
\filldraw[fill=black] (1.530,-0.720) circle[radius=1.5pt];
\draw[fill=white] (1.530,-1.080) circle[radius=3pt];
\draw (1.425,-1.080)--(1.635,-1.080) (1.530,-1.185)--(1.530,-0.975);
\draw (1.930,-0.360)--(1.930,-1.080);
\filldraw[fill=black] (1.930,-0.360) circle[radius=1.5pt];
\filldraw[fill=black] (1.930,-1.080) circle[radius=1.5pt];
\draw[fill=white] (1.930,-0.720) circle[radius=3pt];
\draw (1.825,-0.720)--(2.035,-0.720) (1.930,-0.825)--(1.930,-0.615);
\node[anchor=north,font=\scriptsize,inner sep=0pt] at (0.330,-1.250) {$P$};
\node[anchor=north,font=\scriptsize,inner sep=0pt] at (0.730,-1.250) {$Q$};
\node[anchor=north,font=\scriptsize,inner sep=0pt] at (1.130,-1.250) {$P$};
\node[anchor=north,font=\scriptsize,inner sep=0pt] at (1.530,-1.250) {$Q$};
\node[anchor=north,font=\scriptsize,inner sep=0pt] at (1.930,-1.250) {$P$};
\end{tikzpicture}\xeq\begin{tikzpicture}[x=1cm,y=1cm,baseline={([yshift=-0.25em]mid)},line width=.45pt]
\coordinate (mid) at (0,-0.540);
\draw (0,0.000)--(2.260,0.000);
\draw (0,-0.360)--(2.260,-0.360);
\draw (0,-0.720)--(2.260,-0.720);
\draw (0,-1.080)--(2.260,-1.080);
\draw (0.330,-0.720)--(0.330,-1.080);
\filldraw[fill=black] (0.330,-1.080) circle[radius=1.5pt];
\draw[fill=white] (0.330,-0.720) circle[radius=3pt];
\draw (0.225,-0.720)--(0.435,-0.720) (0.330,-0.825)--(0.330,-0.615);
\draw (0.730,0.000)--(0.730,-1.080);
\filldraw[fill=black] (0.730,0.000) circle[radius=1.5pt];
\filldraw[fill=black] (0.730,-0.720) circle[radius=1.5pt];
\draw[fill=white] (0.730,-1.080) circle[radius=3pt];
\draw (0.625,-1.080)--(0.835,-1.080) (0.730,-1.185)--(0.730,-0.975);
\draw (1.130,-0.360)--(1.130,-1.080);
\filldraw[fill=black] (1.130,-0.360) circle[radius=1.5pt];
\filldraw[fill=black] (1.130,-1.080) circle[radius=1.5pt];
\draw[fill=white] (1.130,-0.720) circle[radius=3pt];
\draw (1.025,-0.720)--(1.235,-0.720) (1.130,-0.825)--(1.130,-0.615);
\draw (1.530,0.000)--(1.530,-1.080);
\filldraw[fill=black] (1.530,0.000) circle[radius=1.5pt];
\filldraw[fill=black] (1.530,-0.720) circle[radius=1.5pt];
\draw[fill=white] (1.530,-1.080) circle[radius=3pt];
\draw (1.425,-1.080)--(1.635,-1.080) (1.530,-1.185)--(1.530,-0.975);
\draw (1.930,-0.720)--(1.930,-1.080);
\filldraw[fill=black] (1.930,-1.080) circle[radius=1.5pt];
\draw[fill=white] (1.930,-0.720) circle[radius=3pt];
\draw (1.825,-0.720)--(2.035,-0.720) (1.930,-0.825)--(1.930,-0.615);
\node[anchor=north,font=\scriptsize,inner sep=0pt] at (0.330,-1.250) {$c$};
\node[anchor=north,font=\scriptsize,inner sep=0pt] at (0.730,-1.250) {$Q$};
\node[anchor=north,font=\scriptsize,inner sep=0pt] at (1.130,-1.250) {$P$};
\node[anchor=north,font=\scriptsize,inner sep=0pt] at (1.530,-1.250) {$Q$};
\node[anchor=north,font=\scriptsize,inner sep=0pt] at (1.930,-1.250) {$c$};
\end{tikzpicture}\unskip
\par\vspace{1.2em}
\begin{tabular}{@{}l@{\quad}l@{}}
\textup{(c)} & \begin{tikzpicture}[x=1cm,y=1cm,baseline={([yshift=-0.25em]mid)},line width=.45pt]
\coordinate (mid) at (0,-0.540);
\draw (0,0.000)--(5.340,0.000);
\node[anchor=east,font=\scriptsize,inner sep=0pt] at (-.08,0.000) {$3$};
\draw (0,-0.360)--(5.340,-0.360);
\node[anchor=east,font=\scriptsize,inner sep=0pt] at (-.08,-0.360) {$2$};
\draw (0,-0.720)--(5.340,-0.720);
\node[anchor=east,font=\scriptsize,inner sep=0pt] at (-.08,-0.720) {$1$};
\draw (0,-1.080)--(5.340,-1.080);
\node[anchor=east,font=\scriptsize,inner sep=0pt] at (-.08,-1.080) {$0$};
\draw (0.330,0.000)--(0.330,-1.080);
\filldraw[fill=black] (0.330,0.000) circle[radius=1.5pt];
\filldraw[fill=black] (0.330,-1.080) circle[radius=1.5pt];
\draw[fill=white] (0.330,-0.720) circle[radius=3pt];
\draw (0.225,-0.720)--(0.435,-0.720) (0.330,-0.825)--(0.330,-0.615);
\draw (0.730,-0.360)--(0.730,-1.080);
\filldraw[fill=black] (0.730,-0.360) circle[radius=1.5pt];
\filldraw[fill=black] (0.730,-0.720) circle[radius=1.5pt];
\draw[fill=white] (0.730,-1.080) circle[radius=3pt];
\draw (0.625,-1.080)--(0.835,-1.080) (0.730,-1.185)--(0.730,-0.975);
\draw (1.130,0.000)--(1.130,-1.080);
\filldraw[fill=black] (1.130,0.000) circle[radius=1.5pt];
\filldraw[fill=black] (1.130,-1.080) circle[radius=1.5pt];
\draw[fill=white] (1.130,-0.720) circle[radius=3pt];
\draw (1.025,-0.720)--(1.235,-0.720) (1.130,-0.825)--(1.130,-0.615);
\draw (1.530,-0.360)--(1.530,-1.080);
\filldraw[fill=black] (1.530,-0.360) circle[radius=1.5pt];
\filldraw[fill=black] (1.530,-0.720) circle[radius=1.5pt];
\draw[fill=white] (1.530,-1.080) circle[radius=3pt];
\draw (1.425,-1.080)--(1.635,-1.080) (1.530,-1.185)--(1.530,-0.975);
\draw (2.070,0.000)--(2.070,-1.080);
\filldraw[fill=black] (2.070,0.000) circle[radius=1.5pt];
\filldraw[fill=black] (2.070,-1.080) circle[radius=1.5pt];
\draw[fill=white] (2.070,-0.720) circle[radius=3pt];
\draw (1.965,-0.720)--(2.175,-0.720) (2.070,-0.825)--(2.070,-0.615);
\draw (2.470,-0.360)--(2.470,-1.080);
\filldraw[fill=black] (2.470,-0.360) circle[radius=1.5pt];
\filldraw[fill=black] (2.470,-0.720) circle[radius=1.5pt];
\draw[fill=white] (2.470,-1.080) circle[radius=3pt];
\draw (2.365,-1.080)--(2.575,-1.080) (2.470,-1.185)--(2.470,-0.975);
\draw (2.870,0.000)--(2.870,-1.080);
\filldraw[fill=black] (2.870,0.000) circle[radius=1.5pt];
\filldraw[fill=black] (2.870,-1.080) circle[radius=1.5pt];
\draw[fill=white] (2.870,-0.720) circle[radius=3pt];
\draw (2.765,-0.720)--(2.975,-0.720) (2.870,-0.825)--(2.870,-0.615);
\draw (3.270,-0.360)--(3.270,-1.080);
\filldraw[fill=black] (3.270,-0.360) circle[radius=1.5pt];
\filldraw[fill=black] (3.270,-0.720) circle[radius=1.5pt];
\draw[fill=white] (3.270,-1.080) circle[radius=3pt];
\draw (3.165,-1.080)--(3.375,-1.080) (3.270,-1.185)--(3.270,-0.975);
\draw (3.810,0.000)--(3.810,-1.080);
\filldraw[fill=black] (3.810,0.000) circle[radius=1.5pt];
\filldraw[fill=black] (3.810,-1.080) circle[radius=1.5pt];
\draw[fill=white] (3.810,-0.720) circle[radius=3pt];
\draw (3.705,-0.720)--(3.915,-0.720) (3.810,-0.825)--(3.810,-0.615);
\draw (4.210,-0.360)--(4.210,-1.080);
\filldraw[fill=black] (4.210,-0.360) circle[radius=1.5pt];
\filldraw[fill=black] (4.210,-0.720) circle[radius=1.5pt];
\draw[fill=white] (4.210,-1.080) circle[radius=3pt];
\draw (4.105,-1.080)--(4.315,-1.080) (4.210,-1.185)--(4.210,-0.975);
\draw (4.610,0.000)--(4.610,-1.080);
\filldraw[fill=black] (4.610,0.000) circle[radius=1.5pt];
\filldraw[fill=black] (4.610,-1.080) circle[radius=1.5pt];
\draw[fill=white] (4.610,-0.720) circle[radius=3pt];
\draw (4.505,-0.720)--(4.715,-0.720) (4.610,-0.825)--(4.610,-0.615);
\draw (5.010,-0.360)--(5.010,-1.080);
\filldraw[fill=black] (5.010,-0.360) circle[radius=1.5pt];
\filldraw[fill=black] (5.010,-0.720) circle[radius=1.5pt];
\draw[fill=white] (5.010,-1.080) circle[radius=3pt];
\draw (4.905,-1.080)--(5.115,-1.080) (5.010,-1.185)--(5.010,-0.975);
\draw[line width=.3pt] (0.180,-1.290)--(0.180,-1.350)--(1.680,-1.350)--(1.680,-1.290);
\node[anchor=north,font=\scriptsize,inner sep=2pt] at (0.930,-1.350) {$\Omega_9$};
\draw[line width=.3pt] (1.920,-1.290)--(1.920,-1.350)--(3.420,-1.350)--(3.420,-1.290);
\node[anchor=north,font=\scriptsize,inner sep=2pt] at (2.670,-1.350) {$\Omega_9$};
\draw[line width=.3pt] (3.660,-1.290)--(3.660,-1.350)--(5.160,-1.350)--(5.160,-1.290);
\node[anchor=north,font=\scriptsize,inner sep=2pt] at (4.410,-1.350) {$\Omega_9$};
\end{tikzpicture}\xmove{1}\begin{tikzpicture}[x=1cm,y=1cm,baseline={([yshift=-0.25em]mid)},line width=.45pt]
\coordinate (mid) at (0,-0.540);
\draw (0,0.000)--(5.480,0.000);
\draw (0,-0.360)--(5.480,-0.360);
\draw (0,-0.720)--(5.480,-0.720);
\draw (0,-1.080)--(5.480,-1.080);
\draw (0.330,-0.360)--(0.330,-1.080);
\filldraw[fill=black] (0.330,-0.360) circle[radius=1.5pt];
\filldraw[fill=black] (0.330,-1.080) circle[radius=1.5pt];
\draw[fill=white] (0.330,-0.720) circle[radius=3pt];
\draw (0.225,-0.720)--(0.435,-0.720) (0.330,-0.825)--(0.330,-0.615);
\draw (0.730,0.000)--(0.730,-1.080);
\filldraw[fill=black] (0.730,0.000) circle[radius=1.5pt];
\filldraw[fill=black] (0.730,-0.720) circle[radius=1.5pt];
\draw[fill=white] (0.730,-1.080) circle[radius=3pt];
\draw (0.625,-1.080)--(0.835,-1.080) (0.730,-1.185)--(0.730,-0.975);
\draw (1.130,-0.360)--(1.130,-1.080);
\filldraw[fill=black] (1.130,-0.360) circle[radius=1.5pt];
\filldraw[fill=black] (1.130,-1.080) circle[radius=1.5pt];
\draw[fill=white] (1.130,-0.720) circle[radius=3pt];
\draw (1.025,-0.720)--(1.235,-0.720) (1.130,-0.825)--(1.130,-0.615);
\draw (1.530,0.000)--(1.530,-1.080);
\filldraw[fill=black] (1.530,0.000) circle[radius=1.5pt];
\filldraw[fill=black] (1.530,-0.720) circle[radius=1.5pt];
\draw[fill=white] (1.530,-1.080) circle[radius=3pt];
\draw (1.425,-1.080)--(1.635,-1.080) (1.530,-1.185)--(1.530,-0.975);
\draw (1.930,-0.360)--(1.930,-1.080);
\filldraw[fill=black] (1.930,-0.360) circle[radius=1.5pt];
\filldraw[fill=black] (1.930,-1.080) circle[radius=1.5pt];
\draw[fill=white] (1.930,-0.720) circle[radius=3pt];
\draw (1.825,-0.720)--(2.035,-0.720) (1.930,-0.825)--(1.930,-0.615);
\draw (2.470,0.000)--(2.470,-1.080);
\filldraw[fill=black] (2.470,0.000) circle[radius=1.5pt];
\filldraw[fill=black] (2.470,-0.720) circle[radius=1.5pt];
\draw[fill=white] (2.470,-1.080) circle[radius=3pt];
\draw (2.365,-1.080)--(2.575,-1.080) (2.470,-1.185)--(2.470,-0.975);
\draw (3.010,-0.360)--(3.010,-1.080);
\filldraw[fill=black] (3.010,-0.360) circle[radius=1.5pt];
\filldraw[fill=black] (3.010,-1.080) circle[radius=1.5pt];
\draw[fill=white] (3.010,-0.720) circle[radius=3pt];
\draw (2.905,-0.720)--(3.115,-0.720) (3.010,-0.825)--(3.010,-0.615);
\draw (3.410,0.000)--(3.410,-1.080);
\filldraw[fill=black] (3.410,0.000) circle[radius=1.5pt];
\filldraw[fill=black] (3.410,-0.720) circle[radius=1.5pt];
\draw[fill=white] (3.410,-1.080) circle[radius=3pt];
\draw (3.305,-1.080)--(3.515,-1.080) (3.410,-1.185)--(3.410,-0.975);
\draw (3.810,-0.360)--(3.810,-1.080);
\filldraw[fill=black] (3.810,-0.360) circle[radius=1.5pt];
\filldraw[fill=black] (3.810,-1.080) circle[radius=1.5pt];
\draw[fill=white] (3.810,-0.720) circle[radius=3pt];
\draw (3.705,-0.720)--(3.915,-0.720) (3.810,-0.825)--(3.810,-0.615);
\draw (4.210,0.000)--(4.210,-1.080);
\filldraw[fill=black] (4.210,0.000) circle[radius=1.5pt];
\filldraw[fill=black] (4.210,-0.720) circle[radius=1.5pt];
\draw[fill=white] (4.210,-1.080) circle[radius=3pt];
\draw (4.105,-1.080)--(4.315,-1.080) (4.210,-1.185)--(4.210,-0.975);
\draw (4.610,-0.360)--(4.610,-1.080);
\filldraw[fill=black] (4.610,-0.360) circle[radius=1.5pt];
\filldraw[fill=black] (4.610,-1.080) circle[radius=1.5pt];
\draw[fill=white] (4.610,-0.720) circle[radius=3pt];
\draw (4.505,-0.720)--(4.715,-0.720) (4.610,-0.825)--(4.610,-0.615);
\draw (5.150,0.000)--(5.150,-1.080);
\filldraw[fill=black] (5.150,0.000) circle[radius=1.5pt];
\filldraw[fill=black] (5.150,-0.720) circle[radius=1.5pt];
\draw[fill=white] (5.150,-1.080) circle[radius=3pt];
\draw (5.045,-1.080)--(5.255,-1.080) (5.150,-1.185)--(5.150,-0.975);
\node[anchor=north,font=\scriptsize,inner sep=0pt] at (0.330,-1.250) {$P$};
\node[anchor=north,font=\scriptsize,inner sep=0pt] at (0.730,-1.250) {$Q$};
\node[anchor=north,font=\scriptsize,inner sep=0pt] at (1.130,-1.250) {$P$};
\node[anchor=north,font=\scriptsize,inner sep=0pt] at (1.530,-1.250) {$Q$};
\node[anchor=north,font=\scriptsize,inner sep=0pt] at (1.930,-1.250) {$P$};
\node[anchor=north,font=\scriptsize,inner sep=0pt] at (2.470,-1.250) {$Q$};
\node[anchor=north,font=\scriptsize,inner sep=0pt] at (3.010,-1.250) {$P$};
\node[anchor=north,font=\scriptsize,inner sep=0pt] at (3.410,-1.250) {$Q$};
\node[anchor=north,font=\scriptsize,inner sep=0pt] at (3.810,-1.250) {$P$};
\node[anchor=north,font=\scriptsize,inner sep=0pt] at (4.210,-1.250) {$Q$};
\node[anchor=north,font=\scriptsize,inner sep=0pt] at (4.610,-1.250) {$P$};
\node[anchor=north,font=\scriptsize,inner sep=0pt] at (5.150,-1.250) {$Q$};
\end{tikzpicture}\\\noalign{\vskip 1em}
 & \xmove{2}\begin{tikzpicture}[x=1cm,y=1cm,baseline={([yshift=-0.25em]mid)},line width=.45pt]
\coordinate (mid) at (0,-0.540);
\draw (0,0.000)--(5.340,0.000);
\draw (0,-0.360)--(5.340,-0.360);
\draw (0,-0.720)--(5.340,-0.720);
\draw (0,-1.080)--(5.340,-1.080);
\draw (0.330,-0.720)--(0.330,-1.080);
\filldraw[fill=black] (0.330,-1.080) circle[radius=1.5pt];
\draw[fill=white] (0.330,-0.720) circle[radius=3pt];
\draw (0.225,-0.720)--(0.435,-0.720) (0.330,-0.825)--(0.330,-0.615);
\draw (0.730,0.000)--(0.730,-1.080);
\filldraw[fill=black] (0.730,0.000) circle[radius=1.5pt];
\filldraw[fill=black] (0.730,-0.720) circle[radius=1.5pt];
\draw[fill=white] (0.730,-1.080) circle[radius=3pt];
\draw (0.625,-1.080)--(0.835,-1.080) (0.730,-1.185)--(0.730,-0.975);
\draw (1.130,-0.360)--(1.130,-1.080);
\filldraw[fill=black] (1.130,-0.360) circle[radius=1.5pt];
\filldraw[fill=black] (1.130,-1.080) circle[radius=1.5pt];
\draw[fill=white] (1.130,-0.720) circle[radius=3pt];
\draw (1.025,-0.720)--(1.235,-0.720) (1.130,-0.825)--(1.130,-0.615);
\draw (1.670,0.000)--(1.670,-1.080);
\filldraw[fill=black] (1.670,0.000) circle[radius=1.5pt];
\filldraw[fill=black] (1.670,-0.720) circle[radius=1.5pt];
\draw[fill=white] (1.670,-1.080) circle[radius=3pt];
\draw (1.565,-1.080)--(1.775,-1.080) (1.670,-1.185)--(1.670,-0.975);
\draw (2.070,-0.720)--(2.070,-1.080);
\filldraw[fill=black] (2.070,-1.080) circle[radius=1.5pt];
\draw[fill=white] (2.070,-0.720) circle[radius=3pt];
\draw (1.965,-0.720)--(2.175,-0.720) (2.070,-0.825)--(2.070,-0.615);
\draw (2.470,0.000)--(2.470,-1.080);
\filldraw[fill=black] (2.470,0.000) circle[radius=1.5pt];
\filldraw[fill=black] (2.470,-0.720) circle[radius=1.5pt];
\draw[fill=white] (2.470,-1.080) circle[radius=3pt];
\draw (2.365,-1.080)--(2.575,-1.080) (2.470,-1.185)--(2.470,-0.975);
\draw (2.870,-0.720)--(2.870,-1.080);
\filldraw[fill=black] (2.870,-1.080) circle[radius=1.5pt];
\draw[fill=white] (2.870,-0.720) circle[radius=3pt];
\draw (2.765,-0.720)--(2.975,-0.720) (2.870,-0.825)--(2.870,-0.615);
\draw (3.270,0.000)--(3.270,-1.080);
\filldraw[fill=black] (3.270,0.000) circle[radius=1.5pt];
\filldraw[fill=black] (3.270,-0.720) circle[radius=1.5pt];
\draw[fill=white] (3.270,-1.080) circle[radius=3pt];
\draw (3.165,-1.080)--(3.375,-1.080) (3.270,-1.185)--(3.270,-0.975);
\draw (3.810,-0.360)--(3.810,-1.080);
\filldraw[fill=black] (3.810,-0.360) circle[radius=1.5pt];
\filldraw[fill=black] (3.810,-1.080) circle[radius=1.5pt];
\draw[fill=white] (3.810,-0.720) circle[radius=3pt];
\draw (3.705,-0.720)--(3.915,-0.720) (3.810,-0.825)--(3.810,-0.615);
\draw (4.210,0.000)--(4.210,-1.080);
\filldraw[fill=black] (4.210,0.000) circle[radius=1.5pt];
\filldraw[fill=black] (4.210,-0.720) circle[radius=1.5pt];
\draw[fill=white] (4.210,-1.080) circle[radius=3pt];
\draw (4.105,-1.080)--(4.315,-1.080) (4.210,-1.185)--(4.210,-0.975);
\draw (4.610,-0.720)--(4.610,-1.080);
\filldraw[fill=black] (4.610,-1.080) circle[radius=1.5pt];
\draw[fill=white] (4.610,-0.720) circle[radius=3pt];
\draw (4.505,-0.720)--(4.715,-0.720) (4.610,-0.825)--(4.610,-0.615);
\draw (5.010,0.000)--(5.010,-1.080);
\filldraw[fill=black] (5.010,0.000) circle[radius=1.5pt];
\filldraw[fill=black] (5.010,-0.720) circle[radius=1.5pt];
\draw[fill=white] (5.010,-1.080) circle[radius=3pt];
\draw (4.905,-1.080)--(5.115,-1.080) (5.010,-1.185)--(5.010,-0.975);
\node[anchor=north,font=\scriptsize,inner sep=0pt] at (0.330,-1.250) {$c$};
\node[anchor=north,font=\scriptsize,inner sep=0pt] at (0.730,-1.250) {$Q$};
\node[anchor=north,font=\scriptsize,inner sep=0pt] at (1.130,-1.250) {$P$};
\node[anchor=north,font=\scriptsize,inner sep=0pt] at (1.670,-1.250) {$Q$};
\node[anchor=north,font=\scriptsize,inner sep=0pt] at (2.070,-1.250) {$c$};
\node[anchor=north,font=\scriptsize,inner sep=0pt] at (2.470,-1.250) {$Q$};
\node[anchor=north,font=\scriptsize,inner sep=0pt] at (2.870,-1.250) {$c$};
\node[anchor=north,font=\scriptsize,inner sep=0pt] at (3.270,-1.250) {$Q$};
\node[anchor=north,font=\scriptsize,inner sep=0pt] at (3.810,-1.250) {$P$};
\node[anchor=north,font=\scriptsize,inner sep=0pt] at (4.210,-1.250) {$Q$};
\node[anchor=north,font=\scriptsize,inner sep=0pt] at (4.610,-1.250) {$c$};
\node[anchor=north,font=\scriptsize,inner sep=0pt] at (5.010,-1.250) {$Q$};
\end{tikzpicture}\xmove{3}\begin{tikzpicture}[x=1cm,y=1cm,baseline={([yshift=-0.25em]mid)},line width=.45pt]
\coordinate (mid) at (0,-0.540);
\draw (0,0.000)--(3.740,0.000);
\draw (0,-0.360)--(3.740,-0.360);
\draw (0,-0.720)--(3.740,-0.720);
\draw (0,-1.080)--(3.740,-1.080);
\draw (0.330,-0.720)--(0.330,-1.080);
\filldraw[fill=black] (0.330,-1.080) circle[radius=1.5pt];
\draw[fill=white] (0.330,-0.720) circle[radius=3pt];
\draw (0.225,-0.720)--(0.435,-0.720) (0.330,-0.825)--(0.330,-0.615);
\draw (0.730,0.000)--(0.730,-1.080);
\filldraw[fill=black] (0.730,0.000) circle[radius=1.5pt];
\filldraw[fill=black] (0.730,-0.720) circle[radius=1.5pt];
\draw[fill=white] (0.730,-1.080) circle[radius=3pt];
\draw (0.625,-1.080)--(0.835,-1.080) (0.730,-1.185)--(0.730,-0.975);
\draw (1.270,-0.360)--(1.270,-1.080);
\filldraw[fill=black] (1.270,-0.360) circle[radius=1.5pt];
\filldraw[fill=black] (1.270,-1.080) circle[radius=1.5pt];
\draw[fill=white] (1.270,-0.720) circle[radius=3pt];
\draw (1.165,-0.720)--(1.375,-0.720) (1.270,-0.825)--(1.270,-0.615);
\draw (1.670,0.000)--(1.670,-1.080);
\filldraw[fill=black] (1.670,0.000) circle[radius=1.5pt];
\filldraw[fill=black] (1.670,-1.080) circle[radius=1.5pt];
\draw[fill=white] (1.670,-0.720) circle[radius=3pt];
\draw (1.565,-0.720)--(1.775,-0.720) (1.670,-0.825)--(1.670,-0.615);
\draw (2.210,-0.360)--(2.210,-1.080);
\filldraw[fill=black] (2.210,-0.360) circle[radius=1.5pt];
\filldraw[fill=black] (2.210,-1.080) circle[radius=1.5pt];
\draw[fill=white] (2.210,-0.720) circle[radius=3pt];
\draw (2.105,-0.720)--(2.315,-0.720) (2.210,-0.825)--(2.210,-0.615);
\draw (2.610,0.000)--(2.610,-1.080);
\filldraw[fill=black] (2.610,0.000) circle[radius=1.5pt];
\filldraw[fill=black] (2.610,-0.720) circle[radius=1.5pt];
\draw[fill=white] (2.610,-1.080) circle[radius=3pt];
\draw (2.505,-1.080)--(2.715,-1.080) (2.610,-1.185)--(2.610,-0.975);
\draw (3.010,-0.720)--(3.010,-1.080);
\filldraw[fill=black] (3.010,-1.080) circle[radius=1.5pt];
\draw[fill=white] (3.010,-0.720) circle[radius=3pt];
\draw (2.905,-0.720)--(3.115,-0.720) (3.010,-0.825)--(3.010,-0.615);
\draw (3.410,0.000)--(3.410,-1.080);
\filldraw[fill=black] (3.410,0.000) circle[radius=1.5pt];
\filldraw[fill=black] (3.410,-0.720) circle[radius=1.5pt];
\draw[fill=white] (3.410,-1.080) circle[radius=3pt];
\draw (3.305,-1.080)--(3.515,-1.080) (3.410,-1.185)--(3.410,-0.975);
\node[anchor=north,font=\scriptsize,inner sep=0pt] at (0.330,-1.250) {$c$};
\node[anchor=north,font=\scriptsize,inner sep=0pt] at (0.730,-1.250) {$Q$};
\node[anchor=north,font=\scriptsize,inner sep=0pt] at (1.270,-1.250) {$P$};
\node[anchor=north,font=\scriptsize,inner sep=0pt] at (1.670,-1.250) {$P'$};
\node[anchor=north,font=\scriptsize,inner sep=0pt] at (2.210,-1.250) {$P$};
\node[anchor=north,font=\scriptsize,inner sep=0pt] at (2.610,-1.250) {$Q$};
\node[anchor=north,font=\scriptsize,inner sep=0pt] at (3.010,-1.250) {$c$};
\node[anchor=north,font=\scriptsize,inner sep=0pt] at (3.410,-1.250) {$Q$};
\end{tikzpicture}\\\noalign{\vskip 1em}
 & \xmove{4}\begin{tikzpicture}[x=1cm,y=1cm,baseline={([yshift=-0.25em]mid)},line width=.45pt]
\coordinate (mid) at (0,-0.540);
\draw (0,0.000)--(3.740,0.000);
\draw (0,-0.360)--(3.740,-0.360);
\draw (0,-0.720)--(3.740,-0.720);
\draw (0,-1.080)--(3.740,-1.080);
\draw (0.330,-0.720)--(0.330,-1.080);
\filldraw[fill=black] (0.330,-1.080) circle[radius=1.5pt];
\draw[fill=white] (0.330,-0.720) circle[radius=3pt];
\draw (0.225,-0.720)--(0.435,-0.720) (0.330,-0.825)--(0.330,-0.615);
\draw (0.730,0.000)--(0.730,-1.080);
\filldraw[fill=black] (0.730,0.000) circle[radius=1.5pt];
\filldraw[fill=black] (0.730,-0.720) circle[radius=1.5pt];
\draw[fill=white] (0.730,-1.080) circle[radius=3pt];
\draw (0.625,-1.080)--(0.835,-1.080) (0.730,-1.185)--(0.730,-0.975);
\draw (1.130,0.000)--(1.130,-1.080);
\filldraw[fill=black] (1.130,0.000) circle[radius=1.5pt];
\filldraw[fill=black] (1.130,-1.080) circle[radius=1.5pt];
\draw[fill=white] (1.130,-0.720) circle[radius=3pt];
\draw (1.025,-0.720)--(1.235,-0.720) (1.130,-0.825)--(1.130,-0.615);
\draw (1.670,-0.360)--(1.670,-1.080);
\filldraw[fill=black] (1.670,-0.360) circle[radius=1.5pt];
\filldraw[fill=black] (1.670,-1.080) circle[radius=1.5pt];
\draw[fill=white] (1.670,-0.720) circle[radius=3pt];
\draw (1.565,-0.720)--(1.775,-0.720) (1.670,-0.825)--(1.670,-0.615);
\draw (2.070,-0.360)--(2.070,-1.080);
\filldraw[fill=black] (2.070,-0.360) circle[radius=1.5pt];
\filldraw[fill=black] (2.070,-1.080) circle[radius=1.5pt];
\draw[fill=white] (2.070,-0.720) circle[radius=3pt];
\draw (1.965,-0.720)--(2.175,-0.720) (2.070,-0.825)--(2.070,-0.615);
\draw (2.610,0.000)--(2.610,-1.080);
\filldraw[fill=black] (2.610,0.000) circle[radius=1.5pt];
\filldraw[fill=black] (2.610,-0.720) circle[radius=1.5pt];
\draw[fill=white] (2.610,-1.080) circle[radius=3pt];
\draw (2.505,-1.080)--(2.715,-1.080) (2.610,-1.185)--(2.610,-0.975);
\draw (3.010,-0.720)--(3.010,-1.080);
\filldraw[fill=black] (3.010,-1.080) circle[radius=1.5pt];
\draw[fill=white] (3.010,-0.720) circle[radius=3pt];
\draw (2.905,-0.720)--(3.115,-0.720) (3.010,-0.825)--(3.010,-0.615);
\draw (3.410,0.000)--(3.410,-1.080);
\filldraw[fill=black] (3.410,0.000) circle[radius=1.5pt];
\filldraw[fill=black] (3.410,-0.720) circle[radius=1.5pt];
\draw[fill=white] (3.410,-1.080) circle[radius=3pt];
\draw (3.305,-1.080)--(3.515,-1.080) (3.410,-1.185)--(3.410,-0.975);
\node[anchor=north,font=\scriptsize,inner sep=0pt] at (0.330,-1.250) {$c$};
\node[anchor=north,font=\scriptsize,inner sep=0pt] at (0.730,-1.250) {$Q$};
\node[anchor=north,font=\scriptsize,inner sep=0pt] at (1.130,-1.250) {$P'$};
\node[anchor=north,font=\scriptsize,inner sep=0pt] at (1.670,-1.250) {$P$};
\node[anchor=north,font=\scriptsize,inner sep=0pt] at (2.070,-1.250) {$P$};
\node[anchor=north,font=\scriptsize,inner sep=0pt] at (2.610,-1.250) {$Q$};
\node[anchor=north,font=\scriptsize,inner sep=0pt] at (3.010,-1.250) {$c$};
\node[anchor=north,font=\scriptsize,inner sep=0pt] at (3.410,-1.250) {$Q$};
\end{tikzpicture}\xmove{5}\begin{tikzpicture}[x=1cm,y=1cm,baseline={([yshift=-0.25em]mid)},line width=.45pt]
\coordinate (mid) at (0,-0.540);
\draw (0,0.000)--(2.660,0.000);
\draw (0,-0.360)--(2.660,-0.360);
\draw (0,-0.720)--(2.660,-0.720);
\draw (0,-1.080)--(2.660,-1.080);
\draw (0.330,-0.720)--(0.330,-1.080);
\filldraw[fill=black] (0.330,-1.080) circle[radius=1.5pt];
\draw[fill=white] (0.330,-0.720) circle[radius=3pt];
\draw (0.225,-0.720)--(0.435,-0.720) (0.330,-0.825)--(0.330,-0.615);
\draw (0.730,0.000)--(0.730,-1.080);
\filldraw[fill=black] (0.730,0.000) circle[radius=1.5pt];
\filldraw[fill=black] (0.730,-0.720) circle[radius=1.5pt];
\draw[fill=white] (0.730,-1.080) circle[radius=3pt];
\draw (0.625,-1.080)--(0.835,-1.080) (0.730,-1.185)--(0.730,-0.975);
\draw (1.130,0.000)--(1.130,-1.080);
\filldraw[fill=black] (1.130,0.000) circle[radius=1.5pt];
\filldraw[fill=black] (1.130,-1.080) circle[radius=1.5pt];
\draw[fill=white] (1.130,-0.720) circle[radius=3pt];
\draw (1.025,-0.720)--(1.235,-0.720) (1.130,-0.825)--(1.130,-0.615);
\draw (1.530,0.000)--(1.530,-1.080);
\filldraw[fill=black] (1.530,0.000) circle[radius=1.5pt];
\filldraw[fill=black] (1.530,-0.720) circle[radius=1.5pt];
\draw[fill=white] (1.530,-1.080) circle[radius=3pt];
\draw (1.425,-1.080)--(1.635,-1.080) (1.530,-1.185)--(1.530,-0.975);
\draw (1.930,-0.720)--(1.930,-1.080);
\filldraw[fill=black] (1.930,-1.080) circle[radius=1.5pt];
\draw[fill=white] (1.930,-0.720) circle[radius=3pt];
\draw (1.825,-0.720)--(2.035,-0.720) (1.930,-0.825)--(1.930,-0.615);
\draw (2.330,0.000)--(2.330,-1.080);
\filldraw[fill=black] (2.330,0.000) circle[radius=1.5pt];
\filldraw[fill=black] (2.330,-0.720) circle[radius=1.5pt];
\draw[fill=white] (2.330,-1.080) circle[radius=3pt];
\draw (2.225,-1.080)--(2.435,-1.080) (2.330,-1.185)--(2.330,-0.975);
\node[anchor=north,font=\scriptsize,inner sep=0pt] at (0.330,-1.250) {$c$};
\node[anchor=north,font=\scriptsize,inner sep=0pt] at (0.730,-1.250) {$Q$};
\node[anchor=north,font=\scriptsize,inner sep=0pt] at (1.130,-1.250) {$P'$};
\node[anchor=north,font=\scriptsize,inner sep=0pt] at (1.530,-1.250) {$Q$};
\node[anchor=north,font=\scriptsize,inner sep=0pt] at (1.930,-1.250) {$c$};
\node[anchor=north,font=\scriptsize,inner sep=0pt] at (2.330,-1.250) {$Q$};
\end{tikzpicture}\xmove{6}\begin{tikzpicture}[x=1cm,y=1cm,baseline={([yshift=-0.25em]mid)},line width=.45pt]
\coordinate (mid) at (0,-0.540);
\draw (0,0.000)--(0.660,0.000);
\draw (0,-0.360)--(0.660,-0.360);
\draw (0,-0.720)--(0.660,-0.720);
\draw (0,-1.080)--(0.660,-1.080);
\end{tikzpicture}
\end{tabular}
\caption{A relation of Lafont's presentation and the derivation of its
translation.
(a)~The relation $\omega_9\,\omega_9\,\omega_9=\varepsilon$, drawn with
one strand per position as in \Cref{fig:xcxccx-lafont}.
(b)~A lemma on four wires that the search finds,
$P\,Q\,P\,Q\,P=c\,Q\,P\,Q\,c$.
(c)~The translated relation
$\Omega_9\,\Omega_9\,\Omega_9=\varepsilon$, derived in six steps.
The letter under a gate is its name: $P$, $Q$, and $P'$ are Toffoli
gates, and $c$ is a CNOT. All equalities hold modulo~$\mathcal{R}$.}
\label{fig:xcxccx-derivation}
\Description{Three parts. Part a: three strands labelled 9, 10, and 11 pass through three grey boxes, each labelled omega 9; each box moves the two lower strands up one place and brings the top strand down, and after the three boxes every strand is back at its own height; this equals three straight strands. Part b: a circuit on four wires of five Toffoli gates P, Q, P, Q, P equals the circuit c, Q, P, Q, c, where P has its controls on wires 2 and 0 and its target on wire 1, Q has its controls on wires 3 and 1 and its target on wire 0, and c is a CNOT with its control on wire 0 and its target on wire 1. Part c: a chain of seven circuits on four wires joined by equals signs numbered 1 to 6. The first is twelve Toffoli gates in three groups of four, each group labelled Omega 9 and consisting of a gate with controls on wires 3 and 0 and target on wire 1 and a gate with controls on wires 2 and 1 and target on wire 0, both twice. The second is P, Q six times. The third is c, Q, P, Q, c, Q twice. The fourth is c, Q, P, P prime, P, Q, c, Q, where P prime is a Toffoli gate with controls on wires 3 and 0 and target on wire 1. The fifth is c, Q, P prime, P, P, Q, c, Q. The sixth is c, Q, P prime, Q, c, Q. The seventh is the empty circuit.}
\end{figure}
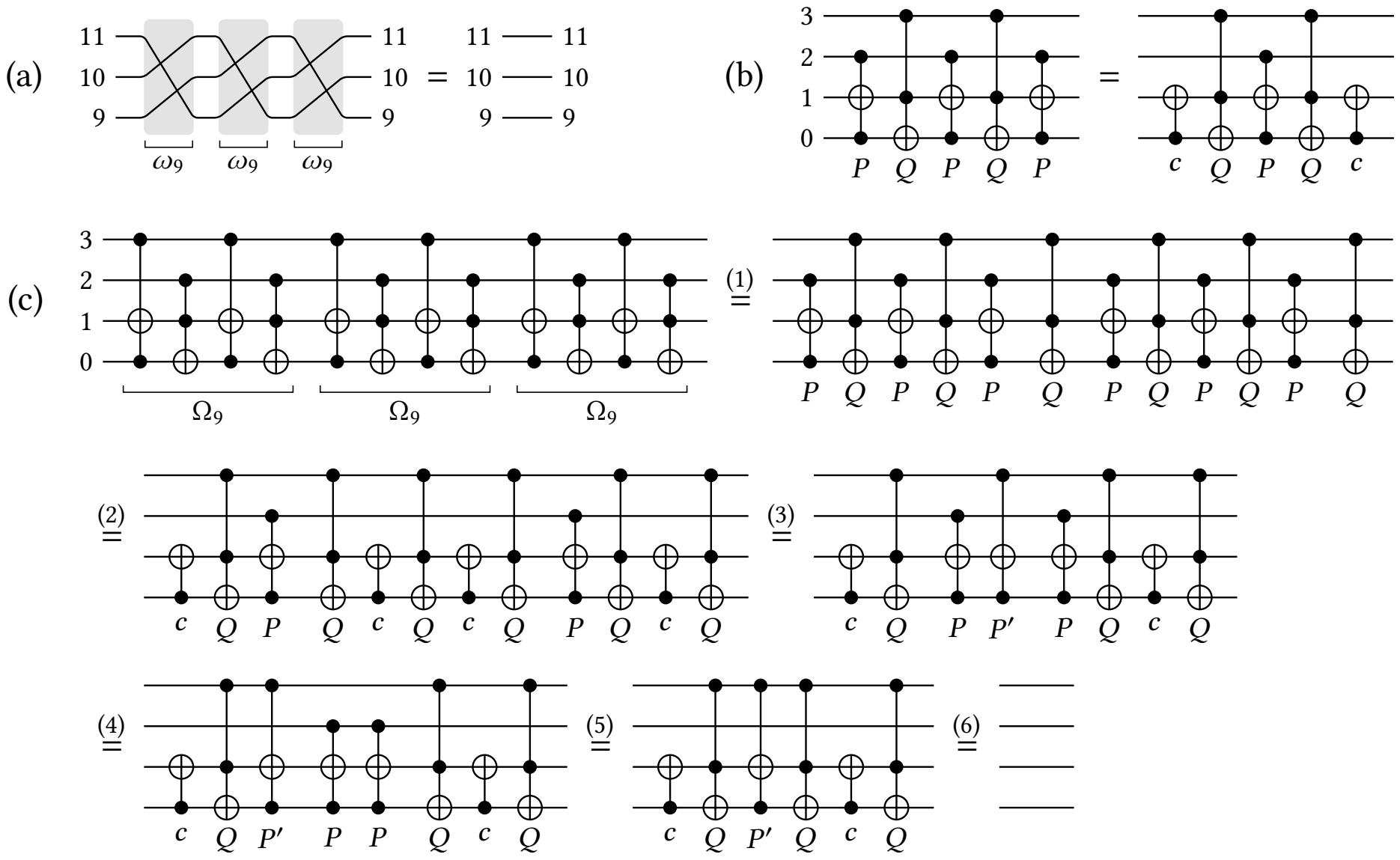

\paragraph{An Example Derivation}
\Cref{fig:xcxccx-derivation} follows one of the 105 relations between
the cycles from Lafont's presentation to the seven rules.
The simplest relation of Lafont's presentation says that every cycle
has order three: $\omega_i\,\omega_i\,\omega_i=\varepsilon$.
Part~(a) of the figure draws it for $i=9$.
The translation replaces the cycle $\omega_9$ by the circuit
$\Omega_9$, so the translated relation contains the equation
$\Omega_9\,\Omega_9\,\Omega_9=\varepsilon$ between four-wire circuits.
With $\Omega_9$ in the commutator form of \Cref{fig:xcxccx-canon}(a),
its left-hand side is the circuit of twelve Toffoli gates at the start
of part~(c). Part~(c) reduces this circuit to the empty circuit in six
steps.

Step~(1) rewrites each $\Omega_9$ as another commutator, $P\,Q\,P\,Q$.
The Toffoli gates $P$ and~$Q$ are those of \Cref{fig:xcxccx-canon}(a)
with wires 2 and~3 exchanged.
Step~(2) uses the lemma of part~(b) twice: it replaces
$P\,Q\,P\,Q\,P$ by $c\,Q\,P\,Q\,c$, where $c$ is a CNOT.
Step~(3) replaces the five gates $Q\,c\,Q\,c\,Q$ by one Toffoli
gate~$P'$.
Step~(4) exchanges $P$ and~$P'$, two Toffoli gates with the same target
and one common control.
Step~(5) deletes $P\,P$, and step~(6) deletes the six gates that remain.

Steps (3), (5), and~(6) replace a circuit on three of the four wires by
a circuit with the same permutation, which completeness on three wires
justifies.
Steps (1), (2), and~(4) use lemmas on four wires.
The search derives such lemmas one after another, starting from
rule~\xrule{7}: each derivation consists of three-wire steps and uses
of the lemmas found before it. It takes 17 moves for the lemma of
step~(1), 27 for that of part~(b), and 54 for that of step~(4).

With the lemma of part~(b) written out both times, steps (2) to~(6)
are 77 moves of the search, which the scripts expand into 311 steps of
the proof engine.
In all, the generated proof of this one equation uses 76 of the 788
equations and 1{,}149 of the 15{,}607 steps.
The same relation for the other thirteen cycles follows from it by
conjugation with NOT gates and swaps.

\section{Discussion and Future Work}\label{sec:conclusion}

We formalize the results of sixteen papers in EquaCert using one circuit syntax, one definition of group presentations, and shared libraries for rings and their matrix groups. Unifying these definitions has two benefits. First, presentations of the same group from different papers can be compared and proved equivalent. Second, a new completeness proof can reuse much of the existing work. When completeness follows from an exact synthesis algorithm, the induction that turns the algorithm into a proof carries over with little change, so the main new work is the case analysis over matrices and generators. That case analysis is the most error-prone part of the proof, so it is where machine checking matters most. Reusing these libraries, we also prove a new result, a complete equational theory for four-bit reversible circuits over $\{\X,\CX,\CCX\}$.

We are now using EquaCert to extend two completeness results to any number of wires. The first is our four-bit theory. For $k\ge4$, circuits over $\{\X,\CX,\CCX\}$ realize exactly the even permutations~\cite{shende2003synthesis}, and related complete rule sets use $3$-cycles instead of gates~\cite{lafont2003boolean} or allow multi-controlled Toffoli gates~\cite{feng2026complete,feng2026ancillas}. The second is the three-qubit Toffoli--Hadamard theory~\cite{amy2024toffoli}, which we extend using the presentation of $O_n(\Z[1/2])$~\cite{li2021on} and Cl\'ement's method for real Clifford+\CH{} circuits~\cite{clement2026realcliffordch}. More broadly, completeness is still open for many other discrete gate sets, especially in higher dimensions, and we plan to study Clifford circuits in all dimensions with EquaCert. Beyond completeness, the exact synthesis libraries can be reused for \T-count optimization of multi-qubit Clifford+\T{} circuits.

At the moment, not every completeness result fits into EquaCert, as its scope is limited in two ways. First, it supports only discrete gate sets, so it does not cover completeness results for circuits with continuous parameters, such as rotations by arbitrary angles~\cite{clement2023complete,clement2024extensions,clement2024minimal}. Second, control is not a circuit constructor in EquaCert, so it does not cover results that treat control as a primitive operation on circuits~\cite{delorme2026control,schober2026control,blake2026qudit}. We plan to extend EquaCert past both limitations.

\begin{acks}
The authors would like to thank Colin Blake and Neil J.~Ross for insightful discussions. The circuit diagrams in this paper were typeset using TikZiT~\cite{tikzit}.
XB and YF acknowledge support from the Quantum Science and Technology--National Science and Technology Major Project under Grant No.~2024ZD0300500, the National Natural Science Foundation of China under Grant No.~92465202, and the Beijing Science and Technology Planning Project under Grant No.~Z25110100810000.
JvdW acknowledges support from an NWO Veni grant.
\end{acks}

\section*{Project Timeline and AI Disclosure}
We began developing EquaCert in July 2026. This framework builds on our earlier formalization of the completeness theorem for multi-qudit Clifford circuits~\cite{bian2026qupit} and on the Agda library developed by~\citet{bian2027popl}. Most of the proof checking took place in September and October. We wrote most of the manuscript between October and December, with editorial assistance from AI.

For the formalizations, we used the coding agents Claude Code and Codex, with Opus~5.5, Fable~5.1, and Astra~6 as the underlying models. The agents formalized the results of the sixteen papers in Agda and Lean. In three cases, they built on existing Agda proofs. When a circuit identity lacked a derivation that could be translated directly into Agda or Lean, the agents wrote programs to search for a sequence of rewrites transforming one side of the identity into the other. The programs then recorded these steps as a formal proof.

We checked the definitions and theorem statements against the source papers. Agda and Lean checked the proofs.

To explore how EquaCert could support future AI-assisted research,
we put the framework to a more demanding test. We investigated whether
an LLM could use EquaCert's library of verified results to discover new
rule sets for different circuit fragments and prove them complete.
We present one such example in \Cref{sec:xcxccx}.
Under our supervision, the model found the seven equations in \Cref{fig:xcxccx-rules} and a proof that
they are complete for four-bit reversible circuits over $\{\X,\CX,\CCX\}$.
We worked through the proof ourselves after EquaCert had checked it.

We take full responsibility for the correctness of all results in this paper.

\section*{Data-Availability Statement}
The Agda framework and the sixteen formalizations, the proof of \Cref{sec:xcxccx}, the Lean version of EquaCert, the scripts that search for and generate derivations, and the measurement scripts and records behind \Cref{tab:corpus} %
are archived on Zenodo (version~1.0.0)~\cite{equacert2026artifact}, at \url{https://doi.org/10.5281/zenodo.24562505}. The files \texttt{MainTheorems.agda} and \texttt{QCert/Table1.lean} restate the theorems of \Cref{tab:corpus}. The proofs are checked with Agda~2.8.0 and version~2.4 of its standard library, and with Lean~4.30.0 and a pinned revision of Mathlib.
The archive includes verification instructions and logs of successful checks for the designated proof targets. Checking the supplied derivations does not require rerunning proof search. The archive verification did not rerun the reported timing experiments.
The original EquaCert code is released under the MIT license; bundled third-party material retains its existing licenses.

\bibliographystyle{ACM-Reference-Format}
\bibliography{refs}

\appendix

\section{Rings, Matrices, and Quantum Gates}\label{app:rings-gates}

In this appendix, we define all the different rings, groups, and quantum gates used for the qubit results in this paper. We mostly follow~\citet{amy2020numbertheoretic}, whose families are shown in \Cref{fig:qubit-fragments}. We take all indices to start at~$0$, as in \Cref{sec:background} and~\cite{bian2021un}. But note that~\cite{amy2020numbertheoretic,giles2013exact,li2021on,fang2026hadamard} start them at~$1$. We write $\mathbb N=\{0,1,2,\dots\}$, $i$ for the imaginary unit, and $\omega=e^{i\pi/4}=(1+i)/\sqrt2$.

\paragraph{Rings} For a subring $R$ of $\mathbb C$ and $\alpha_1,\dots,\alpha_s\in\mathbb C$, $R[\alpha_1,\dots,\alpha_s]$ is the smallest subring of $\mathbb C$ that contains $R$ and $\alpha_1,\dots,\alpha_s$. The ring of \emph{dyadic fractions} is $\D=\Z[1/2]=\{u/2^q : u\in\Z,\ q\in\mathbb N\}$. 
Note that we in particular have
\begin{align*}
    \D[\sqrt{2}]  \ &=\ \{x_0+x_1\sqrt{2} : x_0,x_1\in\D\} \\
    \D[i]         \ &=\ \{x_0+x_1i : x_0,x_1\in\D\} \\
    \D[i\sqrt{2}] \ &=\ \{x_0+x_1i\sqrt{2} : x_0,x_1\in\D\} \\
    \D[\omega]    \ &= \ \{x_0+x_1\omega+x_2\omega^2+x_3\omega^3 : x_0,\dots,x_3\in\D\} \\
    \Z[i]         \ &= \ \{x_0+x_1i : x_0,x_1\in\Z\}
\end{align*}

Thus $\D[\sqrt2]=\Z[1/\sqrt2]$, $\D[i]=\Z[1/2,i]$, and $\D[\omega]=\Z[1/\sqrt2,i]$. \Cref{fig:qubit-fragments} uses the first of these names, and \Cref{sec:background} and \Cref{tab:corpus} the second. All of these rings are closed under complex conjugation.

\paragraph{Matrices and Groups} We write $e_0,\dots,e_{n-1}$ for the standard basis of $\mathbb C^n$ and write $I_n$ for the identity matrix. For a ring $R$, $R^{n\times n}$ is the set of $n\times n$ matrices with entries in~$R$. 
For a matrix~$M$, its transpose is $M^{T}$ and its adjoint is $M^\dagger$. 
We write $\otimes$ for the Kronecker product and $\mathrm{diag}(M_1,\dots,M_r)$ for the block-diagonal matrix with diagonal blocks $M_1,\dots,M_r$. For a subring $R$ of $\mathbb C$ closed under complex conjugation, the \emph{unitary group over $R$} is $U_n(R)=\{M\in R^{n\times n} : M^\dagger M=I_n\}$. If $R\subseteq\mathbb R$, the unitary group over $R$ equals the \emph{orthogonal group} $O_n(R)=\{M\in R^{n\times n} : M^{T}M=I_n\}$. The groups of the Toffoli--Hadamard~\cite[Definition~5.1]{li2021on} and super-Gaussian~\cite[Equation~(12)]{amy2020numbertheoretic} families consist of scaled matrices,
\[
L_n=\bigl\{M/\sqrt2^{\,q}\in O_n(\mathbb R) : M\in\Z^{n\times n},\ q\in\mathbb N\bigr\}
\quad\text{and}\quad
\bigl\{M/\sqrt2^{\,q}\in U_n(\mathbb C) : M\in\Z[i]^{n\times n},\ q\in\mathbb N\bigr\}.
\]
Taking $q$ even shows that these scaled matrix groups contain $O_n(\D)$, respectively $U_n(\D[i])$.

\paragraph{Gates} A gate on $k$ qubits is a unitary $2^k\times2^k$ matrix. The one-qubit gates are~\cite[Section~4]{amy2020numbertheoretic}
\begin{gather*}
\X=\begin{pmatrix}0&1\\1&0\end{pmatrix},\qquad
\Zg=\begin{pmatrix}1&0\\0&-1\end{pmatrix},\qquad
\Sg=\begin{pmatrix}1&0\\0&i\end{pmatrix},\qquad
\T=\begin{pmatrix}1&0\\0&\omega\end{pmatrix},\\
\Hg=\frac{1}{\sqrt2}\begin{pmatrix}1&1\\1&-1\end{pmatrix},\qquad
\F=\frac12\begin{pmatrix}1+i\sqrt2&1\\1&-1+i\sqrt2\end{pmatrix}=\frac{\Hg+iI_2}{\sqrt2},
\end{gather*}
and $\omega\Hg$, the scalar $\omega$ times $\Hg$. The two-qubit gate $\Hg\otimes\Hg$ is also written~$\K$~\cite[Definition~2.4]{li2021on}. 
Note that a gate on zero qubits, such as~$\omega$, is just a number (a scalar). We write $\ket0=e_0$ and $\ket1=e_1$ in $\mathbb C^2$, and $\ket{x_0\cdots x_{k-1}}=\ket{x_0}\otimes\cdots\otimes\ket{x_{k-1}}$, which is $e_x$ for the number $x$ with binary digits $x_0\cdots x_{k-1}$. In circuit diagrams, the first tensor factor is the top wire. 
For a gate $G$ on $m$ qubits, the \emph{controlled} gate $\mathrm CG=\mathrm{diag}(I_{2^m},G)$ on $m+1$ qubits applies $G$ to the last $m$ qubits if the first is~$\ket1$. This defines $\CX$, $\CZ$, $\CS$, $\CH$, $\CCX=\mathrm C(\CX)$, and $\CCZ=\mathrm C(\CZ)$.

\paragraph{Circuits and Ancillas} In a circuit on $k$ qubits, a gate $G$ on $m$ qubits applied to the qubits at the distinct positions $j_0,\dots,j_{m-1}\in\{0,\dots,k-1\}$ is the $2^k\times2^k$ unitary that acts as $G$ on those tensor factors, in that order, and as the identity on the others.
A circuit $C$ consisting of the list of gates $G_1,\dots,G_\ell$ has unitary interpretation $\llbracket C\rrbracket=G_\ell\cdots G_1$. 
Given a unitary $W\in U_{2^k}(\mathbb C)$, a circuit $C$ on $k+r$ qubits \emph{represents $W$ with $r$ clean ancillas} if $\llbracket C\rrbracket(v\otimes\ket0^{\otimes r})=(Wv)\otimes\ket0^{\otimes r}$ for all $v\in\mathbb C^{2^k}$~\cite{giles2013exact,amy2020numbertheoretic}. Without ancillas ($r=0$), this means $\llbracket C\rrbracket=W$.

\paragraph{Multi-Level Matrices}\cite[Definition~3.7]{amy2020numbertheoretic} Fix $n\geq m$ and let $M$ be an $m\times m$ matrix with entries $M_{jl}$ for $0\le j,l<m$, and let $a_0,\dots,a_{m-1}\in\{0,\dots,n-1\}$ be distinct. The \emph{$m$-level matrix} $M_{[a_0,\dots,a_{m-1}]}$ is the $n\times n$ matrix satisfying 
\[
M_{[a_0,\dots,a_{m-1}]}\,e_{a_l}=\sum_{j=0}^{m-1}M_{jl}\,e_{a_j}\ \ (0\le l<m)
\qquad\text{and}\qquad
M_{[a_0,\dots,a_{m-1}]}\,e_b=e_b\ \ (b\notin\{a_0,\dots,a_{m-1}\}).
\]
That is, $M_{[a_0,\dots,a_{m-1}]}$ acts as $M$ on the subspace spanned by the unit vectors $e_{a_0},\ldots, e_{a_{m-1}}$ and acts as the identity otherwise.
A scalar $z$ is a $1\times1$ matrix, so $z_{[a]}$ multiplies $e_a$ by~$z$. For example, $(-1)_{[a]}$ negates $e_a$, $\X_{[a,b]}$ exchanges $e_a$ and $e_b$, and $\Hg_{[a,b]}$ sends $e_a$ to $(e_a+e_b)/\sqrt2$ and $e_b$ to $(e_a-e_b)/\sqrt2$.

\FloatBarrier

\section{Details of the Corrections}\label{app:corrections}

This appendix states the two corrections of \Cref{sec:findings} in a form that can be checked by hand, and summarizes further corrections found during formalization.

\subsection{The Gap in the Proof of Theorem~4.14 of Hadamard-\texorpdfstring{$\Pi$}{Pi}}\label{app:corr-hpi}

References are to the extended version of~\cite{fang2026hadamard}, whose Appendix~A proves Theorem~4.14. Indices start at~$0$ here and at~$1$ there, so $\Hg_{[i,j]}$ below is $\Hg_{[i+1,j+1]}$ there. Applied to a vector~$x=(x_0,x_1,\dots)$, the matrix $\Hg_{[i,j]}$ replaces the entries $x_i$ and $x_j$ by $(x_i+x_j)/\sqrt2$ and $(x_i-x_j)/\sqrt2$, and a product acts with its rightmost factor first. An element $a+b\sqrt2$ of $\Z[\sqrt2]$ is \emph{odd} if $a$ is odd. The \emph{level} of a unit vector~$x$ over $\Z[1/\sqrt2]$ consists of the least $k$ for which $\sqrt2^{\,k}x$ has entries in $\Z[\sqrt2]$, followed by the number of odd entries of $\sqrt2^{\,k}x$, and levels are compared lexicographically.

Lemma~A.16 concerns a unit vector $u$ over $\Z[1/\sqrt2]$, given in the source as a column of a matrix in $O_n(\Z[1/\sqrt2])$, and a $k\ge2$ such that $\sqrt2^{\,k}u$ has entries in $\Z[\sqrt2]$, exactly four of them odd, namely the first four, which are congruent to $(1+\sqrt2,\,1,\,1+\sqrt2,\,1)$ or to $(1,\,1+\sqrt2,\,1,\,1+\sqrt2)$ modulo~$2$. Let $v$ consist of the first four entries of $u$. The lemma states that if $\sqrt2^{\,k-1}\,\Hg_{[0,3]}\Hg_{[1,2]}\Hg_{[1,3]}\Hg_{[1,2]}\Hg_{[0,3]}\,v$ has entries in $\Z[\sqrt2]$, then so does $\sqrt2^{\,k-1}\,\Hg_{[0,2]}\Hg_{[1,3]}\Hg_{[0,1]}\Hg_{[0,2]}\Hg_{[1,3]}\,v$. It fails for $k=4$ in dimension~$6$, on
\[
4\,u=(-1-\sqrt2,\ 1,\ -1-\sqrt2,\ 1,\ \sqrt2,\ -2+\sqrt2).
\]
The squares of these entries add up to $16$, so $u$ is a unit vector, and the first four entries are odd and congruent to $(1+\sqrt2,1,1+\sqrt2,1)$. The first product gives $(0,\,0,\,-1-\sqrt2,\,-1)$, and the second gives $(-\tfrac{\sqrt2}{2},\,-1-\tfrac{\sqrt2}{2},\,-\tfrac{\sqrt2}{2},\,-1-\tfrac{\sqrt2}{2})$, which is not in $\Z[\sqrt2]^4$. Lemma~A.17 is the same statement with $\Hg_{[2,3]}$ in place of $\Hg_{[1,3]}$ in the two words, and it fails in the same way on $4\,u=(1+\sqrt2,\,-1,\,1+\sqrt2,\,1,\,-\sqrt2,\,2-\sqrt2)$.

Items~(c) and~(d) of Lemma~A.19 rest on these two lemmas, and Main Case~9 of the Main Lemma rests on Lemma~A.19. That case is not covered for the unit vector $s$ in dimension~$9$ with
\[
\sqrt2^{\,7}\,s=(1+3\sqrt2,\ 1,\ -3\sqrt2,\ 1+3\sqrt2,\ 2,\ 5,\ -2+\sqrt2,\ -4+2\sqrt2,\ -2-2\sqrt2),
\]
whose odd entries are the first, second, fourth, and sixth: none of the eight diagrams that the proof of Lemma~A.19 offers stays below the level of $s$, which is $(7,4)$, as the Main Lemma requires. The step that the proof leaves open is $\Hg_{[c,d]}$ on two odd entries that are not congruent modulo~$2$, when exactly four entries are odd. It is Case~3.4 of~\cite{clement2019thesis}, which the formalization follows~\cite{equacert2026artifact}.

\subsection{The Relation Missing from Theorem~5.2 of Toffoli--Hadamard}\label{app:corr-rk}

Let $J$ be the $8\times8$ matrix whose entries are all~$1$, and let $R=I-J/4$, the reflection that negates the vector of all ones. Then $R^2=I$, since $J^2=8J$, and $R$ commutes with every permutation matrix. Read each gate $g$ of Figure~4 of~\cite{amy2024toffoli} as $RgR$, and the two further generators of its Figure~7, namely $\K_{[0,1,2,3]}$ and $\CCZ$, as themselves, and take both figures with the misprints of \Cref{tab:errata} corrected. Every relation of Figure~4 still holds, being a matrix identity conjugated by~$R$. So does every relation of Figure~7, since its other gates are permutation matrices, which are read as themselves. The relation $r_{\K}$ equates $I\otimes\K$ with a word in $\X\otimes I\otimes I$ and $\K_{[0,1,2,3]}$. Its left-hand side is read as $R\,(I\otimes\K)\,R$, whose entry in the first row and column is $1/2-2/4-2/4+4/16=-1/4$, and its right-hand side is read as itself, with the entry $1/2$ there. So $r_{\K}$ does not follow from the two figures. In the formalization, this is \aid{r\_K-independent}~\cite{equacert2026artifact}.

\subsection{Further Corrections by Source}\label{app:corr-list}

\Cref{tab:errata} summarizes additional issues identified while checking
the source equations and formalizing their proofs. These include
incorrect gate placements, omitted gates or side conditions, and
incomplete proof steps. The formalizations use the corrected
statements. Equation and figure numbers in the table refer to the
cited sources. The list omits minor typographical slips; we recorded
no further corrections for the other sources in \Cref{tab:corpus}.

\begin{table}[!htbp]
\small
\setlength{\tabcolsep}{4pt}
\renewcommand{\arraystretch}{1.25}
\begin{tabularx}{\linewidth}{@{}l Y@{}}
\toprule
Source & Correction \\
\midrule
\tabcite{amy2024toffoli} & Correct seven equations: (33) in Figure~4, (97) and (100) in Figure~7, and four in Sections~5.5--5.7, including $(r_{\CX})$ and a $\CCZ$ decomposition. Each printed equation is refuted by a matrix entry in Agda. Complete the proof of Lemma~6.1, which treats six of its twenty-five generators, by induction for the remaining generators. \\
\tabcite{makary2021real} & Correct eleven of the 137 typed relations in Appendix~B: six require a different right-hand side, and five are missing a Pauli gate. \\
\tabcite{selinger2015clifford} & Correct three equation references in the supplement's derivations. The stated relations themselves are sound. \\
\tabcite{li2021on} & Exchange the two cases of relation (7d) in Table~2. \\
\tabcite{li2025qutrit} & Retain one $\CZ$ in the residual circuit in the third row of Figure~25, rather than two. \\
\tabcite{blake2026simpler} & Replace $\omega_{12}^7$ by $\omega_{12}$ in the qutrit rule (E) of Figure~4. Restrict one separating interpretation in Figure~8 to two-wire derivations: it fails a three-wire rule, but that rule cannot occur in a two-wire derivation, so the independence claim still holds. \\
\tabcite{clement2026realcliffordch} & Place the negations in (36) and (37) on controls whose values are~$1$; as printed, the diagrams place them on controls whose values are~$0$. Make explicit in (30), (34), and (42) that the two indices of each letter must be distinct. \\
\bottomrule
\end{tabularx}
\caption{Further corrections incorporated into the formalizations,
in addition to the two main corrections of \Cref{sec:findings}.}
\label{tab:errata}
\end{table}

\end{document}